\documentclass[11pt]{article}
\usepackage{amsmath, amssymb, amsthm}

\usepackage[style=alphabetic,maxbibnames=99, maxalphanames=99]{biblatex}
\appto{\bibsetup}{\sloppy}
\usepackage{algorithm}
\usepackage{algorithmicx}
\usepackage{algcompatible}
\usepackage{algpseudocode}

\usepackage{enumitem}
\usepackage{framed}
\usepackage{xcolor}
\usepackage{bbm} 
\usepackage[normalem]{ulem} 

\usepackage{color}
\definecolor{dartmouthgreen}{rgb}{0.05, 0.5, 0.06}
\definecolor{ceruleanblue}{rgb}{0.16, 0.32, 0.75}

\usepackage{tikz}
\usetikzlibrary{arrows.meta}

\usepackage{graphicx}
\usepackage{caption}
\usepackage{subcaption}

\usepackage{verbatim}

\makeatletter
  \renewcommand\paragraph{\@startsection{paragraph}{4}{\z@}%
    {3pt plus 1pt}%
    {-1em}%
    {\normalfont\normalsize\bfseries}}
\makeatother

\usepackage{thmtools, thm-restate}
\declaretheorem[name=Theorem, numberwithin=section]{theorem}
\declaretheorem[name=Fact, sibling=theorem]{fact}
\declaretheorem[name=Lemma, sibling=theorem]{lemma}
\declaretheorem[name=Definition, sibling=theorem, style=definition]{definition}

\declaretheorem[name=Corollary, sibling=theorem]{corollary}
\declaretheorem[name=Proposition, sibling=theorem]{proposition}
\declaretheorem[name=Claim, sibling=theorem]{claim}
\declaretheorem[name=Question, sibling=theorem]{question}

\declaretheorem[name=Remark, sibling=theorem, style=remark]{remark}

\declaretheorem[name=Theorem, numbered=no]{theorem*}
\declaretheorem[name=Lemma, numbered=no]{lemma*}
\declaretheorem[name=Corollary, numbered=no]{corollary*}
\declaretheorem[name=Problem, numbered=no]{problem*}
\declaretheorem[name=Remark, numbered=no]{remark*}

\usepackage[hypertexnames=false]{hyperref}
\hypersetup{
    colorlinks = true,
    linktoc = all,
    citecolor = dartmouthgreen,
    linkcolor = ceruleanblue
}

\usepackage[capitalize, nameinlink]{cleveref}

\newcounter{constructionbox} 
\crefname{constructionbox}{box}{boxes} 
\crefname{fact}{Fact}{Facts}
\crefname{conjecture}{Conjecture}{Conjectures}
\crefname{claim}{Claim}{Claims}

\makeatletter
\DeclareRobustCommand{\cev}[1]{%
  {\mathpalette\do@cev{#1}}%
}
\newcommand{\do@cev}[2]{%
  \vbox{\offinterlineskip
    \sbox\z@{$\m@th#1 x$}%
    \ialign{##\cr
      \hidewidth\reflectbox{$\m@th#1\vec{}\mkern4mu$}\hidewidth\cr
      \noalign{\kern-\ht\z@}
      $\m@th#1#2$\cr
    }%
  }%
}
\makeatother

\newcommand{\NP}{\mathsf{NP}}

\newcommand{\PCP}{\mathsf{PCP}}

\newcommand{\Z}{\ensuremath{\mathbb Z}}

\newcommand{\E}{\ensuremath{\mathbb E}}

\newcommand{\eps}{\ensuremath{\varepsilon}}

\newcommand{\norm}[1]{\ensuremath{\left\lVert#1\right\rVert}}

\DeclareMathOperator{\pl}{polylog}

\DeclareMathOperator{\sat}{SAT}
\DeclareMathOperator{\unsat}{UNSAT}

\newcommand{\cR}{\mathcal{R}}
\newcommand{\cE}{\mathcal{E}}

\newcommand{\cA}{\mathcal{A}}

\DeclareMathOperator{\codim}{codim}
\DeclareMathOperator{\diag}{diag}
\DeclareMathOperator{\maj}{Maj}
\DeclareMathOperator{\supp}{supp}

\DeclareMathOperator{\val}{val}

\newcommand{\one}{\ensuremath{\mathbbm{1}}}

\DeclareMathOperator{\In}{in}
\DeclareMathOperator{\out}{out}

\mathchardef\mhyphen="2D

\makeatletter
\newcommand{\longdash}[1][2em]{%
  \makebox[#1]{$\m@th\smash-\mkern-7mu\cleaders\hbox{$\mkern-2mu\smash-\mkern-2mu$}\hfill\mkern-7mu\smash-$}}
\makeatother
\newcommand{\omitskip}{\kern-\arraycolsep}

\newcommand{\inner}[2]{\ensuremath{\langle #1, #2 \rangle}}

\usepackage{array}   
\newcolumntype{C}{>{$}c<{$}}

\def\poly{\operatorname{poly}} 

\newcommand{\mitali}[1]{\textcolor{purple}{M:#1}}

\title{A Hitting Set Lemma for HDX \& Applications}
\date{}
\author{
  Mitali Bafna\\
  University of Washington\\
  \texttt{mitalib@cs.washington.edu}
  \and
  Dante Tjowasi\\
  University of Washington\\
  \texttt{dtjowasi@cs.washington.edu}
}

\begin{document}
\maketitle
\begin{abstract}
We show a hitting set lemma for high-dimensional expanders (HDX): for a $d$-dimensional $\lambda$-HDX $X$, given any fixed set $S$ of vertices with measure $\mu$, the probability over $X(d)$ that a given $d$-face lies completely inside $S$ is at most $\mu(\mu + d \lambda)^{d-1}$. This is a natural generalization of the hitting set lemma for expander graphs, and it also extends to sets over $k$-faces. 

Using this, we derive optimal Chernoff bounds for HDX that improve upon prior such bounds by Dikstein and Hopkins (FOCS 2024). As an application, we derive a gap-amplification statement for PCPs supported on HDX via the routing PCP framework of Bafna, Minzer, Vyas and Yun (STOC 2025), analogous to Dinur's procedure on expanders. This yields a new proof of the PCP theorem, albeit with size $n^{\exp(O(\log^\star n))}$.
\end{abstract}

\section{Introduction}
The study of high-dimensional expanders has recently led to progress on a variety of longstanding open problems in approximate sampling and counting \cite{anariLOGV19logconcave} \cite{anariLOG21spectral}, coding theory \cite{dinurELLM22locally} \cite{panteleevK22asymptotically} \cite{gurMWZ253query} \cite{diksteinHPI26high}, property testing \cite{bafnaLM24constant} \cite{diksteinDL24low}, construction of vertex expanders \cite{hsiehLMOZ25explicit}, and efficient PCPs \cite{bafnaMVY25quasilinear}.

A $d$-dimensional \textit{(spectral) $\lambda$-(one-sided) high-dimensional expander} ($\lambda$-HDX) $X = \sqcup_{i = 0}^d X(i)$ is a downward-closed set system such that for every subset $\tau \in X(k)$ with $k \leq d - 2$, the associated neighborhood graph, called its \textit{link}, has second eigenvalue at most $\lambda$\footnote{If all links of $X$ has second singular value at most $\lambda$, we call $X$ a $\lambda$-two-sided HDX. We also consider a related class called `$d$-partite $\lambda$-HDX'. All of these are defined more formally in \cref{sec:prelims}.}. The power of HDX in many of these applications comes from their good \emph{sampling} properties. Informally, a sampler is a bipartite graph $(L, R)$ such that for any subset $S \subset R$ of fractional size $\mu$, most vertices in $L$ have around $\mu$-fraction of their neighbors lying in $S$. For $1 \leq k \ll d$, the inclusion graphs between its $d$- and $k$-\textit{faces}, the elements of $X(d)$ and $X(k)$, provide a hierarchy of sampler graphs $(X(d), X(k))$. 

In this work we prove optimal bounds on the sampling properties of these graphs by proving a \emph{hitting set lemma} for HDX, analogous to the classical hitting set lemma for expander graphs. While being fundamental in its own right, this lemma immediately implies optimal Chernoff-type sampler bounds for $(X(d), X(k))$ in all regimes of $\mu$ and $\lambda$, improving upon prior bounds of Dikstein and Hopkins \cite{diksteinH24chernoff}, and providing the first good bounds in the `multiplicative' regime where $\mu$ is very small.

For expander graphs, the hitting set lemma has seen numerous applications across complexity theory, randomized algorithms and coding theory \cite{impagliazzoZ89how} \cite{alonFWZ95derandomized} \cite{ta17explicit} \cite{puttermanP23pseudorandom}. Recall that given a $\lambda$-spectral expander $G$ and any set of vertices $S \subseteq V(G)$ of size $\mu$, the lemma bounds the probability of a $(d- 1)$-step random walk lying completely inside $S$.

\begin{fact}
Let $G = (V, E)$ be a graph with second normalized singular value at most $\lambda$, $S \subset V$ be a set of vertices of density $\mu$, and $d \geq 1$. Then for $(v_i)_{i \in [d]}$ sampled by taking a $(d - 1)$-step random walk starting from a uniformly random vertex $v_1$,
\[
    \mu(\mu - \lambda)_+^{d - 1} \leq \Pr[v_i \in S \text{ for all } i \in [d]] \leq \mu(\mu + \lambda)^{d - 1}
\]
\end{fact}


The analog of a $d$-step random walk for HDX is a hitting property on $X(d)$, where for a fixed set $S \subset X(1)$ of its vertices, we sample a $d$-dimensional face from $X(d)$ and check if all its vertices is contained in $S$. This is because another way to view this process is to start from a random vertex in $X(1)$, sample a second neighboring vertex\footnote{Sampled with the appropriate conditional distribution.}, then sample the third vertex from the common neighborhood of the first two, and so on. A priori, this sampling process looks less random than taking $d$ steps of a random walk on an expander, but it is natural to ask whether the stronger expansion requirements of HDX still allow for such bounds to hold.

Our main result shows sharp bounds on this hitting probability for a $\lambda$-HDX,
\begin{lemma*}[Informal version of Lemmas~\ref{lem:upper-tail} and \ref{lem:lower-tail}]
Let $X$ be a $d$-dimensional $\lambda$-HDX, and let $S \subseteq X(1)$ be a set of vertices
of measure $\mu$. Then the probability that a random $d$-face $\tau$ lies
entirely inside $S$ satisfies\footnote{The lower bound requires $X$ to be a $\lambda$-two-sided HDX.}
\begin{equation}
    \label{eq:set-containment}
     \mu(\mu - (d - 1)\lambda)_+^{d-1} \leq \Pr_{\tau \sim \pi_d}[\tau \subseteq S] \leq \mu(\mu+d\lambda)^{d-1}.
\end{equation}
\end{lemma*}
We also obtain finer bounds analogous to the expander hitting set lemma when the fixed sets can be different (\cref{lem:upper-tail}), and an analogue for $k$-faces, where the set $S$ is a subset of $X(k)$ (\cref{cor:faces-containment} and \cref{prop:partite-containment}). 

Our hitting bounds improve upon Dikstein and Dinur's high-dimensional expander mixing lemma \cite{diksteinD19agreement} \cite{diksteinH24chernoff}, which implies a bound of $\mu^d \pm \poly(d) \lambda \mu$, and is tight. Firstly, a bound has to be linear in $\mu$, as seen by taking a family of HDX $X$ with bounded degree, and taking an indicator of a $d$-face, and second, when $\mu$ is constant and $\lambda$ is small, the bound approaches $\mu^d$, the hitting probability under independent sampling.

\subsection{Applications of the Hitting Set Lemma for HDX} 
In this section, we outline applications of the hitting set lemma above to concentration bounds, routing protocols on HDX, and probabilistically checkable proofs (PCPs).

\paragraph{Concentration bounds.} To state our concentration results more concretely, we formally define samplers below.
\begin{definition}
Let $0 \leq \mu < \epsilon \leq 1$ and $0 \leq \delta$. A bipartite graph $G = (L, R, E)$ is a $(\mu, \epsilon ,\delta)$ (one-sided) \textit{sampler} if for every function $f: R \to [0,1]$ of expectation $\E f \leq \mu$, it holds that
\[ \Pr_{u \in L}[\E_{v \sim u} [f(v)] > \epsilon] \leq \delta \]
\end{definition}

Then, we call an HDX $X$ a $d$-vs-$k$ $(\mu, \epsilon, \delta)$ sampler if the bipartite inclusion graph $(X(d), X(k))$ is a $(\mu, \epsilon, \delta)$ sampler. When $k = 1, 2$, we call $X$ a $d$-vertex sampler and $d$-edge sampler, respectively. 

The current state of the art on sampling bounds for HDX is as follows. Dinur and Kaufman \cite{dinurK17high} showed a bound of $\delta = O\left(\mu k/ (\epsilon - \mu)^2 d\right)$. More recently, \cite{diksteinH24chernoff} showed additive Hoeffding-type bounds of $\delta = \exp(-\Omega((\epsilon - \mu)^2 d / k))$. For small $k$, these bounds match the guarantees of the additive Chernoff-Hoeffding bound for sums of independent random variables, and are thus optimal for constant mean and deviation. They then used it for several applications, including new agreement tests, new constructions of locally testable and list-decodable codes, and reverse hypercontractivity.

However, a gap remains in the \textit{small-mean} regime, where $\varepsilon$ is a fixed constant and $\mu \ll \lambda \ll 1/d$. This regime is important for applications of HDX to PCPs, where the mean $\mu$ roughly corresponds to the amount of errors in the proof. The additive bounds of~\cite{diksteinH24chernoff} do not capture the expected decay as $\mu$ and $\lambda$ decrease; in fact, they can be weaker than the trivial bound from Markov's inequality. Meanwhile, the bounds of~\cite{dinurK17high} yield only polynomial decay in $d/k$, independent of $\lambda$.

Our hitting bounds, combined with a containment-to-concentration reduction in the spirit of \cite{impagliazzoK10constructive}, implies HDX are good $d$-vs-$k$ samplers for $k \ll  d$. We state two representative results below, which follows from our main result \cref{thm:sampling-bound}. The first is a Chernoff bound in the `multiplicative' regime that is linear in $\mu$ and decays exponentially in $d/k$, with base $\lambda$.

\begin{corollary*}[Informal version of \cref{cor:multiplicative-regime}]
Let $k \geq 1$ and $0 < \epsilon < 1$, $X$ be a $d$-dimensional $\lambda$-two-sided HDX or a $d$-partite $\lambda$-HDX,
where $0 < \lambda \leq d^{-4}$, and let $S \subseteq X(k)$ have measure $\mu \leq d^2\lambda$. For sufficiently large $d$, the probability that at least an $\epsilon$-fraction of the $k$-faces of a random $d$-face $\tau$ belong to $S$ satisfies
\[
    \Pr_{\tau \sim \pi_d}\left[
        \frac{|S \cap \binom{\tau}{k}|}{\binom{d}{k}}
        \geq \epsilon
    \right]
    \leq \frac{\mu}{\epsilon}
    \lambda^{\Omega(\epsilon d/k)}.
\]
\end{corollary*}
Markov's inequality gives an upper bound of $\frac{\mu}{\epsilon}$, so our result improves upon the trivial bound by a multiplicative factor of $\lambda^{\Omega_\epsilon(d/k)}$, retaining linear dependence on the density $\mu$ for arbitrarily small sets.

In the additive regime, we get concentration bounds of the following form,
\begin{corollary*}[Informal version of \cref{cor:additive-regime}]
Let $X$ be a $d$-dimensional $\lambda$-HDX. For any $1 \leq k < d$, any set $S \subseteq X(k)$ of measure $\mu$, and any $\epsilon > 0$, it holds that
\[
    \Pr_{\tau \sim \pi_d}\left[
        \left|
        \frac{|S \cap \binom{\tau}{k}|}{\binom{d}{k}}
        - \mu
        \right| \geq \epsilon
    \right]
    \leq 2\exp\left(-\Omega\left(
        \frac{\epsilon^2}{\max\{k\lambda, k/d\}}
    \right)\right).
\]
\end{corollary*}
This bound improves upon \cite{diksteinH24chernoff} in various regimes. In particular, it affirmatively answers an open question of \cite{diksteinH24chernoff} of whether complexes below the `trickling-down' threshold satisfy Chernoff-type concentration, as such complexes have $\lambda \leq O(1/d)$. We provide a more detailed comparison in \cref{tab:previous-sampler-bounds}.

\paragraph{Fault-tolerant routing.} 
Motivated by applications to PCPs, the work of~\cite{bafnaMVY25quasilinear} showed that HDX admit fault-tolerant routing protocols. Informally, a routing protocol is an algorithm that transmits information between structures of $X$ (such as links and cliques) via the edges of $X$. A protocol is tolerant if it routes most messages correctly even when an adversary corrupts the behavior of a small fraction of the edges. The tolerance is parametrized by $(\varepsilon, \nu)$, where $\nu$ bounds the fraction of failed routes when an adversary corrupts at most an $\varepsilon$-fraction of the edges.

Using additive Chernoff bounds from \cite{diksteinH24chernoff}, they show that a $1/\pl(n)$-spectral HDX with dimension $d = \pl \log n$ admits a $(\Omega(1), O(1/ \pl n) )$-edge-tolerant clique-to-clique routing protocol. The sampling bounds above\footnote{Precisely, we also need an improved way to find routes in $X$. See \cref{sec:proof-overview} for more details.} extend these guarantees to the entire high-soundness regime, yielding the following result.

\begin{theorem*}[Informal \cref{thm:clique-routing}]
Let $X$ be a $d$-dimensional $\lambda$-two-sided HDX or a $d$-partite $\lambda$-HDX with $\lambda = 1/\pl(n)$ and uniform top-face weights. If $d = \Theta(1)$, then $X$ admits an $(\delta, \delta/ \pl n)$-edge-tolerant routing protocol for $\delta < 1/\pl n$. If $d = \Theta(\log \log n)$, $X$ admits an $(\delta, \delta / \pl n)$-edge-tolerant routing protocol for all $\delta < \Theta(1)$.
\end{theorem*}

\paragraph{Deriving an almost-PCP theorem.}
As an application of routing protocols on HDX, \cite{bafnaMVY25quasilinear} showed that an $(\eps,\nu)$-fault-tolerant routing protocol on an HDX $X$ yields a reduction from a 2-CSP with initial gap at least $\nu$ to a 2-CSP with gap at least $\eps$, with blowups in instance size and alphabet size depending on the parameters of $X$. Applying the above result in their routing-to-PCP framework, we obtain the following gap-amplification routine.

\begin{lemma*}[Gap Amplification of 2-CSPs (Informal \cref{cor:ampregime} and \cref{cor:constantregime})]
For some $\epsilon > 0$, there exist two polynomial-time reductions, each of which, given any 2-CSP $\Psi$ on a constraint graph $G$ of size $n$ and alphabet $\Sigma$, produces a new weighted CSP instance $\Psi'$ on a graph $G'$ such that the following hold for all $\delta > 0$:
    \begin{itemize}
        \item (Completeness) If $\val(\Psi) = 1$, then $\val (\Psi') = 1$.
        \item (Soundness) The two reductions have respective soundness guarantees as follows.
        \begin{enumerate}
            \item (Small gap regime, \cref{cor:ampregime}) If $\unsat(\Psi) \geq \delta$, then $\unsat(\Psi') \geq \min \left(\frac{1}{\log^4 n}, \delta \cdot \log n \right)$.
            \item (Large gap regime, \cref{cor:constantregime}) If $\unsat(\Psi) \geq \delta$, then $\unsat(\Psi') \geq \min\{\delta \cdot \log^4 n, \epsilon\}$.
        \end{enumerate}
    \end{itemize}
    In the small gap regime, the size of $G'$ is at most $ n \cdot \pl n$ and the alphabet size is at most $|\Sigma|^{\pl n}$, while in the large gap regime the size of $G'$ is at most $n \cdot \exp(\poly (\log \log n))$ and the alphabet size is at most $|\Sigma|^{\exp(\poly (\log \log n))}$.
\end{lemma*}

Our gap amplification lemma has already found an application to the quantum PCP conjecture, which is a central open problem in quantum complexity theory~\cite{aharonovAV13guest} \cite{anshuBN23nlts}. In particular, until very recently, we knew of no locality-preserving gap-amplification statement for quantum constraint satisfaction problems (CSPs). Recent work by Bafna, Nguyen, and Zhang \cite{bafnaNZ26gap} uses our sampling bounds (and their implications to fault-tolerant routing) to obtain a quantized version of our gap-amplification result (formally, gap amplification of local Hamiltonians with `combinatorial' soundness). While our gap-amplification lemma provides an alternative to Dinur's procedure in the classical setting, we do not yet know of such a quantization of Dinur's procedure. The techniques of~\cite{bafnaNZ26gap} rely heavily on the structure of HDX: the presence of many cliques that allow them to perform multiparty computation, and the availability of fault-tolerant routing on HDX.

Analogous to Dinur's proof of the PCP theorem~\cite{dinur07the}, we can also use our gap amplification subroutine and compose it with the inner tester by~\cite{amireddyBSSW26ideals} to get a classical PCP with constant gap but $n^{\exp(O(\log^\star n))}$ size.

\begin{theorem*}[An Almost-PCP Theorem Using HDX, \cref{thm:correct-th}]
The gap-amplification procedures from~\Cref{cor:ampregime} and \cref{cor:constantregime} above, combined with the existence of a subexponential-size assignment tester, yield a 2-query PCP of size $n^{\exp(O(\log^\star n))}$ and constant gap. That is,
\[ \NP \subset \PCP(\exp(O(\log^\star n)) \cdot \log n, O(1))\]
\end{theorem*}
Thus, this HDX-based proof of gap amplification and an almost-PCP theorem provides evidence that routing-based techniques may be useful towards the quantum PCP conjecture/other settings where we have not been able to use graph powering based techniques yet.

\subsection{Our Techniques}
\label{sec:proof-overview}
In this subsection, we outline the proof ideas from our technical sections, \cref{sec:hitting-set,sec:concentration,sec:pcpviarouting}.

\subsubsection{Deriving Hitting Set Bounds}
We derive a hitting set lemma for $k$-faces by first focusing on \textit{vertices}; we discuss the extension to $k$-faces afterwards. So, we outline the proof of the upper bound in \cref{eq:set-containment} for hitting a set of vertices of a $\lambda$-one-sided HDX $X$.

Fix a set $S \subset X(1)$ with measure $\pi(S) = \mu$. Our goal is to show a bound of the form

\begin{equation}
\Pr_{\tau \sim X(d)} [\tau \subset S] \leq \mu(\mu + d \lambda)^{d - 1} =: c_d(\mu)
\end{equation}

The proof proceeds by induction on the size of $S$ and the dimension $d$. The key observation is that, for a fixed vertex $v$, the hitting set probability decomposes as
\[ \Pr_{\tau \sim X(d)} [\tau \subset S] = \underbrace{\Pr_{\tau \sim X(d)} [\tau \subset S - \{v \}]}_{(\star)} + \underbrace{\Pr_{\tau \sim X(d)} [\tau \subset S, v \in \tau, \text{ and } v \in S]}_{(\star \, \star)}, \]
corresponding to removing the vertex $v$ from $S$. Both terms can be controlled inductively. Induction on the size of $S$ bounds the first term by
\[ (\star) \leq  c_d(\mu - \pi(v)) \]
To bound the second term, we use the consistency of the measures $\pi_d$ and $\pi_1$ to write 
\[ (\star \, \star) = d \Pr_{w \sim X(1)}[[w = v] \cdot \Pr_{\sigma \sim X_w(d - 1)}\left[\sigma \subset S - w | w = v] \right] = d \cdot \pi(v) \cdot \Pr_{\sigma \sim X_v(d - 1)}[\sigma \subset S - v], \]
where $X_v(d - 1)$ denotes the top-dimensional faces in the link of $v$. The final probability is a hitting set probability in this link, which is a $(d - 1)$-dimensional $\lambda$-HDX. We can therefore bound it inductively if we control the mean of $S$ for the link of a \textit{single} $v \in S$.

The expander mixing lemma on the graph $(X(1), X(2))$, corresponding to the link of the empty face of $X$, guarantees by averaging that there is a single vertex $v \in S$ for which this mean is at most $\mu + \lambda$. This implies
\[ (\star \, \star) \leq d \cdot \pi(v) \cdot c_{d - 1}(\mu + \lambda) \]
Substituting both bounds and using the identity $c_d'(x) = d \cdot c_{d -1}(x + \lambda)$, we obtain
\begin{align*}
 \Pr[ \tau \subset S] & \leq c_d(\mu - \pi(v)) + d \cdot \pi(v) \cdot c_{d - 1}(\mu + \lambda) \\
 & = c_d(\mu - \pi(v)) + \pi(v) \cdot c_{d}'(\mu) \\
 & \approx c_d(\mu)
\end{align*}
where the third line comes from a first-order Taylor expansion. This approximation does not establish the desired bound because $c_d'$ is increasing; we make the argument rigorous by considering bounded functions $f : X(1) \to [0,1]$ rather than only indicators of sets in \cref{lem:upper-tail}. While the argument above bounds the change in the hitting set probability when the function changes from $\one(S)$ to $\one(S) - \one (v)$ for some $v \in S$, the formal proof proceeds by considering small perturbations from $\one(S)$ to $\one(S) - \epsilon \one (v)$.

For the corresponding lower bounds for hitting on $\lambda$-two-sided HDX, the two-sided assumption is necessary here since negative eigenvalues control the probability of leaving the set $S$. We use a localization approach combined with a weighted application of Jensen's inequality. Concretely, we decompose
\[ \Pr_{\tau \sim X(d)} [\tau \subset S] = \E_{v \sim X(1)} \left[\one(v \in S) \Pr_{\sigma \sim X_v(d - 1)} [\sigma \subset S - \{v \}] \right] \]
Now, $\Pr_{\sigma \sim X_v(d - 1)} [\sigma \subset S - \{v \}]$ is a function of $v$, and the lower bound is convex, so we can apply Jensen's inequality with the weighted distribution $\propto \pi(v) \one(v \in S)$ and induction in the link to derive the lower bounds of \cref{eq:set-containment}. The details is in \cref{lem:lower-tail}.

\paragraph{Extension to $k$-faces via the `faces complex'.} To generalize to $k$-faces, we relate hitting set probabilities for disjoint $k$-faces of $X$ to hitting set probabilities in the associated face complex $F^k(X)$, a $d/k$-dimensional complex whose vertices are the $k$-faces of $X$. For $1 \leq t \leq d / k$, its $t$-faces correspond to $tk$-faces of $X$ together with a partition into $k$-faces (see \cref{sec:prelims} for the formal definition). In the two-sided case, it is known that $F^k(X)$ is a $k \lambda$-two-sided HDX, so applying the above argument directly to $F^k(X)$ gives bounds of the form $\mu\left(\mu + d \lambda \right)^{d/k - 1}$.

For $d$-partite $\lambda$-HDX, we can generalize depending on the mean $\mu$. In the constant-mean regime, we show that the one-sided expansion of the $t$-skeleton of $F^k(X)$ is at most $t \cdot \max(k \lambda, \lambda_2(KG(d - (t - 2)k, k)))$, where $\lambda_2(KG(d - (t - 2)k , k)) \leq O\left(\frac{k^2}{d^2}\right)$ is the second eigenvalue of the $(d - (t - 2)k,k)$-Kneser graph (for the precise definition, see \cref{sec:prelims}). This approach gives bounds of the form $\mu\left(\mu + O_k\left( d \lambda + \frac{1}{d}\right)\right)^{\Theta(d/ k)}$, which are essentially optimal in the constant-mean regime. However, the additive $O_k\left(\frac{1}{d}\right)$ term makes them suboptimal when both $\mu$ and $\lambda$ are small, where one expects a bound of the form $O_{k,d}(\mu \lambda^{d/k - 1})$.

At a high level, such global spectral bounds are lossy in the small-mean regime because $F^k(X)$ inherits eigenvalues of the Kneser graph. The corresponding eigenvectors describe variations among faces in specific color classes and, when scaled appropriately, must have large mean $\Omega_{d,k}(1)$. In the small-mean regime, we instead average over random restrictions of $F^k(X)$ to disjoint color classes. These restrictions are $k \lambda$-one-sided HDX, allowing us to use a birthday-paradox argument that incurs a multiple of the mean $\mu$ in place of an additive $O(k / d)$ term. The resulting bound is of the form $\mu(\exp(O(k)) \mu + d \lambda)^{d/k - 1}$, which is of the form $O_{k,d}(\mu \lambda^{d/k - 1})$ for sufficiently small $\mu$. For more details, see \cref{prop:partite-containment}.

\subsubsection{From Hitting Set to Concentration Bounds}
From the upper and lower bounds on hitting, we derive concentration bounds for averages of functions in a $d$-face. Given a set $S$ of measure $\mu$, the basic idea, already present in works by Schmidt, Siegel, and Srinivasan \cite{schmidtSS93chernoffhoeffding} and by Impagliazzo and Kabanets \cite{impagliazzoK10constructive}, is as follows. Suppose we can prove upper and lower bounds for hitting on a $100k$-face partitioned randomly into 100 $k$-faces. Directly sampling a $100k$-face gives a hitting set probability of at most approximately $\mu^{100}$, up to errors depending on $d, \lambda$. Alternatively, we can sample a $d$-face and then select a uniformly random face of size $100k$ within it. If the $d$-face contains a fraction of $k$-faces belonging to $S$ larger than $\mu + \epsilon$, the lower bound on hitting implies that, conditioned on this event, the hitting probability is at least approximately $(\mu + \epsilon)^{100}$, up to errors depending on $k / d$. Comparing the two bounds shows that the event occurs with probability at most approximately $\left(\frac{\mu}{\mu + \epsilon}\right)^{100}$, which yields Chernoff-style tails. We obtain the full bounds by replacing 100 with an arbitrary $t$ and optimizing, and is the content of \cref{thm:sampling-bound}.

The difference between the additive and multiplicative regimes lies in the behavior of the numerator, which scales like $\mu (\mu + d \lambda)^{t - 1}$. In the additive regime, we assume that the mean term $\mu$ dominates, so the numerator scales as $\approx \mu^{t}$. In the small-mean regime, via the small-set behaviour of the hitting set bounds, the error term $d \lambda$ dominates, so the numerator scales as $\approx \mu (d \lambda)^{t - 1}$.

\begin{remark}
Compared to standard Chernoff proofs based on applying Markov's inequality to moment-generating functions, this approach uses a moment argument based on the probability that $t$ disjoint samples belong to $S$. We believe this approach is better suited to settings where only approximate forms of independence are available, and might be useful in other applications as well.
\end{remark}

\subsubsection{Fault-Tolerant Routing Protocols on Cliques and 2-CSP Gap Amplification}
The work of~\cite{bafnaMVY25quasilinear} introduced a clique-to-clique routing protocol on a complex $X$ that routes messages along intersecting cliques. By computing the majority of incoming messages at each step, it tolerates a certain fraction of corrupted edges, with the number of failed routes controlled by the $d$-edge sampler parameters of $X$. Sampling ensures that most cliques contain few corrupted edges throughout the transmission, allowing message errors to be corrected by taking majorities.

We say a routing protocol on an HDX $X$ is $(\epsilon, \nu)$ \textit{(edge)-tolerant} if at most a $\nu$-fraction of routes fail whenever at most an $\epsilon$-fraction of edges are corrupted\footnote{For applications to PCPs, we require a robust version that also tolerates initial majority errors; see \cref{def:routing-terms} for precise definitions.}. The work of \cite{bafnaMVY25quasilinear} implicitly showed that a $(\epsilon, \Theta(1), \nu)$ $d$-edge sampler guarantee can be turned into a $(\epsilon, O(\nu \log n + 1/ \log n))$-tolerant routing protocol on a sufficiently good $\lambda$-HDX\footnote{Precisely, we need the top-face distribution to be uniform and the $d \to d/100 \to d$ walk on $X$ to be expanding.}, where $n$ is the number of cliques of $X$. They then used the sampling bounds of \cite{diksteinH24chernoff}, which show that $X$ is an $(\epsilon, \Theta(1), \exp(-\Theta(d)))$ $d$-edge sampler, to construct a $(c, O(1/ \log n))$-tolerant routing protocol on sufficiently good HDX of dimension $d = \Theta(\log \log n)$, for sufficiently small $c$.

While these guarantees suffice for the near-linear-size PCP application of \cite{bafnaMVY25quasilinear}, ideally one wants the fraction of failed routes to scale with the edge-corruption budget $c$. An additive error of $O(1/\log n)$ comes from a naive method of finding paths on expanders and can be avoided by choosing paths on the cliques of $X$ more carefully via a derandomization of Nenadov's pebble routing on expanders \cite{nenadov23routing}\footnote{This idea is already alluded to in \cite{bafnaMVY25quasilinear}, but is not necessary for their application}. This leaves an error controlled by the $d$-edge sampler guarantee of $X$. Our sampling bounds, which in the multiplicative regime are of the form $(\epsilon, \Theta(1), \epsilon \cdot \lambda^{\Omega(d)})$, provide the required guarantees.

Instantiating the tolerant routing protocol on constant-dimensional HDX (we use the Ramanujan complexes \cite{lubotzkySV05explicit}) and using the general connection between routing protocols and 2-CSP reductions, we obtain a 2-CSP reduction with a gap amplification $\delta \to \delta \pl n$ for any $\delta \leq 1/ \pl n$, while incurring an alphabet blowup of $\Sigma \to \Sigma^{\pl n}$. With tolerant routing protocols on HDX of dimension $d = \Theta(\log \log n)$, the $d$-edge sampler guarantees needed for the constant-regime amplification hold up to an absolute constant, yielding a reduction with gap amplification $\delta \to \min(\Omega(\delta \pl n), \Omega(1))$ at the cost of an alphabet blowup of $\Sigma \to \Sigma^{\exp(\poly (\log \log n))}$.

\begin{remark}
The main protocol studied in \cite{bafnaMVY25quasilinear} is the link-to-link routing protocol. In this protocol, messages encode the opinions held by vertices in a link about the assignment to the corresponding vertex of $X$. The messages are then routed via intersecting vertex links. The analysis in \cite[Claims 4.7--4.9]{bafnaMVY25quasilinear} incurs losses involving fractional powers of the edge corruption $\delta$, and do not provide the linear dependence on $\delta$ needed for our PCP reduction in the high-soundness regime. We believe that these losses can be improved to a bound linear in $\delta$, but we use clique-to-clique routing because it is simpler and requires no assumptions about the structure of the links of $X$.
\end{remark}

\subsubsection{An Almost-PCP Theorem via Composition}
We assume some familiarity with Dinur's framework for constructing PCPs via gap amplification \cite{dinur07the}, which alternates gap amplification with alphabet reduction via a different inner tester. Dinur's graph powering doubles the gap while increasing the alphabet from $\Sigma$ to $\Sigma^c$ for some constant $c$. In our setting, every application of the routine increases the gap by roughly $\log n$, but also increases the alphabet from $\Sigma$ to $\Sigma^{\pl n}$. 

In Dinur's case, the constant blowup allows her to compose and use the exponential-size Walsh-Hadamard tester as the inner tester, since the resulting size blowup is still $O(1)$. In our case, using the Walsh-Hadamard tester at every amplification round would incur an excessive, exponential size blowup. On the other hand, assuming a polynomial-size inner tester would essentially amount to already having a PCP theorem. Instead, we start with the subexponential-size PCP construction of \cite{amireddyBSSW26ideals}, obtaining a PCP of size $n^{\pl n}$. Each amplify-and-compose step increases the size by $s \to s \cdot \exp (\pl s)$ while increasing the gap by $\pl n$, and choosing the subexponential tester's exponent sufficiently small keeps the total size quasipolynomial over all amplification rounds.

To further reduce the size blowup, we use a recursive construction inspired by the construction of Dinur and Reingold \cite{dinurR06assignment}: the inner tester uses the same construction, assumed to exist inductively, on a smaller instance. To allow this recursive composition, we strengthen the 2-CSP reduction to an amplification routine for \textit{2-query assignment testers}. With modifications reminiscent of Dinur's extension of her 2-CSP amplification to assignment testers, our sampling bounds in all regimes yield assignment tester amplification with essentially the same parameters. See \cref{sec:gapamp} for details of this extension.

The assignment tester upgrade allows us to use the composition frameworks of \cite{dinurR06assignment} to alternate gap amplification with alphabet reduction by composition with the recursively constructed inner tester. Repeating this amplify-and-compose step $\Theta(\log n/ \log \log n)$ times raises the rejection parameter to $1/\pl n$, and one final application of the constant-regime amplification then yields a constant rejection parameter. The heuristic size bound is as follows: suppose that, for sizes $n \leq n_1$, we have constructed a PCP of size $n^{k(n)}$. Then, for sizes $n \leq 2^{\poly(n_1)}$, each amplify-and-compose step increases the size by $s \to s \cdot (\log s)^{O(k(n))}$ while increasing the gap by at least $\pl n$. Repeating this step $\frac{\log n}{\log \log n}$ times yields a size bound of $n \cdot ((\log n)^{O(k(n))})^{\log n/\log \log n} = n^{O(k(n))}$. Thus, the polynomial exponent increases by a constant factor as the supported instance size increases exponentially, yielding a final size bound of $n^{\exp(O(\log^\star n))}$.

Implementing this process presents several technical challenges, particularly controlling the instance sizes to ensure that the recursive construction remains sound. We discuss these challenges in \cref{sec:pcpproof}.

\paragraph{Degree Lower Bounds for HDX.} We highlight a related open question about HDX which is about determining the correct dependence of the degree (the number of faces contained in a single vertex), on the expansion and dimension parameters of the HDX. The length-two case of the expander hitting set lemma gives degree lower bounds for growing families of regular expanders \cite{alon86eigenvalues}. Similarly, by considering the neighborhood of a vertex and recursing on its link, our result implies that a growing family of bounded-degree \textit{hyper-regular} HDX, whose face degrees depend only on face size \cite{diksteinH24chernoff}, must have degree $\lambda^{-\Omega(d^2)}$.

However, all known constructions of bounded degree HDX \cite{lubotzkySV05ramanujan} \cite{kaufmanO23high} \cite{deI25high} are not hyper-regular and different vertices can have different degrees\footnote{One can make them hyper-regular \cite{friedgutI23hyper}, but this loses non-trivial factors in the degree.}; they are merely \textit{uniform} $d$-partite complexes, where every top-dimensional face has equal weight and have average degree (the number of top-dimensional faces divided by the number of vertices) and maximum degree at least $\lambda^{-\Omega(d^2)}$. This leads to the following natural open question,
\begin{question}\label{ques:partite-degree}
For fixed $d$ and any sufficiently small $\lambda$, are these constructions tight or is there a growing family of uniform $d$-partite $\lambda$-HDX with maximum degree at most $\lambda^{- o(d^2)}$?
\end{question} 
We note that it is easy to construct $d$-partite/two-sided HDX with average degree $\lambda^{-\Theta(d)}$, hence only a lower bound on the maximum degree remains open. Towards this, we summarize the following partial progress one can obtain using our concentration bounds, 
\begin{table}[H]
    \centering
    \renewcommand{\arraystretch}{1.4}
    \begin{tabular}{lcc}
        \hline
        \textbf{HDX type} & \textbf{Average degree} & \textbf{Max degree} \\
        \hline
        $\lambda$-two-sided & $\lambda^{-\Theta(d)}$ & $\geq \lambda^{-\Omega(d^2)}$ \\[0.5\baselineskip]
        $d$-partite $\lambda$-HDX & $\lambda^{-\Theta(d)}$ & {\renewcommand{\arraystretch}{1}\begin{tabular}[c]{@{}c@{}}
            $\geq \lambda^{-\Omega(d \log d)}$ 
        \end{tabular}} \\[0.5\baselineskip]
        \hline
    \end{tabular}
    \caption{Degree bounds for growing families of uniform HDX.}
    \label{tab:degree-bounds}
\end{table}

\paragraph{Organization of the paper.} In \cref{sec:prelims}, we introduce the concepts used in this work. In \cref{sec:hitting-set}, we derive upper and lower bounds on hitting probabilities. \Cref{sec:concentration} contains the proofs of the sampling results. Finally, in \cref{sec:pcpviarouting}, we discuss clique-to-clique routing, the assignment tester reduction, and their combination into a proof of the almost-PCP theorem. Auxiliary technical lemmas and deferred proofs appear in the appendix. In particular, \cref{sec:short-paths} generalizes a result of Nenadov \cite{nenadov23routing} to establish the existence of short routing paths on expanders, which is essential to our routing construction.

\paragraph{Concurrent work.} In independent and concurrent work, Das, Hopkins, Ray and Tung \cite{dasHRT26} established closely related hitting set and concentration bounds for HDX. Our hitting set proof follows a relatively similar strategy as theirs, however, our approaches to establish concentration differ substantially. They establish additive Chernoff bounds via a separate proof, while we establish a general reduction from (upper and lower) hitting set bounds to concentration bounds, which extends to the multiplicative regime.
\section{Preliminaries}
\label{sec:prelims}
In this section we formally introduce the notions and tools that will be used in our arguments.

\paragraph{Notation.}
The notation $[n]$ will denote the subset $\{1, 2, ..., n\}$. We refer to a bipartite graph as $(L, R, E)$ where $V = L \sqcup R$ are the set of vertices on the left and the right side. For a real valued function $f$, denote $(f)_+ := \max(f, 0)$, and for an event $E$, the notation $\one(E)$ is the \textit{indicator function} for the event. For two quantities $a, b$, the notation $a \lesssim b$ or $b \gtrsim a$ denotes $a \in O(b)$.

\subsection{Spectral Graph Theory}
Let $G$ be a graph with adjacency operator $A$ and diagonal degree matrix $D = \diag (\deg(v))$. In this work, we exclusively work with random walk operators. Therefore, all mentions of eigenvalues/singular values of a graph $G$ refers to the \textit{normalized eigenvalue/singular values}, which is defined with respect to the normalized adjacency matrix $D^{-1} A$ acting on $L^2(\pi)$.

Our analysis would need versions of the expander mixing lemma.
\begin{fact}\label{fact:eml}
Let $G = (V, E)$ be a graph with second largest singular value at most $\lambda$, and let $\pi$ be the stationary measure over $G$. Then for $f,g : V \to [0,1]$ with means $\mu:=\E_\pi f$ and $\nu:=\E_\pi g$,
\[
    |\E_{u,v\sim E}[f(u)g(v)]-\mu\nu|
    \leq\lambda\sqrt{\mu(1-\mu)\nu(1-\nu)}
    \leq\lambda\sqrt{\mu\nu}.
\]
Here, $(u,v)$ is sampled by first drawing $u$ from the stationary distribution on $V$ and then taking one step random walk from $u$ to sample $v$. Taking $f=\one_A$ and $g=\one_B$ gives the corresponding bound for sets $A,B\subseteq V$.

Let $G = (V, E)$ be a graph with second largest \textit{eigenvalue} at most $\lambda \geq 0$, and $\pi$ the stationary measure over $G$. Then, for $f : V \to [0,1]$ with $\E_\pi f = \mu$,
\[
    \E_{u, v \in E} [f(u) f(v)] \leq \mu^2 + \lambda \mu(1 - \mu) \leq \mu^2 + \lambda \mu
\]
In particular, for a set $S \subset V$, taking $f = \one_S$,
\[
    \Pr_{u, v \sim E} [u, v \in S] \leq \mu^2 + \lambda \mu (1 - \mu) \leq \mu^2 + \lambda \mu
\]
Let $G = (U, V, E)$ be a bipartite graph whose random-walk operator from $L^2(\pi_V)$ to $L^2(\pi_U)$ has second largest singular value at most $\lambda$, where $\pi_U,\pi_V$ are the stationary measures over $G$ conditioned on $U,V$. Then for $f : U \to [0,1]$ and $g : V \to [0,1]$ with means $\mu:=\E_{\pi_U}f$ and $\nu:=\E_{\pi_V}g$,
\[
    |\E_{u,v\sim E}[f(u)g(v)]-\mu\nu|
    \leq\lambda\sqrt{\mu(1-\mu)\nu(1-\nu)}
    \leq\lambda\sqrt{\mu\nu}.
\]
Here, $(u,v)$ is sampled by first drawing $u\sim\pi_U$ and then taking one step random walk from $u$ to sample $v\in V$. Taking $f=\one_A$ and $g=\one_B$ gives the corresponding bound for sets $A\subseteq U,B\subseteq V$.
\end{fact}

\subsection{Simplicial Complexes and High-Dimensional Expanders}
In this section, we provide the necessary background on simplicial complexes, in particular (spectral) high-dimensional expanders, which are the main focus of this work.

\subsubsection{Simplicial Complexes}
\paragraph{Basic definitions.} A (pure) $d$-dimensional \textit{simplicial complex} $(X, \pi)$ consists of two pieces of data. First, $X := \sqcup_{i = 0}^d X(i)$, a downward-closed set system on a discrete universe $[n]$, such that every maximal element is of the same size $d$. In this work we only study pure and simplicial complexes, so henceforth we drop the quantifier `pure', and sometimes `simplicial', for brevity. $X$ is graded by set size (also called the \textit{dimension}\footnote{Note that some works define $X(i)$ as the sets in $X$ of size $i + 1$.}): the elements of $X(i)$ are \textit{faces} $\tau$ such that $|\tau| = i$, also referred to as \textit{$i$-faces} or \textit{$i$-cliques}. By downward closure, $X$ is fully determined by $X(d)$. Elements of $X(1)$ are referred to as the \textit{vertices} of the complex, and we identify a vertex $v \in X(1)$ with the singleton set $\{v\} \in X(1)$, and when $d \geq 2$, elements of $X(2)$ are referred to as the \textit{edges} of the complex.

The second piece of data is $\pi := (\pi_i)_{i \in [d]}$, as a generalization of weighted graphs. For $i \in [d]$, $\pi_i$ is a probability distribution on $X(i)$, fully determined by $\pi_d$, a probability distribution on its maximal faces $X(d)$. This induces distributions $\pi_k$ on the $k$-faces $(X(k))$ of all dimensions as follows: $\pi_k(\tau) \propto \Pr_{\sigma \sim \pi_d} [ \tau \subset \sigma ]$, the probability that a maximal face drawn from $\pi_d$ contains $\tau$. We call $(X, \pi)$ \textit{uniform} if $\pi_d$ is the uniform distribution on its maximal faces. From now on, when the dimension of a face $\tau$ is understood from context, define $\pi(\tau):= \pi_{|\tau|}(\tau)$. In an abuse of notation, when working with a single complex, sometimes we drop $\pi$ and refer to the complex $(X, \pi)$ as $X$.

A trivial but useful example are the $n$-dimensional \textit{complete complexes} $C_n$ on $[n]$ for $n \geq 1$, which are defined over $[n]$ as follows: $C_n(n) = \{[n]\}$, and the distribution $\pi_n$ is the trivial distribution $\pi_n(\{[n]\}) = 1$. This induces a downward-closed set system of all subsets of $[n]$, and a subset $S \subset [n]$ of size $|S| = k$ corresponds to a $k$-face with $\pi_{k}(S) = \frac{1}{\binom{n}{k}}$.

\paragraph{Skeletons and links.} From a $d$-dimensional complex $X$, we can construct related simplicial complexes via taking skeletons and links. For $1 \leq k \leq d$, the $k$-dimensional \textit{skeleton} of $X$, denoted $X^{\leq k}$, is the $k$-dimensional complex obtained by truncating $X$ to its $k$-dimensional faces, and inheriting the distributions $(\pi_i)_{i \in [k]}$. In particular, for $k = 2$, the pair $(X(1), X(2))$ forms a graph called the \textit{induced graph} of $X$. 

Let $\tau$ be a face of \textit{codimension} $\codim (\tau) := d - \dim \tau = k$. Then, the \textit{link} $X_\tau$ of $(X, \pi)$ with respect to $\tau$, is the $k$-dimensional simplicial complex whose maximal faces are $\{\sigma \in X : \sigma \cap \tau = \varnothing \text{ and } \sigma \cup \tau \in X(d)\}$. The distribution on $X_\tau(k)$ is defined by $\pi_{\tau, k} (\sigma) \propto \pi_d(\tau \cup \sigma) \one(\tau \cup \sigma \in X(d))$. One can then check that $\pi_{\tau, i} (\sigma) \propto \pi_{d - k + i}(\tau \cup \sigma) \one(\tau \cup \sigma \in X(d - k + i))$.

\paragraph{Partite complexes.}A $d$-dimensional complex $X$ is \textit{$d$-partite} if its vertex set $X(1)$ can be partitioned as $X(1) = \sqcup_{i = 1}^d A_i$ such that for every $\tau \in X$ and every $i \in [d]$, $|\tau \cap A_i| \leq 1$. For a face $\tau \in X(i)$, we define its \textit{color}, $c(\tau) := \{i : \tau \cap A_i \neq \varnothing \} \subset [d]$, as the indices of the partition $A_i$ with a vertex in $\tau$. Because $X$ is $d$-partite, $c(\tau) \in \binom{[d]}{k}$ for any $\tau \in X(k)$. We sometimes drop the brackets when $|\tau| = 1$. The partite property is preserved on the links of $X$: if $X$ is $d$-partite and $\tau$ is a face with $\codim \tau = k$, then the link $X_\tau$ is $k$-partite. For a subset $C \in \binom{[d]}{k}$, we define $X(k)^C := \{\tau \in X(k) : c(\tau) = C \}$. When $X$ is equipped with measures $\pi_k$ and a subset $C \in \binom{[d]}{k}$ of $k$ distinct colors, we define $\pi_{k \mid C}$ to be the measure $\pi_k$ conditioned on the face having color $C$. As induced measures of $\pi_d$, for all $k < d$ the pushforward measure of $\pi_k$ into $\binom{[d]}{k}$ the set of color profiles is the uniform distribution, so $\pi_{k | C}(\tau) = \binom{d}{k} \pi(\tau) \one(c(\tau) = C)$ and $\Pr_{\tau\sim\pi_k}[c(\tau)=C]=1/\binom{d}{k}$ for every $C\in\binom{[d]}{k}$.

\paragraph{Operators on complexes.} Let $C_i$ denote the space of functions $f: X(i) \to \mathbb{R}$. We study two natural operators on $\{C_i\}_{i = 1}^d$: the down walk and the up walk. For $d \geq k > l > 0$, the \textit{up operator} $U_l^k: C_l \to C_k$ is the linear operator given by $(U_l^k f)(\sigma) = \E_{\tau \subset \sigma} f(\tau)$. Since the distribution of $\tau$ in $\sigma$ is uniform, this is simply the uniform average of the function over the $l$-faces contained in $\sigma$. The \textit{down walk} $D_l^k: C_k \to C_l$ is given by $D_l^k f(\tau) = \E_{\sigma \sim \pi_{k \mid \tau}} f(\sigma)$, where $\pi_{k \mid \tau}$ is the distribution over $k$-faces containing $\tau$. Equivalently, it is the average of $f$, specialized to the link $X_\tau$. It is known that the up and down walk are mutually adjoint under the $\pi$ inner product, that is, for $f \in C_l$ and $g \in C_k$, we have that $\inner{U_l^k f}{g}_{\pi_k} = \inner{f}{D_l^k g}_{\pi_l}$.

The $(k, l)$ \textit{down-up walk} $UD_l^k: C_k \to C_k$ is the operator composed of the down walk followed by the up walk, defined as $UD_l^k f := U_l^k(D_l^k f)$. Similarly, the $(l, k)$ \textit{up-down walk} $DU_l^k: C_l \to C_l$ is the operator composing the up walk and the down walk, so $DU_l^k f := D_l^k(U_l^k f)$.

\subsubsection{High-dimensional Expanders} 
High-dimensional expanders (HDX) are complexes with strong expansion properties. In this work, we focus on spectral expansion, which generalizes the spectral expansion of graphs.

\begin{definition}
A $d$-dimensional complex $X$ is a \textit{$\lambda$-one-sided HDX} if, for every face $\tau \in X$ of $\codim \tau \geq 2$, the induced graph of every link $(X_\tau(1), X_\tau(2))$ has second eigenvalue at most $\lambda$. $X$ is a \textit{$\lambda$-two-sided HDX} if $(X_\tau(1), X_\tau(2))$ has second singular value at most $\lambda$. If $X$ is $d$-partite, $X$ is a \textit{$d$-partite $\lambda$-HDX} if for every pair of colors $i \neq j \in [d]$ and $\tau \in X(k)$ with $c(\tau) \cap \{i, j\} = \varnothing$, the second singular value of the bipartite graph $(X_\tau^i(1) \sqcup X_\tau^j(1), X_\tau^{\{i, j \}} (2))$ in every link is at most $\lambda$. 
\end{definition}

\begin{remark}
    The condition of $X$ being a $d$-partite $\lambda$-HDX implies that $X$ is also a $\lambda$-one-sided HDX as a special case of \cref{prop:face-complex-evs}, taking $k = 1$.
\end{remark}

We use the following fact that the skeleton of a one-sided HDX is a two-sided HDX, incurring a $\frac{1}{d-s+1}$ factor.

\begin{fact}\label{fact:skeleton-two-sided}
Let $X$ be a $d$-dimensional $\lambda$-one-sided HDX, and let $2\leq s\leq d$. Then $X^{\leq s}$ is an $\alpha_s$-two-sided HDX, where
\[
    \alpha_s := \max \left \{\lambda, \frac{1}{d-s+1} \right\}.
\]
\end{fact}

We state here a corollary of local spectral expansion due to Gur, Lifschitz and Liu \cite{gurLL21hypercontractivity}, which states that the \textit{swap walk} (also known in the literature as the \textit{complement walk}) defined on higher faces of the complex maintains good expansion.

\begin{fact}\label{fact:swap-walk}
Let $X$ be a $d$-dimensional $\lambda$-two-sided HDX, and $k, \ell > 0$ with $k + \ell \leq d$. Then, the bipartite graph $M := (X(k), X(\ell), X (k + \ell))$ with weights induced by $\pi_{k + \ell}$ has second singular value bounded by
$$\lambda_2(M) \leq \sqrt{k \cdot \ell} \cdot \lambda$$
Let $X$ be a $d$-partite $\lambda$-HDX. Let $I, J \subset [d]$ be disjoint such that $|I| = k$ and $|J| = \ell$, with $k + \ell \leq d$. Then, the bipartite graph $M^{I,J} := (X^I(k), X^J(\ell), X^{I \cup J} (k + \ell))$ with weights induced by $\pi_{k + \ell \mid I \cup J}$ has second singular value bounded by
\[ \lambda_2(M^{I,J}) \leq \sqrt{k \cdot \ell} \cdot  \lambda \]
\end{fact}

Another useful property of a $\lambda$-HDX is that its down-up walk has an expansion very close to that of the down-up walk on a complete complex. This is formalized by the following lemma, due to Alev and Lau \cite{alevL20improved}.

\begin{fact}\label{fact:du-spectral-gap}
Let $X$ be a $d$-dimensional $\lambda$-one-sided HDX, and $1 \leq k < d$. Then the $(d, k)$ down-up walk satisfies
\[ \lambda_2 (U_k^d D_k^d) \leq (1 + \lambda)^{d - k} \cdot \frac{k}{d} \]
\end{fact}

\paragraph{Faces complex and its properties.} The faces complex, defined in Dikstein and Dinur \cite{diksteinD24swap} is a simplicial complex built from the $k$-faces of a complex $X$.
\begin{definition}
Let $X$ be a $d$-dimensional simplicial complex, and $k \leq d$. The \textit{faces complex} $F^k(X)$ is a $\lfloor d / k \rfloor$ dimensional complex. Its vertices are elements of $X(k)$, and its faces are unordered collections of pairwise disjoint subsets that forms a face in $X$:
\[
    F^k(X)(\lfloor d/k \rfloor) := \{ \{\tau_i\}_{i = 1}^{\lfloor d / k \rfloor} : \tau_i \in X(k), \tau_i \cap \tau_j = \varnothing \text{ for all } i \neq j \in [\lfloor d / k \rfloor], \cup_{i = 1}^{\lfloor d / k \rfloor} \tau_i \in X(k \lfloor d / k \rfloor ) \}
\]
Its top weights are proportional to the weight of the faces in $X$, so $\pi_{F^k(X)}((\tau_i)_{i = 1}^{\lfloor d / k \rfloor}) \propto \pi_X( \cup_{i = 1}^{\lfloor d / k \rfloor} \tau_i)$.
\end{definition}

In the special case where $X$ is the complete complex, one recovers the swap complex studied in \cite{diksteinH24chernoff}.

Applying \cref{fact:swap-walk}, and as observed in \cite{diksteinD24swap}, if $X$ is a $\lambda$-two-sided HDX, then $F^k(X)$ is a $k\lambda$-two-sided HDX.

For use to partite complexes, we strengthen the result to one-sided expansion by relating its expansion to the expansion of the Kneser graph. We recall its definition below.

\begin{definition}
    For $1 \leq k \leq n$, the \textit{Kneser graph} $KG(n,k)$ is the graph $G = (V,E)$ where $V = \binom{[n]}{k}$ the $k$-subsets of $[n]$, and edges between two disjoint subsets, so $E = \{S_1, S_2 : S_1 \cap S_2 = \varnothing \}$
\end{definition}

\begin{restatable}{proposition}{facecomplexevs}\label{prop:face-complex-evs}
    Let $X$ be a $d$-partite $\lambda$-HDX, and $1 \leq k \leq d/2$, for $d \geq 3$. Then, the second eigenvalue $\lambda_2$ of the graph $(F^k(X)(1), F^k(X)(2))$ satisfies
    \[
        \lambda_2 \leq \max\left( k \lambda, \lambda_2(KG(d, k)) \right)  = \max\left( k \lambda, \frac{k( k -1)}{(d - k)(d - k -1)} \right)
    \]
\end{restatable}

As a direct corollary, applying the same argument in the links of $F^k(X)$, lower-dimensional skeletons of $F^k(X)$ are good one-sided expanders.

\begin{corollary}
    Let $X$ be a $d$-partite $\lambda$-HDX, $1 \leq k \leq d/2$, and let $t \geq 1$ be such that $tk < d$. Then, the $t$-dimensional skeleton of the face complex $F^k(X)^{\leq t}$ is a $\lambda'$-one-sided HDX, where
    \[
        \lambda' \leq \max \left(k \lambda, \frac{k( k -1)}{(d - (t - 1)k)(d - (t - 1)k -1)}\right)
    \]
\end{corollary}

\paragraph{Explicit Construction of HDX:}
For applications to routing and CSPs, we require that the complex $X$ be a $d$-partite $1/ \poly \log n$-HDX or a $1/ \poly \log n$-two-sided HDX, can be constructed with dimension up to $\poly \log \log n$, and that the distribution on the top faces of the complex is uniform. This can also be satisfied by the HDX constructions of \cite{kaufmanO23high}, with possibly different dependences on the degree.

\begin{fact}\label{fact:lsv-complex-props}
   For any $c \in \Z^+$ and for every large enough $n$, for any $d \leq c \cdot \log \log n$ and prime $q \leq \exp((\log \log n)^c)$, there exists a $d$-dimensional complex $X$ such that $n \leq |X(1)| \leq q^{O(d^2)} n$ such that it can be constructed in $\poly(n)$ time with the following properties:

    \begin{enumerate}
        \item The distribution on the top $d$-faces is uniform,
        \item $X$ is a $d$-partite $O(\frac{1}{\sqrt{q}})$-HDX,
        \item Every vertex of $X$ is contained in at most $q^{O(d^2)}$ $d$-cliques.
    \end{enumerate}
\end{fact}

\section{Hitting Set Bounds on HDX}
\label{sec:hitting-set}
In this section we show our hitting set bounds for general $k$-faces of HDX. In the first subsection, we derive upper tail bounds, and in the second subsection we derive lower tails.

\subsection{Upper Tail Bounds}
We start by formalizing the proof sketch in the proof overview, generalizing it to bounded functions, and strengthening it to partite complexes to handle unequal means in different colors. Its proof follows the same strategy, except for the choice of upper bound and a different analysis of the function.

\begin{remark}
The finer bound for the partite case can be seen as an analog of allowing different sets in the expander hitting set lemma, as a two-sided complex can be transformed to its \textit{partitification}, a generic way to transform a complex to a partite one by taking copies of its vertices. For a $\lambda$-two-sided HDX, its partitification is a $d$-partite $\lambda$-HDX, see eg. \cite{hopkins25hypercontractivity}, and so the bounds also apply.
\end{remark}

\begin{lemma}\label{lem:upper-tail}
Let $X$ be a $d-$dimensional $\lambda$-one-sided HDX for some $\lambda \geq 0$, and let $f : X(1) \to [0, 1]$ with mean $\E_\pi f := \mu$. Then,
\[ \E_{\tau \in X(d)}[ \prod_{v \in \tau} f(v)] \leq \mu(\mu + d \lambda)^{d - 1}. \]
If $X$ is a $d$-partite $\lambda$-HDX, let $\mu_i:=\E_{\pi_{1\mid\{i\}}}f$ for $i\in[d]$, the finer bound
\begin{equation}
    \label{eq:partite-upper-tail}
    \E_{\tau\sim\pi_d}\left[\prod_{v\in\tau}f(v)\right]
    \leq\frac1d\sum_{i=1}^d\mu_i\prod_{j\ne i}(\mu_j+d\lambda).
\end{equation}
holds.
\end{lemma}
\begin{proof}[Proof of the one-sided bound]
 Induct on $d$, the dimension of the complex. When $d = 1$ the claim is immediate. For $d \geq 1$, let $c_d(\mu)$ be the least upper bound for the quantity $\E_{\tau \in X(d)}[ \prod_{v \in \tau} f(v)]$. The maximizer $f := f_\mu$ exists for every $\mu$ by compactness of the domain, and as a function of $\mu$, $c_d$ is continuous and $d$-Lipschitz, since from a maximizer $f$ for $\mu$ for some $\mu > 0$, one can perturb $f \pm \epsilon \one(v)$ for $f(v) \in (0, 1)$, which changes the mean by $\pm \epsilon \cdot \pi(v)$ and the value of $c_d$ by at most $d \cdot \epsilon \cdot \pi(v)$. Thus $c_d$ is differentiable almost everywhere.
 
 Now we claim that we can take the derivative for $c_d(\mu)$ to be 
 
 \begin{equation}
 \label{eq:ub-derivative}
    \frac{d}{d \mu} c_d(\mu) \leq d (\mu + \lambda)(\mu + d \lambda)^{d - 2}
 \end{equation}

 Then, since the smoothness properties of $c_d$ above allows integration and we can take $c_d(0) = 0$, we get $c_d(\mu) \leq \mu(\mu + d \lambda)^{d - 1}$, completing the proof.
 
 It is left, then, to show \cref{eq:ub-derivative}. To show this, let $f$ be the function achieving the maximum of $c_d(\mu)$ for a fixed $\mu \in (0,1)$.
 
 If $\mu = 0$, then $f = 0$ and so  $c_d(0) = 0$. If $\mu > 0$, then, similarly we claim there exists some $v$ such that $f(v) > 0$ and $\mu_v := \E_{w \sim X_v(1)} f(w) \leq \mu + \lambda$. Assuming this, we have that for small enough $\epsilon$, we have, for $f_\epsilon := f - \epsilon \one(v)$,
\begin{align*}
    c_d(\mu) & := \E_{\tau \in X(d)}[ \prod_{v \in \tau} f(v)] \\
    & = \E_{\tau \in X(d)}[ \prod_{v \in \tau} f_\epsilon(v)] + d \cdot \epsilon \cdot \pi(v) \E_{\sigma \in X_v(d - 1)}[ \prod_{w \in \sigma} f_\epsilon(w)] \\
    & \leq c_d(\mu - \epsilon \pi(v)) + d \cdot \epsilon \cdot \pi(v) \cdot (\mu + \lambda)(\mu + d \lambda)^{d - 2}
\end{align*}
where we use the induction hypothesis in the last inequality. This implies that $\frac{d}{d \mu} c_d(\mu) \leq d (\mu + \lambda)(\mu + d \lambda)^{d - 2}$ by the induction hypothesis, proving \cref{eq:ub-derivative}.

It remains to justify the existence a $v$ such that $\mu_v \leq \mu + \lambda$. This follows with essentially the same argument as in the proof overview. Suppose, for every such $v$, $\mu_v > \mu + \lambda$. Then
\begin{align*}
    \E_{uv \sim X(2)}[f(u)f(v)] & = \E_{u \sim X(1)}f(u) \left[\E_{v \sim X_v(1)} f(v) \right] \\
    & > \E_{u \sim X(1)}f(u) (\mu + \lambda) \\
    & \geq \mu(\mu + \lambda)
\end{align*}
On the other hand, \cref{fact:eml} yields $\E_{uv \sim X(2)}[f(u)f(v)] \leq \mu (\mu + \lambda)$, a contradiction. This completes the proof.
\end{proof}

\begin{proof}[Proof of the partite bound]
The linear bound in every coordinate allows the direct inductive argument, similar to the proof overview, to work. We induct on $d$ and then on $|\supp f|$, where the base cases $d = 1$ and $f = 0$ are trivial. For a nonnegative vector $\vec{\mu}$, let $c_d(\mu)$ be the polynomial on the right hand side of \cref{eq:partite-upper-tail}.

Consider the color $i$ with maximum mean $\mu_i$. For $v\in\supp f$ of color $i$, let $\vec{\mu_v}$ be the conditional means vector on the link $X_v$, so $(\vec{\mu_v})_j := \E_{w\sim\pi_{v,1} \mid c(w)=j}f(w)$ for $j \neq i$. Letting $f_{-v}:=f-f(v)\one(v)$ and $h_v:=\pi_{1\mid\{i\}}(v)f(v)$, we have
\begin{align*}
    \E_{\tau \sim \pi_d} \left[ \prod_{w \in \tau} f(w) \right]
    & = \E_{\tau\sim\pi_d} \left[ \prod_{w \in \tau} f_{-v}(w) \right]
      +h_v \E_{ \sigma \sim \pi_{v,d-1}} \left[ \prod_{w \in \sigma} f(w) \right]\\
    &\leq c_d(\vec{\mu} - h_v \vec{e_i} ) + h_v c_{d-1}(\vec{\mu_v}),
\end{align*}
where $\vec{e_i}$ is the $i$th coordinate vector. The first term is bounded by the induction hypothesis since $|\supp f_{-v}|<|\supp f|$, and the second term is bounded by the induction hypothesis on $d$. The analogous inductive claim is the existence of a vertex $v \in \supp f$ of color $i$ such that $c_{d-1}( \vec{\mu_v} ) \leq c_{d-1}(\vec{\mu_{-i}} + \lambda \one)$. This can be shown by Jensen's inequality on the weighted measure $\tilde\pi(v) \propto \pi_{1\mid\{i\}}(v)f(v)$ and averaging, as follows. By \cref{fact:eml}, for $j \neq i$,
\[
    \E_{v \sim \tilde\pi}(\vec{\mu_v})_j \leq \mu_j + \lambda \sqrt{\frac{\mu_j}{\mu_i}} \leq \mu_j + \lambda
\]
In order to apply Jensen, we will need that $c_d$ is increasing and log-concave. To see log-concavity, we can decompose $c_d$ as
\[
    c_d(\vec{\mu})=\frac{1}{d} \prod_j( \mu_j+ d \lambda) \left(\sum_j\frac{\mu_j}{\mu_j+d \lambda}\right)
\]
is a product of positive log-concave functions, since the final sum is concave and hence log-concave. 
Now, if $c_{d-1}(\vec{\mu_v}) = 0$ for some $v$, then the claim is satisfied. Otherwise, Jensen's inequality and monotonicity give
\[
    \E_{v\sim \tilde{\pi}} \log c_{d-1}(\vec{\mu_v}) \leq \log c_{d-1} \left(\E_{v\sim\tilde\pi} \vec{\mu_v} \right)
    \leq\log c_{d-1}(\vec{\mu}_{-i}+\lambda \one),
\]
so averaging gives the required vertex $v$.

Finally, differentiation gives $\partial_i c_d(\mu)=c_{d-1}(\mu_{-i}+\lambda \one)$. Since $c_d$ is affine in the $i$-th coordinate, the bound becomes
\[
    \E_{\tau\sim\pi_d}\left[\prod_{w\in\tau}f(w)\right] \leq c_d(\mu-h_v \vec{e_i} )+h_v\partial_i c_d(\vec{\mu}) =c_d(\vec{\mu}),
\]
completing the proof.
\end{proof}

A straightforward application of the above to the faces complex $F^k(X)$ for two-sided HDX and $d$-partite $\lambda$-HDX and its links (\cref{prop:face-complex-evs}) yield the following.

\begin{corollary}\label{cor:faces-containment}
Let $X$ be a $d$-partite $\lambda$-HDX for $\lambda \geq 0$, and let $1 \leq k,t$ with $t \geq 2$ and $tk \leq d$. Let $f : X(k) \to [0,1]$ have mean $\E f = \mu$. Then, for $(\tau_i)_{i \in [t]} \sim F^k(X)(t)$, 
\[
    \E_{(\tau_i)}\left[\prod_{i=1}^t f(\tau_i)\right]
    \leq \mu \left( \mu + t \max\{k \lambda,\gamma_t\} \right)^{t-1}.
\]
where $\gamma_t := \frac{k(k-1)}{(d-(t-1)k)(d-(t-1)k-1)}$ is the second eigenvalue of the Kneser graph $K(d - (t - 2)k,k)$.

For a $d$-dimensional $\lambda$-two-sided HDX, the bound holds with tail $\mu(\mu + tk \lambda)^{t - 1}.$
\end{corollary}

We next derive a small-set hitting set bound on a $d$-partite $\lambda$-HDX, which lets us not lose factors of $\frac{k^2}{d^2}$. The idea is to consider random restrictions of disjoint color subsets of $F^k(X)$, which is a  $d/k$-partite $k \lambda$-HDX, and thus \cref{lem:upper-tail} holds in this case without $\frac{k^2}{d^2}$. The issue however, is that the average of $f$ need not be uniform across color classes, since at every step we are conditioning that the color of the next face is disjoint from the color of previously sampled faces. However, since the measure over all color classes is uniform, and $f$ is positive, we can argue via law of total probability that the conditional average of $f$ cannot increase much after removing the sampled color classes. The form of the constant $C_t$ comes from the fact that, after $(t - 1)k$ faces, the fraction of faces left is $\frac{\binom{d - (t - 1)k}{k}}{\binom{d}{k}} \approx \left(1 - \frac{tk}{d} \right)^k \approx \exp\left(- \Omega \left(\frac{tk^2}{d}\right) \right)$.

\begin{proposition}\label{prop:partite-containment}
Let $X$ be a $d$-partite $\lambda$-HDX for $\lambda \geq 0$, $1 \leq k,t$ with $t \geq 2$ and $tk \leq d$, and $f : X(k) \to [0,1]$ with $\E f = \mu$. Then, letting $(\tau_i)_{i \in [t]} \sim F^k(X)(t)$,
\[
    \E_{(\tau_i)}\left[\prod_{i=1}^t f(\tau_i)\right]
    \leq \mu\left(C_t \mu + tk\lambda \right)^{t-1}.
\]

for $C_t:=\exp\left(\frac{tk^2}{2(d-tk+1)} \right)$

\end{proposition}
\begin{proof}
For a color set $I \in \binom{[d]}{k}$, define the conditional mean $\mu_I := \E_{\pi_{k\mid I}} f$. Then $\E_I\mu_I=\mu$. By the tower property of $\pi$, the distribution on $F^{k}(X)(t)$ is equivalent to sampling $I \sim \binom{[d]}{tk}$, then sampling a face $\tau \sim X^I(tk)$ and partition $\sqcup_{i = 1}^t I_i = I$ independently, then outputting $(\tau_{I_i})$. Thus the left hand side is equal to
\[
    \E_{I} \E_{(I_i)} \E_{\tau \sim X^I(tk)} \left[ \prod_{i=1}^t f(\tau_{I_i}) \right]
\]
Now fix $I$ and $(I_i)$, and consider the face complex $F^k(X)^{(I_i)}$ restricted to those colors. By \cref{fact:swap-walk}, $F^k(X)^{(I_i)}$ is a $t$-partite $k \lambda$-HDX, and the mean of $f$ in its $i$th part is $\mu_{I_i}$. Thus, the partite bound \eqref{eq:partite-upper-tail} from \cref{lem:upper-tail} implies that 
\begin{equation} \label{eq:smallmean-partite}
    \E_{I} \E_{(I_i)} \E_{\tau \sim X^I(tk)} \left[ \prod_{i=1}^t f(\tau_{I_i}) \right] \leq \frac{1}{t} \E_{I} \E_{(I_i)} \sum_{i = 1}^t \mu_{I_i} \prod_{j \neq i} (\mu_{I_j} + tk \lambda) = \E_{I} \E_{(I_i)} \mu_{I_1} \prod_{i = 2}^t (\mu_{I_i} + tk \lambda),
\end{equation}
with the last equality holding by symmetry of the distribution $(I_i)$. The distribution $(I, (I_i))$ is equivalent to the uniform distribution over $\binom{[d]}{k,\dots,k}$, and we compare them with independent sampling over $\otimes_{i = 1}^t \binom{[d]}{k}$ by paying a collision factor. For $1 \leq q \leq t$ and independent uniform $I_1, \dots, I_q \sim \otimes_{i = 1}^q \binom{[d]}{k}$, $\E\prod_i\mu_{I_i}=\mu^q$, while the probability that they are pairwise disjoint is $\prod_{i = 1}^{q-1} \frac{\binom{d - ik}{k}}{\binom{d}{k}} \geq \left( \sqrt[t-1]{\prod_{i = 1}^{t-1} \frac{\binom{d - ik}{k}}{\binom{d}{k}}} \right)^{q - 1} =: \frac{1}{\widehat C_t^{q-1}}$, where the second line is the geometric average of the product $\frac{\binom{d - ik}{k}}{\binom{d}{k}}$ over $i \in [t]$. Thus, the law of total probability gives
\[
    \E_I \E_{I_i} \prod_{i = 1}^{q} \mu_{I_i} \leq \widehat C_t^{q - 1} \cdot \mu^q
\]
Putting things together and expanding \cref{eq:smallmean-partite}, we have
\begin{align*}
    \E_{I} \E_{(I_i)} \mu_{I_1} \prod_{i = 2}^t (\mu_{I_i} + tk \lambda)
    &\leq\sum_{q=1}^t\binom{t-1}{q-1} (tk\lambda)^{t-q} (\widehat C_t^{q - 1} \mu^q)\\
    &\leq\mu\left(\widehat C_t\mu + tk\lambda \right)^{t-1}.
\end{align*}
Finally, $\log(1+x)\leq x$ gives
\begin{align*}
    \log\widehat C_t
    &=\frac1{t-1}\sum_{j=1}^{t-1}\sum_{h=0}^{k-1}
        \log\left(1+\frac{jk}{d-jk-h}\right)\\
    &\leq\frac{k^2}{(t-1)(d-tk+1)}\sum_{j=1}^{t-1}j
    =\frac{tk^2}{2(d-tk+1)},
\end{align*}
which proves the bound on $\widehat C_t$.
\end{proof}

\subsection{Lower Tail Bounds}

This section shows lower tail bounds for $\lambda$-two-sided HDX. We first show the bound on vertices.

\begin{lemma}\label{lem:lower-tail}
Let $X$ be a $d$-dimensional $\lambda$-two-sided HDX, and $f: X(1) \to [0, 1]$ with mean $\E f = \mu$. Then, it holds that
\[ 
    \E_{\tau \in X(d)} \left[\prod_{v \in \tau} f (v) \right] \geq \prod_{i = 1}^d (\mu - (i - 1) \lambda)_+
\]
\end{lemma}

\begin{proof}
The proof goes by induction on $d$. When $d = 1$, the statement immediately follows, as $f$ has expectation $\mu$. We can also assume $\mu > 0$ as the statement is trivial for mean zero $\mu$. Now suppose the statement holds for $d > 1$. For a vertex $v$, let $\mu_v := \E_{w \sim X_v(1)} [f(w)]$ be the conditional mean of $f$ in the link of $v$. Expand the product as follows
\begin{align*}
    \E_{\tau \in X(d)} \left[\prod_{v \in \tau} f (v) \right] & = \E_{v \in X(1)} \left[f(v) \E_{\sigma \in X_v(d - 1)} \prod_{w \in \sigma} f (w) \right] \\
    & \geq \E_{v \in X(1)} \left[f(v) \prod_{i = 1}^{d -1} (\mu_v - (i - 1) \lambda)_+ \right]
\end{align*}
where the second line follows via induction on the link $X_v$, which is $d -1$ dimensional. The observation is that for positive $x$, the function $x \to  \prod_{i = 1}^{d -1} (x- (i - 1) \lambda)_+$ is convex, which lets us apply Jensen on the weighted measure $\tilde{\pi}(v) \propto \pi(v) f(v)$. By Jensen's inequality,
\begin{align*}
    \E_{v \sim \tilde{\pi}} \left(\prod_{i = 1}^{d -1} (\mu_v - (i - 1) \lambda)_+ \right) & \geq \prod_{i = 1}^{d - 1} \left( \left(\E_{v \sim \tilde{\pi}} \mu_v \right) - (i - 1) \lambda \right)_+
\end{align*}
Finally, \cref{fact:eml} yields that $\left(\E_{v \sim \tilde{\pi}} \mu_v \right) \geq \frac{\mu(\mu - \lambda)}{\mu} = \mu - \lambda$. Substituting, noting that the function $x \to  \prod_{i = 1}^{d -1} (x- (i - 1) \lambda)_+$ is monotone, and rearranging yields
\begin{align*}
    \E_{\tau \in X(d)} \left[\prod_{v \in \tau} f (v) \right] & \geq \mu \prod_{i = 1}^{d -1} ( \mu - \lambda - (i - 1) \lambda)_+ \\
    & = \prod_{i = 1}^d (\mu - (i - 1) \lambda)_+
\end{align*}
completing the proof.
\end{proof}

As a direct corollary, we have the following lower tail bound to the faces complex of any two-sided HDX.

\begin{corollary}
\label{cor:kneser-tail}
    Let $X$ be a $\lambda$-two-sided HDX for $\lambda \geq 0$, $1 \leq k,t$ with $t \geq 2$ and $tk \leq d$, and $f : X(k) \to [0,1]$ have mean $\E f = \mu$. Then, for $(\tau_i)_{i \in [t]} \sim F^k(X)(t)$, 
\[
    \E_{(\tau_i)}\left[\prod_{i=1}^t f(\tau_i)\right] \geq \mu \left( \mu - (t - 1)k \lambda \right)_+^{t-1}.
\]
\end{corollary}

\section{Chernoff Bounds for HDX}
\label{sec:concentration}

In this section we prove Chernoff bounds for bounded functions on $k$-faces of an HDX. Throughout this subsection, for $f : X(k) \to [0,1]$, let $\overline{f}(\sigma) := \E_{\tau \in \binom{\sigma}{k}} f(\tau)$ be the uniform average of $f$ on the $k$-faces of $\sigma$.

We begin with the reduction from hitting to concentration. This is an analog of the hitting-to-concentration lifting framework of \cite{impagliazzoK10constructive}, where we apply it to the faces complex $F^k(X)$ to reduce dependence between $k$-faces.
\begin{theorem}
    \label{thm:sampling-bound}
    Let $1 \leq k < d$, and let $X$ be a $d$-dimensional complex. Fix $\lambda \geq 0$ and $0 \leq \mu < \varepsilon \leq 1$, and let $f:X(k)\to[0,1]$ satisfy $\E_{\pi_k}f\leq\mu$. For every integer $t \geq 1$ satisfying $kt < d$, it holds that
    \[
        \Pr_{\sigma\sim\pi_d}\left[\overline f(\sigma)\geq\varepsilon\right]
    \leq \frac{\mu}{\varepsilon}
        \left(\frac{B_t}{(\varepsilon-\beta_t)_+}\right)^{t-1}
    \]
    and the following choices of $B_t$ are valid:
    \begin{center}
    \renewcommand{\arraystretch}{1.4}
    \begin{tabular}{l|l}
        \normalfont Assumption on $X$ & \normalfont Upper Bound $B_t$ \\
        \hline
        $\lambda$-two-sided HDX & $\mu+tk\lambda$ \normalfont (\cref{cor:faces-containment}) \\
        $\lambda$-one-sided HDX & $\mu+tk\alpha_t$ \normalfont (\cref{fact:skeleton-two-sided})\\
        $d$-partite $\lambda$-HDX & $C_t\mu+tk\lambda$ \normalfont (\cref{prop:partite-containment})
    \end{tabular}
    \end{center}
    Here
    \[
        \alpha_t := \max\left\{\lambda,\frac{1}{d-tk+1}\right\}, \qquad
        \beta_t := \frac{(t-1)k}{d-(t-1)k} < \varepsilon,
        \qquad
        C_t := \exp\left(\frac{tk^2}{2(d-tk+1)}\right).
    \]
\end{theorem}

\begin{proof}
Without loss of generality, assume $\E f = \mu$. For $t = 1$, the bound follows directly by Markov's inequality, so we assume $t \geq 2$. Let $f: X(k) \to [0,1]$ be a function on $X(k)$ with mean $\E f = \mu$. It corresponds to a function $\tilde{f}:  F^k(X)(1) \to [0,1]$ with the same mean in the natural way. From the last section, we obtain that
\begin{equation}\label{eq:upper-face-tail}
\E_{(\tau_i)_{i = 1}^t} \left[\prod_{i = 1}^t f(\tau_i) \right] \leq \mu B_t^{t -1}
\end{equation}
On the other hand, by the tower property of $\pi$, the induced distribution on $F^k(X)(t)$ is analogous to sampling $(\tau, \{S_i \}_{i \in [t]})\sim X(d) \otimes \binom{d}{k, \dots, k}$ and outputting $(\tau_{S_i})_{i \in [t]}$. 

So, call $\tau \sim X(d)$ \textit{bad} if $\E_{S_i \sim \binom{d}{k}} f(\tau_{S_i}) \geq \varepsilon$. The observation is that conditioned on $\tau$ being bad, it holds that
\[ \E_{(S_i)_{i \in  [t]} \sim \binom{d}{k, \dots, k}} \left[\prod_{i = 1}^t f (\tau_{S_i}) \right] \geq \varepsilon \left(\varepsilon - \frac{(t-1)k}{d-(t-1)k} \right)_+^{t - 1} = \varepsilon \left(\varepsilon - \beta_t \right)_+^{t - 1}, \]
by an application of \cref{cor:kneser-tail} on the $t$-dimensional skeleton of the faces complex of $C_d$, noting that it is a two-sided $\frac{k}{d-(t-1)k}$-HDX from an application of \cref{fact:kneser-graph-props} to its links. This lets us upper bound $\Pr_{\tau \sim X(d)}[\tau \text{ bad}]$ as follows:
\begin{align*}
    \E_{(\tau_i)_{i = 1}^t} \left[\prod_{i = 1}^t f(\tau_i) \right] & = \E_{\tau \in X(d)} \E_{(S_i)_{i \in [t]} \sim \binom{d}{k, \dots, k}} \left[\prod_{i = 1}^t f (\tau_{S_i}) \right] \\
    & \geq \E_{\tau \sim X(d)} \left[\left( \E_{(S_i)_{i \in [t]} \sim \binom{d}{k, \dots, k}}  \left[\prod_{i = 1}^t f (\tau_{S_i}) \right] \right) \one(\tau \text{ bad} ) \right] \\
    & \geq \E_{\tau \sim X(d)} \left[ \left( \varepsilon \left(\varepsilon - \beta_t \right)_+^{t - 1} \right) \one(\tau \text{ bad} ) \right] \\
    & = \left(\varepsilon \left(\varepsilon - \beta_t \right)_+^{t - 1} \right) \Pr_{\tau \sim X(d)}[\tau \text{ bad}]
\end{align*}
Where in the second line, we use the law of total probability and nonnegativity of $f$, and the third line uses the observation in the previous paragraph. Substituting \cref{eq:upper-face-tail} to the above and rearranging completes the proof.
\end{proof}

Choosing $t$ in \cref{thm:sampling-bound} gives the following two corollaries. Their proofs, which are obtained by optimizing the bounds over $t$, are deferred to \cref{sec:sampling-corollary-proofs}.

\subsection{Multiplicative Chernoff Bounds}
We first state a bound which retains a factor of $\mu$, and is useful when $\mu$ is small compared to the threshold $\epsilon$.

\begin{restatable}{corollary}{multregime}\label{cor:multiplicative-regime}
Let $1 \leq k < d \leq D$, and let $X$ be a $D$-dimensional complex that is either a $\lambda$-two-sided HDX or a $D$-partite $\lambda$-HDX, where $0<\lambda\leq d^{-4}$. Let $0 < \mu < \epsilon \leq 1$ satisfy $\mu\leq d^2\lambda$ and $\epsilon \geq \frac{8k}{d}$, and let $f:X(k)\to[0,1]$ satisfy $\E f\leq\mu$.
In the two-sided case,
\[
    \Pr_{\sigma\sim\pi_d}\left[\overline f(\sigma)\geq\epsilon\right]
    \leq\frac{\mu}{\epsilon}\lambda^{\epsilon d/(64k)}.
\]
Thus, $X$ is a $d$-vs-$k$ $(\mu, \epsilon, \frac{\mu}{\epsilon}\lambda^{\epsilon d/(64k)})$ sampler. For fixed $k,\epsilon$ and sufficiently large $d$, the same conclusion holds in the partite case.
\end{restatable}
The bound retains linear dependence on $\mu$ while improving Markov's inequality by the factor $\lambda^{\Omega(\epsilon d/k)}$.

\subsection{Additive Chernoff Bounds}
Here we state a bound that is relevant in the additive regime, where the mean and error is constant.

\begin{restatable}{corollary}{addregime}\label{cor:additive-regime}
Let $1 \leq k < d \leq D$, and $X$ be a $D$-dimensional $\lambda$-one-sided HDX, for some $\lambda \geq 0$. Let $0 < \mu < \mu + \epsilon \leq 1$. For every $f : X(k) \to [0,1]$ with $\E f = \mu$, it holds that
\[
    \Pr_{\sigma \sim \pi_d}\left[| \overline{f}(\sigma) - \mu| \geq \epsilon\right]
    \leq 2 \cdot \exp\left(-\frac{\epsilon^2}{64 \max\{k\lambda, k/d\}}\right).
\]
In particular, $X$ is a $d$-vs-$k$ $\left(\mu, \mu + \epsilon, 2 \cdot \exp\left(-\frac{\epsilon^2}{64 \max\{k\lambda, k/d\}}\right) \right)$ sampler.
\end{restatable}

For $\lambda\leq1/d$, this gives $2\exp(-\epsilon^2d/(64k))$ for every one-sided HDX and removes the stronger expansion or skeleton assumptions needed in \cite{diksteinH24chernoff}.

\paragraph{Comparison with previous work.}
Previous sampler bounds on HDX from \cite{dinurK17high} and \cite{diksteinH24chernoff} holds assuming stronger expansion guarantees and/or only holds in the additive regime. We summarize the bounds in the table below. For this comparison, let $X$ be $d$-dimensional, and let $f:X(k)\to[0,1]$ have mean $\mu$, $\epsilon > 0$, $\delta := \Pr_{\sigma \sim \pi_d}[\overline f(\sigma)\geq \mu + \epsilon]$ be the sampling error, and $c>0$ is fixed.
\begin{table}[H]
    \centering
    \small
    \setlength{\tabcolsep}{5pt}
    \renewcommand{\arraystretch}{1.4}
    \begin{tabular}{@{}p{0.10\linewidth}p{0.49\linewidth}p{0.35\linewidth}@{}}
        \hline
        \textbf{Work} & \textbf{Sufficient assumptions} & \textbf{Upper bound on $\delta$} \\
        \hline
        DK17 & Two-sided, $\lambda=O(d^{-2})$ & $O\!\left(\frac{\mu k}{\epsilon^2d}\right)$ \\[3pt]
        DH24 & Two-sided, $\lambda\leq2^{-cd}$ & $O_c(\epsilon^{-1})\exp\!\left(-\Omega_c(\epsilon^2d/k)\right)$ \\[3pt]
        DH24 & $d$-partite, $\lambda\leq2^{-cd}$ & $O_c(\epsilon^{-1})\exp\!\left(-\Omega_c(\epsilon^8d/k)\right)$ \\[3pt]
        DH24 & $X=Y^{\leq d}$, where $Y$ is $D$-dimensional, $D\geq2d^2$, and the top down-up walk of $Y$ has spectral gap at least $c/D$ & $O_c(\epsilon^{-1})\exp\!\left(-\Omega_c(\epsilon^2d/k)\right)$ \\
        \hline
    \end{tabular}
    \caption{Previous bounds for $d$-vs-$k$ sampling.}
    \label{tab:previous-sampler-bounds}
\end{table}
For vertex sampling ($k=1$), the partite bound improves to $\exp(-\Omega_c(\epsilon^2d))$. Dikstein and Hopkins also prove exponential tails under weaker expansion and comparison with independent vertex sampling up to an additive error; see \cite[Theorems~7.1, 7.7, and~7.8]{diksteinH24chernoff}.

\section{An Almost-PCP Theorem via Routing on HDX}
\label{sec:pcpviarouting}
In this section, we derive a corollary of our results to gap amplification of PCPs, constructing an assignment tester with size at most $n^{\exp(O(\log^\star n))}$ and constant alphabet. Our proof follows the `embedding PCPs to HDX' framework from \cite{bafnaMVY25quasilinear}, where they embed a 2-CSP into the links of HDX, and show that a PCP with gap $1/\pl n$ extends to constant gap. The multiplicative sampling bounds allow the clique-to-clique protocol, where we embed a 2-CSP into cliques of the HDX, to achieve gap amplification even when the gap is very small. It also lets us upgrade our reduction to be an \textit{assignment tester} reduction, allowing us to apply composition theorems.

The section is divided as follows. \cref{sec:clique-routing} explains clique-to-clique routing, the routing protocol we use, and states our generalized guarantees. \cref{sec:gapamp} explains a generalization of the gap amplification strategy to assignment testers and states two corollaries that imply gap amplification (with an alphabet size blowup) in different regimes. Finally, the constructions are put together in \cref{sec:pcpproof}  to construct the almost-PCP.

\subsection{The Clique-to-Clique Routing Protocol}
\label{sec:clique-routing}
In this subsection we restate the clique-to-clique routing protocol from \cite{bafnaMVY25quasilinear} and prove its guarantees in \cref{thm:clique-routing}.

For a complex $X$, a \textit{clique-to-clique routing protocol} routes information between the $d$-cliques $X(d)$ of $X$ via the edges and vertices of $X$. Initially, think of every clique $\tau \in X(d)$ as holding a message, and the goal is to transmit this message to some destination $\pi(\tau)$ (where $\pi$ is a permutation on $X(d)$), while communication is still conducted on the vertices and edges of $X$. One important metric for such a protocol is its \textit{work complexity}, a measure of the total computations performed by a single vertex $v \in X$ throughout the protocol.

In an ideal scenario, every vertex has the same opinion of the message of its cliques and all communication on edges are perfectly reliable. Here we consider a model where the initial opinions of the vertices in a clique might not be unanimous, and some edges may be corrupted, and want the protocol to be robust to such errors.

To formalize the first condition, for some alphabet $\Sigma$, the protocol holds a function $f:\{(\tau,u):\tau\in X(d),\,u\in\tau\}\to\Sigma$ with $f(\tau,u)$ representing the opinion of a vertex $u \in \tau$. The goal is to compute a function $g : \{(\pi(\tau),u):\tau\in X(d),\,u\in \pi(\tau)\} \to \Sigma$ such that the majority of the vertices $u \in \pi(\tau)$ receives $f(\tau)$, if it exists. As a measure of robustness, a protocol is \textit{tolerant} if when a fraction of its edges are corrupted, most of the routes still transmit the correct information. We summarize the discussion in the definition below.

\begin{definition}
\label{def:routing-terms}
For $1/2 \leq \theta \leq 1$ the \textit{$\theta-$majority} function $\maj_{\theta} (\sigma_1, \dots, \sigma_k) : \Sigma^k \to \Sigma \cup \{\perp\}$ computes the majority value of $\{\sigma_i\}_{i = 1}^k$ if more than a $\theta$-fraction of $\sigma_i$'s agree, and $\perp$ otherwise. Sometimes in informal discussions, we drop $\theta$.

Let $X$ be a $d$-dimensional complex with $n = |X(d)|$, and $\Sigma$ be an alphabet. Given a permutation $\pi:X(d) \to X(d)$, a $T$-round \textit{routing protocol} $\mathcal{R}$ on $X$ over $\Sigma$, is a protocol where vertices $v \in X(1)$ exchange messages to their neighbors in $(X(1), X(2))$ with a goal to send a message in $\Sigma$ from the vertices of $\tau$ to the vertices of $\pi(\tau)$. Every $v \in X(1)$ is allowed to perform an arbitrary computation on all of its received messages. The \textit{work complexity} $w(n)$ is the maximum amount of computation a vertex $v \in X(1)$ must perform across all $T$ rounds.

An edge $e = uv \in X(2)$ is not \textit{corrupted} if at every round, the incoming message matches the outgoing message in the previous time step, otherwise it is \textit{corrupted}. Then, for $0 < \eps, \nu < 1$, $\mathcal{R}$ is $(\eps, \nu)$-\textit{edge tolerant} if for all $\eta \geq 0$ and initial functions $f :\{(\tau,u):\tau\in X(d),\,u\in\tau\}\rightarrow \Sigma$ satisfying
\[\Pr_{\tau \sim X(d)}[\maj_{0.99}(f(\tau,u)\mid u\in \tau)\neq \perp] \geq 1-\eta \]
and for all possible adversaries that corrupt at most an $\eps$-fraction of the edges of $X$\footnote{with the appropriate edge measure of $X$}, computes the function $g: \{(\tau,u):\tau\in X(d),\,u\in\tau\} \rightarrow \Sigma$ satisfying
\[\Pr_{\tau \sim X(d)}[\maj_{0.99}(g(\pi(\tau),v)\mid v\in \pi(\tau))=\maj_{0.99}(f(\tau,u)\mid u\in \tau) \neq \perp]\geq 1-\eta - \nu.\]
A route $\tau \to \pi(\tau)$ satisfying the above property is said to be \textit{successful}.
\end{definition}

With the above definitions in place, we state the clique-to-clique protocol and its tolerance guarantees.

\begin{restatable}{theorem}{cliquerouting}
\label{thm:clique-routing}
    There exists a constant $c > 0$ such that for large enough $n, d > 0$ and all $0 < \varepsilon < 1/ c$, the following holds.
    
    Let $X$ be a $d$-dimensional uniform $\frac{1}{d}$-one-sided HDX that is a $(\varepsilon, 1/c, \nu(\varepsilon))$ $d$-edge sampler, and $|X(d)| = n$. Then, for any permutation $\pi: X(d) \to X(d)$ and every alphabet $\Sigma$, there is a $T$-round routing protocol over $\Sigma$ for $T = O(\log n)$, with work complexity $\max_u O(T d |X_u(d-1)| |\Sigma| \log |\Sigma|)$ that is $(\epsilon, c \cdot \nu(\epsilon) \log n)$ edge-tolerant.
\end{restatable}

In the next paragraph we describe the protocol and then prove that it satisfies the conditions of \cref{thm:clique-routing}. The detailed proof of \cref{thm:clique-routing} will be deferred to \cref{sec:clique-routing-append}.

\paragraph{The clique-to-clique routing protocol.}
The main idea is to route information from every clique $\tau \in X(d)$ to its destination $\pi(\tau)$ along a sequence of cliques with large intersection. By ensuring consecutive cliques share many vertices, we can compute the majority of incoming messages at each step to correct possible errors.

To implement this, the algorithm consists of two main parts:
\begin{enumerate}
\item \textit{Path construction:} Find routing paths for all cliques that simultaneously satisfy three properties: they are short, incur low vertex congestion, and neighboring cliques share a constant fraction of vertices. This is achieved by finding paths on an expander graph defined by the down-up walk, which naturally connects cliques that share large faces.
\item \textit{Majority routing:} Once the paths are established, route the messages in $\{(\tau,u):\tau\in X(d),\,u\in\tau\}$ step-by-step. At every transition, vertices compute the majority of their incoming messages, and except for the last step, forward this majority to the next clique. In the final step, it outputs the majority computed as $g$.
\end{enumerate}

To implement the first part, we need to argue that finding routes with such properties is possible on an HDX. To do so, we will use the following lemma, which says that it is possible to find short paths with low congestion on sufficiently good expanders. The proof is a modification of the result of Nenadov \cite{nenadov23routing} on pebble routing on expanders and will be deferred to \cref{sec:short-paths}.

\begin{restatable}{lemma}{shortpaths}
\label{lem:short-expander-paths}
    Let $G = (V,E)$ be a weighted regular graph with second largest singular value $\lambda < \frac{1}{10 \sqrt{8}}$, and let $\pi:V \to V$ be a permutation. Then, there is a deterministic algorithm, running in time polynomial in the encoding of $G$, that constructs paths $\{P_v\}_{v \in V}$, which are ordered sequences of $V$, $P_v = (P_{v, i} : i \in [T] )$ such that:

    \begin{enumerate}
        \item $P_{v, 1} = v$ and $P_{v, T} = \pi(v)$ and $T = \Theta(\log |V|)$,
        \item For $i \in [T - 1]$, $(P_{v, i}, P_{v, i + 1}) \in E$,
        \item At every round $t$, a vertex $v \in V$ is used in at most $O(1)$ paths.
    \end{enumerate}
\end{restatable}

We will apply the lemma to the graph $H = (V,E)$ with $V = X(d)$ and the edges given by the down-up walk $U^d_{\alpha d}D^d_{\alpha d}$ for $\alpha = \frac{\lceil d/100 \rceil}{d}$. That is, $(\sigma, \tau) \in E(H)$ if and only if they share an $\alpha d$-face, with weight proportional to the probability of moving from $\sigma$ to $\tau$ in the down-up walk. Since $X$ is a uniform $\frac{1}{d}$-one-sided HDX, $H$ is regular, and by \cref{fact:du-spectral-gap}, $H$ has second largest singular value at most $ (1 + 1/d)^{(1 - \alpha)d} \cdot  \alpha < \frac{1}{10 \sqrt{8}}$ for large enough $d$. Thus $H$ satisfies the requirements of \cref{lem:short-expander-paths}, and we can construct a set of paths $\mathcal{P} = \{P_\tau\}_{\tau \in X(d)}$ of length $T' = \Theta(\log n)$ from $\tau \to \pi(\tau)$ in polynomial time. 

Next, expand these paths to length $T = 2(T' - 1)$ by interleaving an arbitrary shared clique in $X(\alpha d)$. For a path starting at $\tau$, let this new expanded sequence of cliques be $(\tau_0= \tau, \tau_1, \dots, \tau_{T} = \pi(\tau))$. Thus, $\tau_{2k} \in X(d)$ for $0 \leq k \leq T' - 1$, and $\tau_{2k +1} \subseteq \tau_{2k} \cap \tau_{2k + 2}$ for $0 \leq k \leq T' - 2$.

The routing protocol on $X$ proceeds by simply taking majorities: For a path starting at $\tau_0 = \tau$, at round $t = 0$ every vertex $v \in \tau$ sends its message $f$ to every vertex $w \in \tau_1$. At every round $t \in [T]$, every vertex $u \in \tau_t$ receives messages from all vertices of $\tau_{t - 1}$ (possibly including itself). They then compute the $0.5$-majority value of these incoming messages. For $t \leq T-1$, they then forward this computed value to every vertex $w \in \tau_{t+1}$, if $t = T$ it outputs this $0.5$-majority as the value for $g$. Whenever a routing update has no strict $0.5$-majority, use a fixed fallback symbol in $\Sigma$. We summarize the discussion in the following construction.

\begin{algorithm}[!htbp]
\caption{Clique-to-Clique Routing Protocol}
\label{alg:clique_routing_concise}
\begin{algorithmic}[1]
\Require $d$-dimensional complex $X$, permutation $\pi: X(d) \to X(d)$, initial opinions $f: \{(\tau,u):\tau\in X(d),\,u\in\tau\}\to \Sigma, \alpha = \frac{\lceil d/100 \rceil}{d}$.
\Ensure Routed output function $g: \{(\tau,u):\tau\in X(d),\,u\in\tau\}\to \Sigma$.

\Statex \textbf{// Offline Setup}
\State Construct expanded routing paths $(\tau_0 = \tau, \dots, \tau_T = \pi(\tau))$ for $\tau \in X(d)$ using the down-up walk graph, so that $\tau_i \in X(d)$ for even $i$ and $\tau_i \in X(\alpha d)$ for odd $i$.

\Statex \textbf{// The Routing}
\State \textbf{Round 0:} Each $u \in \tau$ sends $f(\tau, u)$ to all vertices $v \in \tau_1$.
\For{$t = 1 \dots T-1$}
    \State \textbf{Round $t$:} Each $u \in \tau_t$ receives messages $\{\In_v\}$ from $v \in \tau_{t - 1}$.
    \State $u$ computes $\out(u) \leftarrow \maj_{0.5}(\{\In_v\})$ and sends it to all vertices in $\tau_{t + 1}$.
\EndFor
\State \textbf{Round $T$:} Each $w \in \pi(\tau)$ receives messages $\{\In_v\}$ from $v \in \tau_{T - 1}$.
\State $w$ computes the final output $g(\pi(\tau), w) \leftarrow \maj_{0.5}(\{\In_v\})$.
\end{algorithmic}
\end{algorithm}

The detailed proof for correctness follows similarly to \cite{bafnaMVY25quasilinear} and is deferred to \cref{sec:clique-routing-append}.

\subsection{Preliminaries for Assignment Testers and CSP Reductions}
This subsection collects facts regarding assignment testers and reductions that we will need for our PCP construction.

\paragraph{Assignment testers and a composition theorem.} 
In order to facilitate black-box composition, we need a slightly more general object than PCPs called \textit{assignment testers} or \textit{PCPs of proximity} (PCPPs). Informally, an assignment tester not only verifies the satisfiability of a given CSP instance, but also checks a particular assignment if it is close to a satisfying one. 

A notable terminology distinction between assignment testers and a PCP reduction is that an assignment tester refers to the reduction algorithm, taking a CSP and outputting another CSP. The soundness parameter of a PCP reduction is replaced by the rejection probability, which correspond to the gap of the outputted CSP instance relative to the initial distance.

Here, we follow a formal definition adapted for constraint satisfaction problem (CSP)s similar to \cite{dinur07the}. Compared to the original definition in \cite{dinurR06assignment} and \cite{bensassonGHSV04robust}, this definition bundles the distance parameter with the rejection parameter.

\begin{definition}
\label{def:at-def}
An \textit{assignment tester} is an algorithm, running in polynomial time in the output size, that accepts as input an unweighted 2-CSP $\Psi$ on a constraint graph $G = (V, E)$ of size $|V| + |E| =: n$ over a fixed alphabet $\Sigma_0$. It then outputs a weighted 2-CSP $\Psi'$ on $H = (V \cup V', E')$, with a probability distribution $w$ on $E'$, over an alphabet $\Sigma'(n)$ with an embedding $\Sigma_0 \hookrightarrow \Sigma'$, such that the original variables $V$ are restricted to assignments in $\Sigma_0 \hookrightarrow \Sigma'$, and for any such $a: V \to \Sigma_0$,
\begin{itemize}
    \item If $a$ satisfies $\Psi$, there exists an assignment $b: V' \to \Sigma'$ such that $\val_{a \cup b}(\Psi') = 1$.
    \item If $a$ is \textit{$\delta$-far} from any satisfying assignment of $\Psi$, that is, $d(a, \sat(\Psi)) > \delta$, then for all assignments $b: V' \to \Sigma'$, $\val_{a \cup b}(\Psi') < 1 - r \cdot \delta$.
\end{itemize}

where $\val$ is the probability that a constraint sampled according to $w$ is satisfied, $d$ denotes normalized Hamming distance, and the convention $d (a, \varnothing) = 1$ if the set of satisfying assignments is empty. The parameters of interest are the \textit{alphabet size} $|\Sigma'|$, the \textit{rejection parameter} $r$, the \textit{size} $s := |V| + |V'| + |E'|$, and the \textit{decision complexity} $c$:= $|C_1| + |C_2|$, where $C_1 := C_1(n)$ is the maximum circuit size to compute membership in $\Sigma'$ and $C_2 := C_2(n)$ is the maximum circuit size to compute satisfaction of a constraint of $\Psi'$. For weighted constraints, we require the weights to have bit length polynomial in $s$.
\end{definition}

An assignment tester is strictly stronger than a standard PCP reduction, as a PCP reduction can be viewed as an assignment tester whose guarantees only apply when the set of satisfying assignments is empty (i.e., it tests for exact membership rather than proximity). In that case, $\delta = 1$ and so the value of any assigment to $\Psi'$ is at most $1 - r$.

The primary utility of assignment testers lies in their composition properties to reduce the query complexity/alphabet size. The following fact was originally proved in \cite{dinurR06assignment}. While the original statement utilized a different formulation of PCPs, it is equivalent to the CSP view presented here, see \cite{dinur07the} for details.

\begin{fact}\label{fact:atcomposition}
There exists a constant $c > 0$ such that the following holds. Let $\cA_1$ be an assignment tester that on inputs of size $n$ with output alphabet $\Sigma_1(n)$, rejection probability $\epsilon_1(n)$, size $s_1(n)$, and decision complexity $c_1(n)$. Let $\cA_2$ be a second assignment tester with alphabet $\Sigma_2(n)$, rejection probability $\epsilon_2(n)$, size $s_2(n)$, and decision complexity $c_2(n)$.

Then, there exists a composed assignment tester reduction $\cA_3 := \cA_2 \circ \cA_1$ that takes an input of size $n$ and output a 2-CSP with the following parameters:
\begin{itemize}
    \item The alphabet size is $\leq |\Sigma_2(c_1(n)^c)|$ and the decision complexity is $\leq c_2(c_1(n)^c)$
    \item The rejection probability $r \geq \frac{1}{c} \cdot \epsilon_1(n) \cdot \epsilon_2(c_1(n)^c)$.
    \item The size $s \leq c \cdot s_1(n) \cdot s_2(c_1(n)^c)$.
\end{itemize}
\end{fact}

\paragraph{A subexponential-sized assignment tester.} 
To facilitate the assignment tester construction, we need to assume the existence of a tester with a subexponential size, analogous to the Walsh-Hadamard tester used by \cite{dinur07the}. Thus, we would need the following subexponential-size assignment tester from \cite[Lemma 7.8]{amireddyBSSW26ideals} with constant gap and rejection probability. Note that their result is stated as an $O_{\alpha}(1)$-query robust PCPP, which is equivalent to a robust assignment tester. To get the fact below, one can use the standard clause-vs-variable reduction to convert a $k$-query assignment tester into a 2-query assignment tester, incurring a $k$-multiplicative loss in the rejection probability, logarithm of alphabet size, and decision complexity.

\begin{fact}
\label{fact:const-tester}
For every fixed $0 < \alpha < 1$, there exists some $\varepsilon_s := \varepsilon_s(\alpha)$ and a constant $c := c(\alpha)$ such that there exists a 2-query assignment tester $\mathcal{A}_{small}$ with size $s(n) = 2^{c \cdot n^{\alpha}}$, alphabet $\Sigma_1$ with $|\Sigma_1| \leq c^{O(1 /\alpha)}$, decision complexity $\leq \frac{c}{\alpha}$, and rejection probability $\varepsilon_{s} \cdot \alpha$.
\end{fact}

\paragraph{A preprocessing lemma.}
Similar to some other combinatorial constructions of assignment testers, we will need to preprocess the graph of a 2-CSP to one satisfying some regularity properties. In our case, we would want our constraint graph to be a constant-degree regular bipartite graph. Thus, we need the following preprocessing lemma, which follows from combining results from \cite{dinur07the} and \cite{bafnaMVY25quasilinear}, to transform an arbitrary constraint graph into bipartite bounded degree graphs, losing constant factors in the soundness and size.

\begin{fact}\label{fact:preprocessing}
There exist $c > 0$ and $k \in \mathbb{N}$, such that for any $c' > c$, such that any possibly weighted 2-CSP $\Psi$ on $G = (V, E)$ with alphabet $\Sigma$ can be efficiently transformed into a 2-CSP $\Psi'$ on a constraint graph $G'$ with alphabet $\Sigma$ with the following properties: 
\begin{enumerate}
    \item $G'$ is a bipartite $k$-regular graph with $c' \cdot s(G) \leq s(G') \leq 2 c' \cdot s(G)$, and every vertex $v \in V(G)$ corresponds to a \textit{cloud} of vertices $[v] := \{(v, i) \in V(G')\}$. Further, the weights of the constraints of $G'$ are uniform,
    \item Any satisfiable assignment $a : V(G) \to \Sigma$ can be extended to a satisfiable assignment $a' : V(G') \to \Sigma$ by $a'(v,i) = a(v)$,
    \item Any assignment $a' : V(G') \to \Sigma$ can be efficiently decoded to an assignment $a : V(G) \to \Sigma$ by majority opinion, such that if $\val_{a} \leq 1 - \delta$, then $\val_{a'} \leq 1 - \delta / c$.
\end{enumerate}
\end{fact}

\begin{proof}[Proof Sketch]
    Following the preprocessing step in \cite{dinur07the}, replace every vertex $v$ by a cloud of incidence copies $(v,e,i)$. Inside every cloud, introduce equality checks supported on a constant-degree regular expander. Every incidence copy thus participates in one constraint in addition to its expander checks, giving a $k'$-regular graph $H$. Finally, apply the bipartite reduction from \cite{bafnaMVY25quasilinear}: take left and right copies of $H$, replace each edge by its two cross edges, and add $k'$ parallel equality checks between corresponding left and right vertices. The resulting graph is bipartite and $k$-regular for $k=2k'$.
\end{proof}

\subsection{Gap Amplification using Clique-to-Clique Routing}
\label{sec:gapamp}
In this subsection we extend the 2-CSP reduction from routing protocol framework of \cite{bafnaMVY25quasilinear} to the setting of 2-query assignment testers. The presentation and the main ideas follows the connection between routing protocol and PCPs from \cite{bafnaMVY25quasilinear} that a routing protocol gives a gap amplification of CSPs from $1/\pl n \to \Omega(1)$\footnote{They did it for a more complicated protocol called link-to-link routing, but a similar argument works for the clique-to-clique protocol as well for CSPs}.

To extend the 2-CSP reductions above to assignment testers, we follow Dinur's extension of her gap amplification from 2-CSPs to assignment testers, introducing equality checks to ensure consistency of the labelings on the HDX embedding with an initial assignment. With this approach, to construct an assignment tester with rejection parameter $r'$ from an assignment tester with rejection parameter $r$, morally it suffices to construct a 2-CSP reduction from $r \gamma \to r' \gamma$ for all $\gamma \in (0,1)$, as opposed to only $\gamma = 1$ for a standard 2-CSP reduction\footnote{There is an additional technical requirement that the assignments to the new instance be decodable to an assignment to the original instance.}.

The following lemma, the main result of this subsection, shows the existence of a gap-amplified assignment tester given a complex $X$ with good sampling guarantees via routing. We describe the construction here and defer its analysis, which follows similar ideas to \cite{dinur07the} and \cite{bafnaMVY25quasilinear}, to \cref{sec:clique-routing-append}.

\begin{restatable}{lemma}{atamp}\label{lem:at-amp}
There exist constants $c > 0, 0 < \varepsilon < 1$ such that for large enough $d, n$, the following holds.

Let $\cA$ be an assignment tester with size $s := s(n) \geq n$, alphabet $\Sigma$, rejection parameter $r(n) > 0$, decision complexity $c_1(n)$, and let $X$ be a uniform $\frac{1}{d}$-one-sided HDX  with $c \cdot s \leq |X(d)|$, that can be constructed in $\poly (|X(d)|)$ time, and for every $0 < \mu < \varepsilon$, $X$ is a $(\mu, \varepsilon, \nu(\mu))$ $d$-edge sampler for some nondecreasing $\nu : [0,1] \to [0,1]$. Then, there exists an assignment tester $\cA'$, acting on the same input CSPs $\Phi$, with the following parameters:

    \begin{itemize}
        \item \textbf{Size:} $s' \leq |X(1)| + |X(2)| + (d + 1) |X(d)|$
        \item \textbf{Alphabet:} $|\Sigma'| \le |\Sigma|^{c \cdot d \cdot \max_u |X_u(d - 1)| \cdot \log |X(d)|}$
        \item \textbf{Soundness:} If $\delta = d(a, \sat(\Phi))$, and for every $0 < \mu < \varepsilon$ such that $d$-edge sampler parameter $(\mu, \varepsilon, \nu(\mu))$ for $X$ satisfies
        $$c \cdot \nu(\mu) \cdot \log |X(d)| \leq r \cdot \delta,$$ 
        then $A'$ rejects with probability at least $\min(\delta / c, \mu / 2)$.
        \item \textbf{Decision Complexity:} $\le c \cdot c_1(n) \cdot (d \cdot \max_u |X_u(d - 1)| \cdot |\Sigma| \cdot \log |\Sigma| \cdot \log |X(d)|)$
    \end{itemize}

Furthermore, $\cA'$ runs in time $t(n) := t(A(n)) + O(\poly(|X(d)|, c_1(n), \log |\Sigma|))$.
\end{restatable}

Assume the initial graph corresponding to the assignment is a graph $\Phi$ of size $n$ with alphabet $\Sigma_0$. Let $G$ be the output of the assignment tester $\cA$. By the requirement, we have that $V(\Phi) \subset V(G)$. First, use \cref{fact:preprocessing} to transform $G$ to a $k$-regular bipartite graph $H = (L, R, E)$, and so that $|V(H)| < |X(d)| < 2 |V(H)|$ and satisfying additional properties therein. Divide the constraints into matchings $\pi_j : L \to R$, $j \in [k]$, which can be done for bipartite graphs by Hall's theorem. Henceforth, we abuse notation and extend $\pi_j$ to $\pi_j: H \to H$ by letting $\pi_j(v, i) := \pi_j^{-1}(v,i)$ for $(v,i) \in R$ its inverse matching.

Then identify vertices $(v,i) \in H$ with an arbitrary subset of $d$-cliques $\{\tau(v,i) : \tau(v,i) \in X(d) \} \subset X(d)$. Construct a permutation $\tilde{\pi_j} : X(d) \to X(d)$ by setting $\tilde{\pi}_j(\tau(v,i)) = \tau(\pi_j(v,i))$ for all $(v,i) \in H$, and the identity map for every other $\tau \in X(d)$. Henceforth we also abuse notation and identify $\tilde{\pi_j}$ as $\pi_j$. Finally, let $\{\mathcal{R}_j\}_{j \in [k]}$ be the protocol from \cref{thm:clique-routing} routing the permutation $\pi_j$ on $X(d)$, which exists by the additional properties satisfied by $X$ and can be computed in time polynomial in $|X(d)|$.

Summarizing the above discussion, the objects involved in the construction are as follows:
\[
\Phi \xrightarrow{\text{algorithm } A} G \xrightarrow{\text{preprocessing}} H \xrightarrow{\text{HDX embedding}} X
\]
We can now describe the construction of $\cA'$.

\paragraph{The graph.} Recall that $\cA'$ must contain a copy of the vertices of $\Phi$. The graph $H'$ will have vertices $V(H') = X(1) \sqcup V(\Phi)$, the 1-skeleton of $X$ together with the original vertices of $\Phi$. The edges of $H'$ consist of edges in $X(2)$. Additionally, there are edges between $V(\Phi)$ and $X(1)$ between $(v,\alpha)$ for every $v \in V(\Phi)$ and $\alpha \in \tau(v, i)$ for every $i$.

\paragraph{The alphabet.} For every $\alpha \in X(1)$, the alphabet $\Sigma'$ consists of all the routing transcripts $\{\mathcal{R}_j\}_{j \in [k]}$ with respect to that vertex. We elaborate more on this. For every $j \in [k]$ and $\tau \in X(d)$, let $(\tau_0 = \tau, \tau_1 := \tau_{1}(j), ..., \tau_T = \pi_j(\tau))$ be the route of $\tau$ in $\cR_j$. Index the messages based on the source clique $\tau$, so $\In_{j,t}((\tau, \alpha) \leftarrow (\tau, \beta))$ is defined for $\alpha \in \tau_t$, $\beta \in \tau_{t - 1}$. For a vertex $\alpha \in X(1)$, the \textit{routing transcript} of $\mathcal{R}_j$ consists of:

\begin{enumerate}
    \item The initial and final opinions of the routing $\{f_j(\tau, \alpha), g_j(\tau, \alpha) : \tau \in X(d), \alpha \in \tau\}$,
    \item For every edge $(\alpha, \beta) \in X(2)$ incident to $\alpha$ and $t \in [T]$, $\{\In_{j,t}(\alpha \leftarrow \beta) : \beta \in X_\alpha(1) \}$ and $\{\out_{j,t -1}(\alpha \rightarrow \beta) : \beta \in X_\alpha(1) \}$ satisfying \textit{routing consistency on vertices}:
        \begin{enumerate}
             \item For every $\tau \ni \alpha$, $\out_{j,0}((\tau, \alpha) \rightarrow \cdot) = f_j(\tau, \alpha)$, 
            \item For every $t \in [T - 1]$ and $\tau \in X(d)$ such that $\tau_{t} \ni \alpha$, $\out_{j,t}((\tau, \alpha) \to  \cdot) = \maj_{0.5}(\In_{j,t} ((\tau, \alpha) \leftarrow \cdot))$
            \item For every $t \in [T]$, if $\tau_{t - 1} \cap \tau_{t} \ni \alpha$, $\out_{j,t - 1}((\tau, \alpha) \to  (\tau, \alpha)) = \In_{j,t} ((\tau, \alpha) \leftarrow (\tau, \alpha))$
            \item For every $\tau \in X(d)$ such that $\pi_j(\tau) \ni \alpha$, $g_j(\pi_j(\tau),\alpha) = \maj_{0.5}(\In_{j,T} ((\tau, \alpha) \leftarrow \cdot))$.
        \end{enumerate}
\end{enumerate}

For technical reasons in the analysis, in the transcript, identify an unavailable $0.5$-majority $\perp$ as a fixed symbol in $\Sigma_0 \hookrightarrow \Sigma$. Further, fold the alphabet, meaning that for $\tau \in X(d)$ and $j \in [k]$, restrict $\Sigma'$ so that its initial opinion $f(\tau, \alpha) := f_j(\tau, \alpha)$ (representing its opinion of $\tau$) does not depend on $j \in [k]$. For vertices $(v, i) \in H$ corresponding to $v \in \Phi$, further require $f(\tau(v, i), \alpha) \in \Sigma_0$, and for $(v,i) \in H$, restrict $\Sigma'$ so that the pair of initial and final opinions $(f(\tau(v,i), \alpha), g_j(\tau(v,i), \alpha))$ satisfies the $H$-constraint of $((v, i),\pi_j(v,i))$. 

For vertices on $H'$ corresponding to $\Phi$, the alphabet is the original $\Sigma_0$, viewed as elements of $\Sigma'$ via padding.

\paragraph{The constraints.} The weights of the constraints are given by the following sampling procedure.
\begin{itemize}
    \item With probability $1/2$, sample a random edge $(\alpha, \beta) \sim \pi_2$ and check that
        \begin{enumerate}
            \item For every $j \in [k]$ and $\tau \ni (\alpha, \beta)$, check if $f(\tau, \alpha) = f(\tau, \beta)$ and $g_j(\tau, \alpha) = g_j(\tau, \beta)$.
            \item For every $j \in [k]$ and $t \in [T]$, check if $\In_{j,t}(\alpha \leftarrow \beta) =  \out_{j,t - 1}(\beta \rightarrow \alpha)$ and $\In_{j,t}(\beta \leftarrow \alpha) =  \out_{j,t-1}(\alpha \rightarrow \beta)$.
        \end{enumerate}
    \item With probability $1/2$, first sample \(v\in\Phi\) uniformly at random, then sample a uniform random copy \((v,i)\in H\), then sample \(\alpha\in\tau(v,i)\) uniformly from $\tau(v, i)$ and check that $f(\tau(v,i),\alpha)= a(v)$, where $a(v)$ is the label assigned to vertex $v$, viewed as an element of $\Sigma$ via the embedding $\Sigma_0 \hookrightarrow \Sigma$.
\end{itemize}

In words, the first constraint checks two things: for all cliques containing both $\alpha, \beta$ it checks if $\alpha, \beta$ hold the same initial and final opinion, and that the routing protocol is followed. The second constraint checks a vertex $v \in \Phi$ and a vertex $\alpha \in \tau(v,i)$ and checks if the assignment of $v$ matches the initial opinion of $\tau(v,i)$ in $\alpha$.

The detailed analysis of the construction is deferred to \cref{sec:clique-routing-append}.

Instantiating the above lemma with HDX with $q = \pl s$, $d  \in \Theta(1)$ from \cref{fact:lsv-complex-props}, we obtain an assignment tester reduction with gap amplification. The first corollary achieves gap amplification in the soundness regime $\Theta(1/\pl(n))$ while blowing up the alphabet to $\Sigma^{\pl n}$, and is the main routine we use in the PCP construction.

\begin{corollary}\label{cor:ampregime}
There exists a constant $c$ such that for large enough $n$, the following holds. Let $\cA$ be an assignment tester with size $s := s(n) \geq n$, alphabet $\Sigma$, decision complexity $c_1$, and rejection parameter $r$. Then, there exists an assignment tester $\cA'$ with the following properties:

    \begin{itemize}
        \item \textbf{Size:} $s' \leq s \cdot \log^c(s)$
        \item \textbf{Alphabet:} $\Sigma'$ where $|\Sigma'| \le |\Sigma|^{\log^{c} s}$
        \item \textbf{Rejection Parameter:} $r' \ge \min( 1/\log^4 s, r \cdot \log s)$
        \item \textbf{Decision Complexity:} $\leq \log^{c} s \cdot c_1(n) \cdot |\Sigma| \log |\Sigma|$
    \end{itemize}
\end{corollary}

\begin{proof}
Let $c_0$ be the first constant from \cref{lem:at-amp}. Invoke \cref{fact:lsv-complex-props} by choosing a prime $q \in \Theta(\log^6 s)$ and $d$ a large enough constant, and with size $N$ chosen large enough so that the size $|X(d)|$ satisfies the requirements of the complex to apply \cref{lem:at-amp}. In particular, $N = c_0  d s$ suffices. So, there exists a $d$-partite $\lambda$-HDX $X$ computable in $\poly(s)$ time with size $c_0 s \leq |X(d)| \leq q^{O(d^2)} s$ for $\lambda = O \left( \frac{1}{\sqrt{q}} \right) = \Theta\left(\frac{1}{\log^3 s}\right)$, and we can assume $\lambda \leq \frac{1}{d}$ by taking $s$ large enough. The upper bound on $|X(d)|$ follows from the calculation $|X(1)| \leq d |X(d)| \leq \max_u |X_u(d-1)| |X(1)| = q^{O(d^2)} |X(1)|$.

Then, apply the reduction $\cA'$ from \cref{lem:at-amp} using $X$. Because every vertex is contained in at most $q^{O(d^2)}$ cliques, $\max_u |X_u(d-1)| \leq q^{O(d^2)} = \pl s$, and $|X(d)| \leq q^{O(d^2)} \cdot s \leq s \cdot \pl s$. Substituting it to \cref{lem:at-amp} yields size $s' \leq s \cdot \pl s$, the decision complexity $\leq \poly(\log s) \cdot |\Sigma| \log |\Sigma| \cdot c_1(n)$, and the alphabet size is $|\Sigma'| \le |\Sigma|^{\pl s}$. By choosing $c$ to be large enough, the size bounds are satisfied.

Let $\varepsilon$ be the sampling threshold from \cref{lem:at-amp}. Choose $d$ above large enough for the partite case of \cref{cor:multiplicative-regime} with $k=2$ and $\epsilon=\varepsilon$, and so that $\varepsilon d \geq 128$. Enlarging the implicit constant in $\lambda=\Theta(1/\log^3 s)$ if necessary, for large enough $s$ we have $2/\log^3 s\leq d^2\lambda$ and $0<\lambda\leq d^{-4}$. Thus, for every $0<\mu\leq2/\log^3 s$, \cref{cor:multiplicative-regime} gives
\begin{equation} \label{eq:amp-bound}
    \nu(\mu)\leq\frac{\mu}{\varepsilon}\lambda^{\varepsilon d/128}
    \lesssim\mu\lambda
    \lesssim\frac{\mu}{\log^3 s}.
\end{equation}
It remains to calculate the new rejection parameter $r'$, which depends on the edge $d$-sampler bounds of $X$. By \cref{lem:at-amp}, $A'$ rejects with probability $\min\{ \frac{\mu^\star}{2}, \Omega(\delta)\}$, provided the $d$-edge sampler error bound $\nu(\mu^\star)$ satisfies
$$c_0 \cdot \nu(\mu^\star) \cdot \log |X(d)| \leq r \delta$$
Divide into two cases, when $r \delta$ is large and small. Both will lead to separate bounds on the rejection parameter in the lemma above. 

First, when $r \delta \geq \frac{1}{\log^4 s}$, we take $\mu^\star = \frac{2}{\log^4 s}$. Indeed, by \cref{eq:amp-bound}
$$\nu(\mu^\star) \lesssim \frac{\mu^\star}{\log^3 s} \lesssim \frac{1}{\log^7 s}$$
and thus, since $\log |X(d)| \leq O(\log s)$,
$$c_0 \cdot \nu(\mu^\star) \cdot \log |X(d)| \lesssim \frac{1}{\log^6 s} \leq r\delta$$
for large enough $s$. This means $\cA'$ rejects with probability $\geq \min \{\frac{\mu^\star}{2} = \frac{1}{\log^4 s}, \frac{\delta}{c_0} \}$. Thus, the rejection parameter is at least $\min \{\frac{1}{\delta \log^4 s}, \frac{1}{c_0} \} \geq \frac{1}{\log^4 s}$ for large enough $s$.

Moving to the second case when $r \delta \leq \frac{1}{\log^4 s}$. Here we let $\mu^\star = 2 \cdot r \delta \log s$. Again by \cref{eq:amp-bound} and $\log |X(d)| \leq O(\log s)$,
\begin{align*}
    c_0 \cdot \nu(\mu^\star) \cdot \log |X(d)| \lesssim \frac{\mu^\star}{\log^3 s} \cdot \log |X(d)| \lesssim r \delta \cdot \log^2 s  \cdot \frac{1}{\log ^3 s}  \leq r \delta
\end{align*}
for large enough $s$. This implies that $\cA'$ rejects with probability $\min \{\mu^\star / 2 = r \delta \log s, \frac{\delta}{c_0} \}$, and so the rejection parameter is at least $\min \{ r \log s, \frac{1}{c_0} \} \geq \min \{ r \log s, \frac{1}{\log^4 s} \}$ for large enough $s$. In both cases $r' \ge \min( 1/\log^4 s, r \cdot \log s)$, completing the proof.
\end{proof}

The second corollary is a gap amplification of assignment testers from $\delta /\pl n \to \delta$ for small enough $\delta$. However, since this requires an HDX with superconstant dimension, the alphabet size blowup is slightly superlogarithmic of the form $\Sigma\to \Sigma^{\exp (\poly \log\log n)}$. So, we use it only once in the final step to go from soundness error $1/\pl n \to \Omega(1)$. The proof is similar to \cref{cor:ampregime}, except it also uses bounds in \cref{cor:additive-regime}. We defer it to \cref{sec:clique-routing-append}.

\begin{restatable}{corollary}{constantregimeamp}
\label{cor:constantregime}
There exist constants $c, \epsilon > 0$ such that for large enough $n$, the following holds. Let $\cA$ be an assignment tester with size $s := s(n) \geq n$, alphabet $\Sigma$, decision complexity $c_1$, and rejection parameter $r$. Then, there exists an assignment tester $\cA'$ with the following properties:

    \begin{itemize}
        \item \textbf{Size:} $s' \leq s \cdot \exp(c \cdot (\log \log s)^4)$
        \item \textbf{Alphabet:} $\Sigma'$ where $|\Sigma'| \le |\Sigma|^{ \exp(c \cdot (\log \log s)^4)}$
        \item \textbf{Rejection Parameter:} If $r \geq \frac{1}{\log^5 s}$, then $r' \ge \epsilon$.
        \item \textbf{Decision Complexity:} $\leq \exp(c \cdot (\log \log s)^4) \cdot c_1(n) \cdot |\Sigma| \log |\Sigma|$
    \end{itemize}
\end{restatable}

\subsection{Construction of the Final Assignment Tester}
\label{sec:pcpproof}
Given the two corollaries \cref{cor:ampregime} and \cref{cor:constantregime}, we are ready to construct an assignment tester with constant rejection parameter, which will imply a PCP theorem. At a high level, the assignment tester is constructed recursively via alternating rounds of gap amplification and alphabet reduction using \cref{fact:atcomposition}, using a small assignment tester (\cref{fact:const-tester}) at the base of the recursion. 

To formalize the above intuition, it will be easier to work with the $\pl$ size blowup of \cref{cor:ampregime}, even if it does not achieve a constant rejection parameter. Thus, the main recursive construction shows the following.

\begin{lemma}\label{lem:ih}
   There exist some constants $c, n_0$ so that the following holds: There exists an assignment tester $\mathcal{A}$ of size $s(n) \leq n^{c^{\log^\star n}}$, constant-sized alphabet $\Sigma_1$, constant decision complexity $c_1$, and rejection parameter $r(n) \geq  \frac{1}{\log^5 n}$ for all $n \geq n_0$.
\end{lemma}

At a high level, the size bound comes about as follows. At the base case, for inputs of size in $[n_0]$, the size is at most $2^{n_0^{\alpha}}$, which can be written as $n_0^{k(n_0)}$ for some large but constant $k(n_0)$ depending on $n_0$. Then, for inputs of size in $[n_0, 2^{\poly(n_0)}]$, every iteration of the above construction amplifies the gap by a factor of $\log n$, while increasing the alphabet to $\log^{O(1)} n$ bits, which is in the range $[n_0]$. Then in the second step, we compose this with the same inner tester (which is already constructed on inputs of that size) to reduce the alphabet size to a constant while increasing the size by a factor of $\log^{O(k(\log^{O(1)} n))}(n)$. Applying this loop $t(n) = \Theta(\log n/\log \log n)$ times results in a tester of size at most $n \cdot (\log n)^{O(k(\log^{O(1)} n) t(n))} \approx n^{O(k(\log^{O(1)} n))}$. This yields an exponent bound of $k(n) \leq O(k(\log^{O(1)} n))$. Similarly, for general $n$ one obtains the same recursion $k(n) \leq O(k(\log^{O(1)} n))$ of the exponent, which evaluates to $\exp(O(\log^\star n))$. 

Given \cref{lem:ih}, we can use \cref{cor:constantregime} to amplify the rejection parameter to an absolute constant in a relatively straightforward manner.

\begin{theorem}
    \label{thm:correct-th}
    There exists some $c > 0$ such that for every $n$, there exists a 2-query assignment tester of size $n^{c^{\log^\star n}}$, constant-sized alphabet $\Sigma$, and rejection parameter $1/c$.
\end{theorem}

The tester is constructed inductively as follows.

\noindent\fbox{
    \parbox{0.96\textwidth}{
    \underline{Construction of $\mathcal{A'}$ given \cref{lem:ih}} \vspace{0.5em} \\
        Let $\Phi$ be the input CSP, and let $\mathcal{A}$ be the tester from \cref{lem:ih} with $c, n_0$ being the constants therein. If $n \leq n_0$, run the constant-sized assignment tester from \cref{fact:const-tester} on $\Phi$. Otherwise, run the assignment tester obtained from applying \cref{cor:constantregime} to $\mathcal{A}$ on $\Phi$. \vspace{0.5em}
\\    
     \underline{Construction of the assignment tester in \cref{thm:correct-th} given $\mathcal{A}'$} \vspace{0.5em} \\
        Let $\Phi$ be the input CSP. 
        \begin{enumerate}
            \item Let $\mathcal{A}_1 = \mathcal{A}' \circ \mathcal{A}'$ be the assignment tester obtained from composing $\mathcal{A}'$ with itself.
            \item Finally, let $\mathcal{A}_{small}$ be the assignment tester of \cref{fact:const-tester}, instantiated with an arbitrary fixed $\alpha < 1$. Run $\mathcal{A}_2 = \mathcal{A}_{small} \circ \mathcal{A}_1$ on $\Phi$.
        \end{enumerate}
    }
}

Now we prove that the assignment tester constructed above satisfies the properties of \cref{thm:correct-th}.
\begin{proof}
First, note that $\mathcal{A'}$ has the following properties: Its rejection parameter is $\geq \min \Omega(\{\varepsilon, \varepsilon_s \cdot \alpha\}) =: \varepsilon'$ where the first $\varepsilon$ is the rejection parameter of \cref{cor:constantregime} and the second one is from \cref{fact:const-tester}, and so is $\Omega(1)$ independent of the size. The decision complexity and size follows directly from substituting the parameters of \cref{lem:ih} into \cref{cor:constantregime}. The decision complexity is $c_1(\mathcal{A}') \leq \exp (O(\log \log n)^6)$ and the size is at most $n^{\exp(O(\log^\star n))}$.
 
Then, the final tester is obtained by composing $\mathcal{A}'$ with itself, and then composing with the tester in \cref{fact:const-tester}. We provide the parameter calculations below, which follows from \cref{fact:atcomposition}.

For $\cA_1$, its rejection parameter is $\geq \Omega(1)$, its size is at most $n^{\exp(O(\log^\star n))} \cdot s_{\cA'}(\exp (O(\log \log n)^6)) \leq n^{\exp(O(\log^\star n))}$, and its decision complexity is at most $\exp (O((\log \log c_1(\mathcal{A'}(n)))^6)) \leq \exp(\poly \log \log \log n)$. Thus, its composition with $\cA_{small}$ yields size blowup subpolynomial in $n$, resulting in total size $n^{\exp(O(\log^\star n))}$, constant sized alphabet, and constant rejection parameter. This completes the proof.
\end{proof}

It is left to show \cref{lem:ih}. We provide the recursive construction as follows:

\begin{framed}
\refstepcounter{constructionbox}
    \underline{Recursive Construction of the Assignment Tester $\mathcal{A}$ in \cref{lem:ih}} \vspace{0.5em} \\
        Let the input $\Phi$ of $\mathcal{A}$ be a 2-CSP of size $n$ with constant-sized alphabet $\Sigma_0$.
        \begin{itemize}
            \item If $n \leq n_1$, then run the assignment tester from \cref{fact:const-tester}, where $\alpha, n_1$ are chosen below. 
            \item Otherwise, we describe $\mathcal{A}$ via the following iterative construction $\{\mathcal{A}_i\}_{i = 0}^{t}$, where $t(n) = \lceil \frac{4 \log n}{\log \log n} \rceil$.
         First, let $\mathcal{A}_0$ be the graph of $\Phi$ with uniform weights, $r(n) \geq \frac{1}{n}$. Then, for $i \in [t]$,
        \begin{enumerate}
            \item Let $\mathcal{A}_i'$ be the assignment tester obtained from \cref{cor:ampregime} applied to the assignment tester $\mathcal{A}_{i-1}$.
            \item Then, let $\mathcal{A}_{i} := \mathcal{A} \circ \mathcal{A}_i'$ be the assignment tester obtained by composing $\mathcal{A}_i'$ with $\mathcal{A}$ as the inner tester.\footnotemark
        \end{enumerate}
        Run $\mathcal{A}_{t}$ on $\Phi$.
        \end{itemize} 
\end{framed}
\footnotetext{Note that the inner tester $\cA$ here is applied on the local constraints of $\cA'_i$; in particular it is invoked on much fewer variables than $n$.}

We prove this lemma by analyzing the above construction via induction. First, we instantiate the parameters $\alpha$ and $n_1$ therein. Let $c_{co}$ be the constant of \cref{fact:atcomposition} and $c_{amp}'$ be the constant incurred by the decision complexity blowup in \cref{cor:ampregime}. For technical reasons, we set $c_{amp} = c_{amp}' + 1$, and let $\alpha = \frac{1}{10 \cdot c_{co} \cdot c_{amp}}$. Choose $n_1$ large enough to enforce 

\begin{equation}
    \label{eq:circuit-bound}
    |\Sigma_1| \log |\Sigma_1| \cdot \log^{c_{amp}'} s \cdot c_1(\mathcal{A}_{small})\leq \log^{c_{amp}} s
\end{equation}

where $|\Sigma_1|, c_1(\mathcal{A}_{small})$ are the constants from \cref{fact:const-tester} instantiated with $\alpha$ as above. The final choice of $n_1$ turns out to be non-trivial, and its precise choice is chosen later in the proof; we also need to choose it to be large enough so that we can argue using induction that our inner tester is invoked on a size smaller than $n$ up until the final gap amplification step.

Next, we show the existence of a function $f$ serving as our size bound, that satisfies some additional properties needed to analyze the inductive construction. First, the function $f$ upper bounds the size of the tester of \cref{fact:const-tester} for $n \leq n_1$ captured by the first condition below. Second, we need to be able to apply alphabet reduction using induction in the last step, so we would need $\log f(n) < n$ (note that this is one reason we are not able to use Walsh-Hadamard, as this will never be satisfied). The third condition will be needed to analyze the final size bound of our construction, and the final condition is a technical condition used to lower bound the rejection probability of the inner tester.

\begin{restatable}{proposition}{pcpsizeprop}
    \label{prop:sizeprop}
Let constants $c_{co}, c_{amp}, \alpha$ as above. For every large enough $n_1$, there exists $c = c(n_1)$ and a monotone function $f : \mathbb{N} \to \mathbb{R}^+$ such that $c_{co} \cdot n \leq f(n) \leq n^{ c^{\log^\star n}}$ satisfying the following:

\begin{enumerate}
    \item For $n \leq n_1$,
    $f(n) \geq s_{const}(n)$ where $s_{const}$ is the size of the tester from \cref{fact:const-tester} instantiated with $\alpha$.
    \item For $n > n_1$, it holds that  $n > \log^{c_{co} \cdot c_{amp}} f(n)$.
    \item For all $n > n_1$, it holds that $f(n) \geq n \cdot f(\log^{c_{amp} \cdot c_{co}}f(n))^{2t(n)}$.
    \item For all $n$ such that $\log ^{c_{co} \cdot c_{amp}} n > n_1$, it holds that $\log n \geq c_{co}^2 \log^9 f(\log^{c_{co} \cdot c_{amp}} n)$.
\end{enumerate}
\end{restatable}

We defer the proof to \cref{sec:clique-routing-append}, since while technical, it is mostly about verifying that some function chosen appropriately satisfies these conditions.

We now use \cref{prop:sizeprop} to bound the size and the rejection parameter in the lemma statement in a straightforward manner.

\begin{proof}[Proof of \cref{lem:ih}]
First we collect functions serving as bounds for our construction. Recall that $c_{co}, c_{amp}$ are constants described above. The alphabet and decision complexity comes from \cref{fact:const-tester} with parameter $\alpha = \frac{1}{10 \cdot c_{co} \cdot c_{amp}}$, to get $\Sigma_1$ and $c_1$ respectively. The size bound $s$ is chosen to be the function $f$ from above, and the rejection parameter $r(n)$ is chosen to be
\begin{align*}
r(n) = \begin{cases} 
        \varepsilon_s \cdot \alpha & n \leq n_1 \\
         \frac{1}{\log^{9/2} f(n)} & n > n_1
        \end{cases}
\end{align*}
where recall $ \varepsilon_s \cdot \alpha$ is the rejection parameter of the constant-sized tester. By the properties of $f$ above, for any fixed $n_1$, $r(n) \in \omega\left(\frac{1}{\log^5 n}\right)$.

We prove by strong induction on $n$ that our construction is sound, has constant alphabet $\Sigma_1$, constant decision complexity $c_1$, size $s(n) \leq f(n)$ and rejection parameter $\geq r(n)$. Thus, we assume that the construction works for inputs of size $\leq n - 1$, and outputs a 2-CSP with the requisite parameters. We claim that the algorithm will do the same for inputs of size $n$.

For inputs of size $\leq n_1$, the algorithm runs a constant-sized assignment tester of \cref{fact:const-tester}, which by construction has the requisite alphabet size, size $s \leq f$ and rejection parameter $\geq r$. Thus, the desired bounds are satisfied. Now, we argue the same is true for all $n > n_1$. To do so, we iteratively analyze the behavior of the testers $\mathcal{A}_i$ for $i \in [t]$. To that end, let $s_i := s(\mathcal{A}_i(n))$ and $r_i:= r(\mathcal{A}_i(n))$ be the size and rejection parameter of $\mathcal{A}_i$, respectively (we omit the alphabet and decision complexity, since assuming the soundness of the construction, the alphabet of $\mathcal{A}_i$ by our construction is always brought down to $\Sigma_1$ and $c_1$, the decision complexity of \cref{fact:const-tester}). Without loss of generality, we assume that $s_i \geq n$ possibly by padding the tester with isolated vertices.

First, we argue the size. Thus, we need to show that the size of the final tester satisfies $s(n) \leq f(n)$, where $f$ is the function from \cref{prop:sizeprop}. From now on, let $t := t(n)$. We claim that for all $i \in [t]$, $s_i$ satisfies

\begin{equation} \label{eq:sizebound}
s_{i}(n)  \leq n \cdot f(\log^{c_{amp} \cdot c_{co}} f(n))^{2i}.
\end{equation}

In particular, this would imply 
$$s_i(n) \leq n \cdot f(\log^{c_{amp} \cdot c_{co}} f(n))^{2t} \leq f(n)$$
for all $i \in [t]$ by the properties of the function $f$ from \cref{prop:sizeprop}, and so $s(n) = s_t(n) \leq f(n)$, proving the size bound. Furthermore, this will imply that $\log^{c_{co} c_{amp}} s_i(n) \leq \log^{c_{co} c_{amp}} f(n) \leq n$ again from \cref{prop:sizeprop}, which implies our inner tester call is sound for all $i \in [t]$.

Thus to complete the size analysis it is left to show \cref{eq:sizebound}. We show this by induction. The case $i = 0$ follows directly. Assume that it holds until $i$, and we now analyze $s_{i + 1}$. By \cref{cor:ampregime}, the size $s(\mathcal{A}_{i + 1}') \leq s_i \cdot \log^{c_{amp}} s_i$, and the decision complexity $c(\mathcal{A}_{i + 1}') \leq \log^{c_{amp}} s_i$ by \eqref{eq:circuit-bound}. Now, by \cref{fact:atcomposition}, $s_{i + 1} = s(\mathcal{A}_{i+1}) \leq c_{co} \cdot s(\mathcal{A}_{i + 1}') \cdot s(\log^{c_{amp} \cdot c_{co}} s_i)$. We conclude that
$$s_{i + 1} \leq s_i \cdot c_{co} \cdot \log^{c_{amp}} s_i \cdot  s(\log^{c_{amp} \cdot c_{co}} s_i) \leq s_i \cdot  f(\log^{c_{amp} \cdot c_{co}} f(n))^2$$
where in the second inequality, we use the fact that $s_i, c_{co} \cdot n \leq f(n)$, $s(k) \leq f(k)$ for $k < n$ by induction, and that $f$ is monotone. This completes the size analysis.

Now we analyze the rejection parameter. We claim that the rejection parameter satisfies 

\begin{equation}
    \label{eq:rejection-prob}
        r_{i + 1} \geq \min \left( \frac{1}{\log^{9/2} f(n)}, r_i \sqrt{\log s_i} \right)
\end{equation}

We complete the proof with \eqref{eq:rejection-prob} in hand. Since $n \leq s_i \leq f(n)$, the recurrence gives
$$r_{i + 1} \geq \min \left( \frac{1}{\log^{9/2} f(n)}, r_i \sqrt{\log s_i} \right)$$
and hence
$$r_{t} \geq \min \left( \frac{1}{\log^{9/2} f(n)}, r_0 (\log n)^{t/2} \right).$$
Thus, from $r_0 \geq n^{-2}$ and the choice of $t$, we have that $r_t \geq \frac{1}{\log^{9/2} f(n)}$, completing the analysis.
 
It is left to show \eqref{eq:rejection-prob}. By \cref{cor:ampregime}, $r(\mathcal{A}_{i + 1}') \geq \min\left( \frac{1}{\log^{4} s_i}, r_i \log s_i \right)$. Thus, it remains to show that the rejection parameter of the inner tester $r(\log^{c_{co} \cdot c_{amp}} s_i) \geq \frac{c_{co}}{\sqrt{\log s_i}}$, as then we are done by \cref{fact:atcomposition}. There are two cases. When $\log^{c_{co} \cdot c_{amp}} s_i \leq n_1$, the inner tester is the constant-sized tester, and so choose $n_1$ large enough so that $\varepsilon_s \cdot \alpha \geq \frac{c_{co}}{ \sqrt{\log n_1}}$, which will imply 
$$r(\log^{c_{co} \cdot c_{amp}} s_i) \geq \varepsilon_s \cdot \alpha \geq \frac{c_{co}}{ \sqrt{\log n_1}} \geq \frac{c_{co}}{ \sqrt{\log s_i}}.$$
For the second case, if $\log^{c_{co}\cdot c_{amp}} s_i \geq n_1$, by induction, $r(\log^{c_{co} \cdot c_{amp}} s_i) \geq \frac{1}{(\log f(\log^{c_{co} \cdot c_{amp}} s_i))^{9/2}}$. The property that
$$ \frac{1}{(\log f(\log^{c_{co} \cdot c_{amp}} s_i))^{9/2}} \geq \frac{c_{co}}{ \sqrt{\log s_i}}$$
then, is exactly the property 4 of \cref{prop:sizeprop} applied to $n = s_i$, completing the proof. This concludes the analysis.
\end{proof}

\paragraph{AI methodology.} A version of this manuscript, including a weaker version of the hitting set upper and lower bounds (the upper bounds were of the form $O_d(\mu \lambda^{\log d})$ for small sets, a more complicated upper bound for constant $\mu$, of the form $\mu^d + O_d(\lambda) \mu^{d/2}$, and a lower bound of the form $\mu (\mu - O(k^2/d))_+$ specifically for the Kneser complex), all the applications of hitting set to concentration, and all the consequences to gap amplification and the almost-PCP theorem, was submitted to FOCS 2026. Subsequently, over the summer of 2026, we came up with hitting set upper bounds of the form $\mu (\mu + \exp(d) \lambda)^{d - 1}$ for $d$-dimensional $\lambda$-two-sided and partite HDX for small values of $d$ (up to $d \leq 8$) via nontrivial applications of the expander mixing lemma in the links. Up until this stage, all ideas came from the authors without the use of AI.

Afterwards, GPT 5.6 Sol obtained a bound of $\mu (\mu + \exp(d) \lambda)^{d - 1}$ for general $d$, via a nontrivial cancellation of certain localized operators, with a different approach than our presentation. Finally, GPT-6 Astra came up with the strongest formulations of the upper bound $\mu (\mu + d \lambda)^{d - 1}$, and improved upon the lower bounds to $\mu (\mu - (d - 1) \lambda)_+$. The authors refined its arguments to the proofs presented here, and take responsibility for its correctness and exposition.

\printbibliography

\appendix

\section{Expansion of the Faces Complex}
\label{sec:faces-complex-props}
In this appendix we show \cref{prop:face-complex-evs}. To do so, we recall properties of the Kneser graph $KG(n,k)$, see eg. \cite{godsilR01algebraic}.

\begin{fact}\label{fact:kneser-graph-props}
For $1 \leq k \leq n$ and $n \geq 3$, the Kneser graph $KG(n,k)$ satisfies the following properties.
\begin{enumerate}
    \item For $k \leq n/2$, the second singular value of the base graph is at most $\frac{k}{n - k}$.
    \item For $k \leq n/2$, the second eigenvalue of the base graph is at most $\frac{k( k -1)}{(n - k)(n - k -1)}$.
\end{enumerate}
\end{fact}

\facecomplexevs*

\begin{proof}
    We use the fact that the color profiles $\binom{[d]}{k}$ is an \textit{equitable partition} of the random walk operator on the induced graph on $F^k(X)$. That is, the random walk on the induced graph projects into a random walk on $V = \binom{[d]}{k}$, where two vertices $S_1, S_2$ are connected when they are disjoint, ie. the Kneser graph $K(d,k)$ (for a precise definition of equitable partition, see \cite{godsilR01algebraic}, and for other analogous proofs, see eg. \cite[Lemma 2.8]{leakeOG26trickledown}). Thus, one can decompose a function into a constant part only depending on the color profile and its orthogonal complement, and due to the invariance of the random walk, bound the eigenvalues separately.

    So, let $P$ be the random walk operator of $(F^k(X)(1), F^k(X)(2))$, and decompose $L^2(F^k X(1), \pi_k) \cap \one^\perp = U \oplus U^\perp$, where $U = \{ f: f(\sigma) = f(\tau) \text{ for all } \sigma, \tau \text{ such that } c(\sigma) = c(\tau) , \E f = 0\}$ are mean zero functions that depends only on the color of the faces. Given a specific color, the probability under $P$ of moving to any other color profile follows the random walk of the Kneser graph, and does not depend on the face itself. Thus $U$ is invariant under $P$.

    Now we analyze the eigenvalues of $P$ on $U$ and $U^\perp$. By the above discussion, the random walk on $U$ is at most $\lambda_2(KG(d, k))$. On the orthogonal complement $U^\perp$, the bounds of \cref{fact:swap-walk} applies. For $f \in U^\perp$, letting $f_S$ to be its restriction to a color profile $S \in \binom{[d]}{k}$ with the appropriate measure $\pi_{k | S}$, we have that $\norm{f}^2 = \E_{S} \norm{f_S}^2$ and $\inner{f}{Pf}_{\pi_k} = \E_{S,T \sim KG(d,k)} [\inner{f_S}{P^{S, T} f_T}_{\pi_{k | S}}]$. Thus we can bound,
    \begin{align*}
        \inner{f}{Pf}_{\pi_k} & = \E_{S,T \sim KG(d,k)} [\inner{f_S}{P^{S, T} f_T}_{\pi_{k | S}}] \\
        & \leq \E_{S,T \sim KG(d,k)} \sigma_2(P^{S, T}) \norm{f_S} \norm{f_T} \\
        & \leq k \lambda \E_{S,T \sim KG(d,k)} \frac{1}{2} (\norm{f_S}^2 +  \norm{f_T}^2) \\
        & = k \lambda \norm{f}^2
    \end{align*}
    where the second line uses \cref{fact:swap-walk} and the third line we use the AM-GM inequality. We conclude $\lambda_2 = \max(\lambda_{\max}(P|_U), \lambda_{\max}(P|_{U^\perp})) \leq \max(k \lambda, \lambda_2(KG(d,k)))$. The second equality applies using \cref{fact:kneser-graph-props}. This completes the proof.
\end{proof}

\section{Proofs of Corollaries from \cref{sec:concentration}}
\label{sec:sampling-corollary-proofs}

This appendix contains the proofs of \cref{cor:multiplicative-regime} and \cref{cor:additive-regime}. Throughout the proofs, we use that the containment upper bounds are nondecreasing in the mean, so a mean at most $\mu$ can be bounded by substituting $\mu$.

\multregime*
\begin{proof}[Proof of~\cref{cor:multiplicative-regime}]
We apply \cref{thm:sampling-bound} to the $d$-dimensional skeleton $X^{\leq d}$, with $t:=\left\lfloor\frac{\epsilon d}{4k}\right\rfloor$. The assumption $\epsilon d/k\geq8$ implies $t \geq 2$.

First, we bound the denominator. We have, since $\frac{(t - 1)k}{d} < \frac{\epsilon}{4}$ by our choice of $t$,
\[
    \beta_t=\frac{(t-1)k}{d-(t-1)k}
    \leq\frac{\epsilon}{4-\epsilon}
    \leq\frac{\epsilon}{2}.
\]
Therefore the positivity condition holds, and
\[
    \epsilon-\beta_t\geq\frac{\epsilon}{2}.
\]
Now we upper bound the numerator. When $X$ is a $\lambda$-two-sided HDX, $X^{\leq d}$ is also a $\lambda$-two-sided HDX and so
\[
    B_t=\mu+tk\lambda\leq\mu+\frac{\epsilon d\lambda}{4}.
\]
Combining the numerator and denominator bounds gives
\[
    \Pr_{\sigma\sim\pi_d}[\overline f(\sigma)\geq\epsilon]
    \leq\frac{\mu}{\epsilon}
    \left(\frac{2\mu}{\epsilon}+\frac{d\lambda}{2}\right)^{t-1}.
\]
Since $\mu\leq d^2\lambda$ and $0<\lambda\leq d^{-4}$, setting $C_\epsilon:=2/\epsilon+1/2$, we have
\[
    \frac{2\mu}{\epsilon}+\frac{d\lambda}{2}
    \leq C_\epsilon d^2\lambda
    \leq C_\epsilon\sqrt{\lambda}
    \leq\lambda^{1/4}
\]
where the last inequality follows from $\lambda^{1/4}\leq1/d$ and $d\geq8/\epsilon\geq C_\epsilon$, using $\epsilon d/k\geq8$ and $k\geq1$. Since $t-1\geq\epsilon d/(16k)$, substituting this into the preceding bound yields
\[
    \Pr_{\sigma\sim\pi_d}[\overline f(\sigma)\geq\epsilon]
    \leq\frac{\mu}{\epsilon}\lambda^{(t-1)/4}
    \leq\frac{\mu}{\epsilon}\lambda^{\epsilon d/(64k)},
\]
as claimed.

When $X$ is a $D$-partite $\lambda$-HDX, \cref{thm:sampling-bound} applies with $B_t=C_t\mu+tk\lambda$, and thus similarly
\[
    \Pr_{\sigma\sim\pi_d}[\overline f(\sigma)\geq\epsilon]
    \leq\frac{\mu}{\epsilon}
    \left(\frac{2\exp(\epsilon k/6)\mu}{\epsilon}+\frac{d\lambda}{2}\right)^{t-1}.
\]
Setting $C_{k,\epsilon}:=2\exp(\epsilon k/6)/\epsilon+1/2$, we similarly have
\[
    \frac{2\exp(\epsilon k/6)\mu}{\epsilon}+\frac{d\lambda}{2}
    \leq C_{k,\epsilon}d^2\lambda
    \leq C_{k,\epsilon}\sqrt{\lambda}
    \leq\lambda^{1/4}
\]
whenever $d\geq C_{k,\epsilon}$. For fixed $k,\epsilon$ and sufficiently large $d$, substituting this into the partite bound and using $t-1\geq\epsilon d/(16k)$ gives the same conclusion, completing the proof.
\end{proof}

\addregime*
\begin{proof}[Proof of~\cref{cor:additive-regime}]
Let $\rho := \max\{k\lambda,k/d\}$. We show the upper-tail estimate
\begin{equation}\label{eq:additive-upper-tail}
    \Pr_{\sigma \sim \pi_d}[\overline f(\sigma)\geq\mu+\epsilon]
    \leq \exp\left(-\frac{\epsilon^2}{64 \rho}\right),
\end{equation}
and then obtain the lower-tail estimate by applying it to $1-f$. If $\epsilon < 16\rho$, Markov's inequality gives
\[
    \Pr_{\sigma\sim\pi_d}[\overline f(\sigma)\geq\mu+\epsilon]
    \leq \frac{\mu}{\mu+\epsilon}
    \leq \exp\left(-\frac{\epsilon}{\mu+\epsilon}\right)
    \leq \exp\left(-\frac{\epsilon^2}{64(\mu+\epsilon)\rho}\right)
    \leq \exp\left(-\frac{\epsilon^2}{64\rho}\right),
\]
where we used $\mu+\epsilon\leq1$. Similar to the previous proof, apply \cref{thm:sampling-bound} to this skeleton with threshold $\mu+\epsilon$ and $t:=\left\lfloor\frac{\epsilon}{8\rho}\right\rfloor.$

Lower bounding the denominator in the same way, we have, via $tk/d \leq \epsilon/8$,
\[
    \beta_t=\frac{(t-1)k}{d-(t-1)k}
    \leq\frac{\epsilon}{8-\epsilon}
    \leq\frac{\epsilon}{4} \Rightarrow \mu+\epsilon-\beta_t\geq\mu+\frac{3\epsilon}{4}.
\]
Now we upper bound the numerator using the one-sided choice $B_t=\mu+tk\alpha_t$, where $\alpha_t=\max\left\{\lambda,\frac{1}{d-tk+1}\right\}.$ Since $d-tk+1\geq7d/8$, we have $k\alpha_t\leq\max\{k\lambda,8k/(7d)\}\leq8\rho/7$. Thus
\[
    tk\alpha_t\leq\frac{\epsilon}{7}\leq\frac{\epsilon}{4} \Rightarrow B_t\leq\mu+\frac{\epsilon}{4}.
\]
Combining both bounds yields
\begin{align*}
    \Pr_{\sigma\sim\pi_d}[\overline f(\sigma)\geq\mu+\epsilon]
    &\leq\frac{\mu}{\mu+\epsilon}
    \left(\frac{\mu+\epsilon/4}{\mu+3\epsilon/4}\right)^{t-1}\\
    &\leq\exp\left(-\frac{\epsilon(t-1)}{2(\mu+\epsilon)}\right)
    \leq\exp\left(-\frac{\epsilon^2}{64(\mu+\epsilon)\rho}\right).
\end{align*}
Since $\mu+\epsilon\leq1$, this gives
\[
    \Pr_{\sigma\sim\pi_d}[\overline f(\sigma)\geq\mu+\epsilon]
    \leq\exp\left(-\frac{\epsilon^2}{64\rho}\right).
\]
completing the proof.
\end{proof}

\section{Routing on Expanders: Proof of \cref{lem:short-expander-paths}}
\label{sec:short-paths}
In this section we prove \cref{lem:short-expander-paths}. We reproduce it here for convenience.

\shortpaths*

The proof closely follows (a derandomization of) the arguments from \cite{nenadov23routing} of the construction of a pebble routing protocol for simple graphs. There, the proof has two parts: First, they use the Lovasz local lemma to construct a partition of the vertex set into two, and then second they use a ball growing argument to construct the paths between the two vertex sets. The reason the first part has to be done in their case is the need to construct a pebble routing protocol, a more stringent requirement which we do not need. For applications to routing, it suffices to work with the bipartite double cover of $G$ and execute the second step of their strategy with the double cover as our base graph, which still allows us to obtain short paths with constant congestion. We also make their proof algorithmic, making formal their remark that a result due to \cite{aggarwalBCRSS96efficient} can be used to do so. We formalize the connection and provide a full proof for completeness.

The proof uses the theory of wide-sense nonblocking networks, as in \cite{feldmanFP88widesense}. However, we would specifically need a variant of it where a new connection/edge can be found algorithmically in polynomial time, defined below.

\begin{definition}
\label{def:nonblocking}
Given $d, t \in \mathbb{N}$, a bipartite graph $G = (A, B, E)$ is $(d,t)$ \textit{nonblocking} if there exists a family $\mathcal{S}$ of subsets of $E$ called the \textit{safe states}, such that the following properties are satisfied:

\begin{enumerate}
    \item $\varnothing \in \mathcal{S}$,
    \item If $E'' \subseteq E'$ and $E' \in \mathcal{S}$ then $E'' \in \mathcal{S}$, 
    \item For every state $E' \in \mathcal{S}$ and every vertex $v \in A (B)$, $\deg_{E'}(v) \leq d (1)$, and
    \item Given $E' \in \mathcal{S}$ of size $< t$ and a vertex $v \in A$ with $\deg_{E'}(v) < d$, there exists a $w \in B$ such that $\deg_{E'}(w) = 0$ and $E' \cup \{ vw \} \in \mathcal{S}$.
\end{enumerate}

Here $\deg_{E'}(v)$ denotes the degree of $v$ restricted to edge set $E'$. 

Further, $G$ is $(d,t)$ \textit{algorithmically nonblocking} if there exists an online algorithm that, initialized at the empty set $\varnothing$, maintains a set $F \in \mathcal{S}$ such that given $v \in A$, the edge addition procedure (condition 4) and the edge deletion procedure (condition 2) can be done in $\poly(n,t)$ time. 

For a safe state $F$, define $L(F), R(F)$ to be the vertices of $F$ in $A, B$ respectively. By the guarantee above, $\deg_{F}(L(F)) \leq d$ and $\deg_{F}(R(F)) \leq 1$.
\end{definition}

\begin{remark}
The standard wide-sense nonblocking network definition omits the requirement of the safe state extension being able to be found in polynomial time. However, we would need an algorithmic guarantee to do a polynomial time reduction.
\end{remark}

The following fact, an extension of the argument from \cite{aggarwalBCRSS96efficient}, shows that graphs with good small-set vertex expansion are algorithmically nonblocking. The original result stated it for $d = 1$; we would need an adaptation for general $d$. We first reproduce the result as stated in \cite{aggarwalBCRSS96efficient}.

\begin{fact}[Theorem 2.2.7 in \cite{aggarwalBCRSS96efficient}]\label{fact:nonblockingFromLargeBoundary}
Let $G = (A \cup B, E)$ be a bipartite graph, and $a \in \mathbb{Z}^+$. Suppose for every subset $S \subseteq A$ such that $1 \leq |S| \leq a$, after removing arbitrarily half of the edges incident to every $v \in S$, there exists at least $2|S|$ vertices $v \in B$ in the neighbourhood of $S$. Then $G$ is $(1, a)$ algorithmically nonblocking.
\end{fact}

We need an extension of it for $(d,da)$-nonblocking networks, stated below.

\begin{corollary}\label{corr:nonblockingFromLargeBoundary}
Let $G = (A \cup B, E)$ be a bipartite graph, and $a \in \mathbb{Z}^+$. Suppose for every subset $S \subseteq A$ such that $1 \leq |S| \leq a$, after removing arbitrarily half of the edges incident to every $v \in S$, there exists at least $2d |S|$ vertices $v \in B$ in the neighborhood of $S$. Then, the graph $G$ is $(d, da)$ algorithmically nonblocking.
\end{corollary}

\begin{proof}
    Consider the bipartite graph $G' = (A', B, E')$, where $A' := \{(v,i): v \in A, i \in [d]\}$ consists of $d$ copies of every vertex in $A$, and edge set $E' := \{((v,i), w): (v, w) \in E\}$, thus every copy $(v,i)$ is connected to neighbors of the original $v$. Let $\pi: A' \to A$ to be the projection mapping $(v,i) \in A'$ to $v \in A$, and similarly $\pi: E' \to E$. The idea is to verify that if $G$ satisfies the condition above, $G'$ satisfies the conditions in \cref{fact:nonblockingFromLargeBoundary} to be $(1,da)$ algorithmically nonblocking, and then deduce that $G$ is then $(d, da)$ algorithmically nonblocking.

    First we verify that the conditions of \cref{fact:nonblockingFromLargeBoundary} hold for $G'$. Let $S \subset A'$ be of size $|S| \leq da$, and suppose after half of every edge incident to $v \in S$ are removed, $|N(S)| < 2|S|$. For $a \in \pi(S)$ and every edge $e = (a, b)$ incident to $a$, remove $e$ if all of $\pi^{-1}(e)$ incident to $\pi^{-1}(a) \cap S$ is removed by this process. This process removes at most half of the edges of $\pi(S)$ and will result in $|N(\pi(S))| < 2|S|$. Now, note that $|\pi(S)| \geq |S| / d$. By taking an arbitrary subset $T$ of size $\lceil |S| /d \rceil \leq a$ in $\pi(S)$, we reached a contradiction, as by assumption $|N(T)| \geq 2d |T| \geq 2|S|$ after removing half the edges. We conclude that $|N(S)| \geq 2|S|$ and thus $G'$ is $(1, da)$ algorithmically nonblocking.

    Now suppose that $G'$ is $(1, da)$ algorithmically nonblocking. We want to show that $G$ is $(d, da)$ algorithmically nonblocking. Indeed, let $\mathcal{S'}$ be a family of safe states in $A'$. We claim that $\pi(\mathcal{S}') := \{\pi(S): S \in \mathcal{S'} \}$ forms an algorithmically nonblocking safe state system in $G$, proving the claim. The downwards closure property is immediate from the downward closure of $\mathcal{S}'$. It is left then, to show the algorithmic nonblocking property. Consider the following simple algorithm, that maintains a lift $F' \in \mathcal{S'}$ of the safe state $F \in \mathcal{S}$: 

    \begin{enumerate}
        \item Maintain a safe state $F' \in \mathcal{S'}$ with the invariant that $F := \pi(F') \in \mathcal{S}$. Initially, $F' = F = \varnothing$.
        \item Let $v \in A$ such that $\deg_F(v) < d$, and suppose the network asks for a connection to $v$. Since $\deg_F(v) < d$, one of its preimages $\pi^{-1}(v)$ must be unmatched. Find that unmatched copy $(v,i) \in G'$, and run the algorithm on $F'$ and $(v,i)$ to return an edge $((v,i), w) \in E'$, Output $w$, and update $F' \leftarrow F' \cup \{((v,i), w)\}$.
        \item When deleting an edge $(v,w) \in E$, by the construction above it must correspond to some $((v,i), w) \in E'$. Find such $((v,i), w)$ and delete that edge in $F'$.
    \end{enumerate}

    The efficiency of the above procedure for $\mathcal{S}$ follows given the efficiency of the above procedure for $\mathcal{S'}$, completing the proof.
\end{proof}

Now, $G$ is weighted and which might have rational weights, but the algorithm of \cite[Theorem 2.2.7]{aggarwalBCRSS96efficient} uses multiplicity sums for half-degree tests and the support graph for matching computations, and its iteration count depends only on the number of vertices, so the algorithm above still runs in polynomial time in the weighted graph's encoding.

The following proposition verifies that $(G_1, G_2)$, the \textit{bipartite double cover} of $G$ where the vertices in each side is a copy of a vertex in $G$, and where we connect $(u,1), (v,2)$ if and only if $uv \in E$, is $(4, \Omega(|G|))$, algorithmically nonblocking. Thereafter, when the context is clear we freely move between identifying the vertices in $G_1, G_2$ as vertices in $G$.

\begin{proposition}
    Let $(A \cup B, E)$ be a biregular bipartite graph with second singular value $\lambda < \frac{1}{10 \sqrt{8}}$, $|B| \geq 20$, and $d := \lfloor 4|A|/|B| \rfloor \geq 1$. Then, $(B, A)$ is $(d, d\lfloor |B|/20 \rfloor)$ algorithmically nonblocking.
\end{proposition}

\begin{proof}
    We verify that the conditions of \cref{corr:nonblockingFromLargeBoundary} hold for $G$ with $a = \lfloor |B|/20 \rfloor$ and $d$ as above. Let $S$ be a set such that $|S| = s \leq a$, with half of the edges from every vertex in $S$ arbitrarily removed. Suppose for the sake of contradiction, $N(S) := \{ v \in A : vw \in E \text{ not removed}\}$ satisfies $|N(S)| < s \cdot 2 d \Rightarrow \pi(N(S)) \leq \frac{2 s \cdot d}{|A|} \leq 8 \frac{s}{|B|} = 8 \pi(S)$.
    
    Then, applying \cref{fact:eml} to $S, N(S)$, noting that $\pi(S, N(S)) \geq \frac{1}{2} \pi(S)$ and rearranging, we have that
    \begin{align*}
        \frac{1}{2} \pi(S) & \leq \pi(S) \pi(N(S)) + \lambda \sqrt{\pi(S) \pi(N(S))} \\
        \Rightarrow  \pi(S) & \leq 2(\pi(S) \pi(N(S)) + \lambda \sqrt{\pi(S) \pi(N(S))}) \\
        & < 16 \pi(S)^2 + \frac{2 \sqrt{8}}{10 \sqrt{8}} \pi(S) \\
        & = 16 \pi(S)^2 + \frac{1}{5} \pi(S)
    \end{align*}
    Dividing $\pi(S)$ from both sides of the inequality and rearranging yields $\pi(S) > \frac{1}{20}$ which is a contradiction.
\end{proof}

Now, the bipartite double cover of $G$ is biregular, and its second singular value is exactly the same as the second singular value of $G$ \cite{brouwerCN89distanceregular}, we obtain the corollary that we will apply in our proof of the main result.

\begin{corollary}\label{corr:liftIsNonblocking}
For $|G| \geq 20$, the bipartite double cover $(G_1, G_2)$ and $(G_2, G_1)$ of $G$ are $(4, 4\lfloor |G|/20 \rfloor)$ algorithmically nonblocking.
\end{corollary}

With all the preliminaries set up, we can construct our routing protocol and complete the proof.

\begin{proof}[Proof of \cref{lem:short-expander-paths}]
First, we observe that to construct a protocol routing $\pi$ with low congestion, it suffices to construct partial routing protocols for arbitrary subsets of a fixed size $\Theta(|G|)$ where every vertex is used a constant number of times in every round. So, we will construct routes routing $\lfloor |G|/20 \rfloor$ vertices at a time.

To that end, we introduce some notation. Let $D = 4$, and $S \subset V(G)$ be a subset such that $|S| = \lfloor |G|/20 \rfloor$, and $T = \lceil\log_D(|S|)\rceil + 1$. For each $v_i \in S$, we will sequentially construct paths $P_{v_i}=(P_{v_i,1},\ldots,P_{v_i,2T})$ in $G$ from $v_i$ to $\pi(v_i)$, such that at every round every vertex is used at most once. So, suppose inductively, for all $j \in [i-1]$ we successfully constructed paths $v_j \to \pi(v_j)$, and we will argue that we can also do the same for $i$.

For odd $t$, let $A = G_1, B = G_2$, and vice versa $A = G_2, B = G_1$ for even $t$. We will keep an invariant for rounds $t \in [2T - 1] \setminus \{T\}$ a subset of edges $Q_{t,i} := \{P_{v_j, t } P_{v_j, t + 1} : j \in [i - 1] \}$ of safe states of $(A,B,E)$ of size $|Q_{t,i}| = i - 1$, which can be understood as a set of edges that we use for our routes. For $t<T$, the endpoint $P_{v_j,t} \in A$ and $P_{v_j,t+1} \in B$, while for $t>T$, the endpoint $P_{v_j,t+1} \in A$ and $P_{v_j,t} \in B$, so that the safe states on the second half are oriented
from the destination towards the middle. Initially $Q_{t,1} = \varnothing$ for every $t$, which is a safe state.

Now, suppose the algorithm succeeded for $i - 1$, we show it can find a new path for $v_i \to \pi(v_i)$ as well. Hereafter, for brevity we denote $v_i$ and $\pi(v_i)$ by $v$ and $\pi(v)$. We now describe the algorithm to find a new route $v \to \pi(v)$.

\begin{enumerate}
    \item For time $t \in [T]$, define $X_t, Y_t$ inductively as follows: $X_1 = \{ (v, 1)\}$ and $Y_1 = \{ (\pi(v),1) \}$ with size $s_1 = 1$, and for $1 < t \leq T$, $X_t (Y_t)$ is a set of size $s_t := \min\{s_{t - 1} \cdot D, |S|\}$, constructed by asking for exactly $s_t$ new edges from $(B, A)$ extending $Q_{t - 1,i} (Q_{2T + 1 - t, i}) \in \mathcal{S}$ from vertices in $X_{t - 1} (Y_{t - 1})$, requesting at most $D$ edges from each vertex, and taking the new endpoints in $A$.
    \item At $t = T$, $|X_T| = |Y_T| = |S|$, we claim two of the vertices $a_T \in X_T, a_{T+1} \in Y_T$ must share an edge in the base graph $G$. Let $P_{v, T} = a_T, P_{v, T+ 1} = a_{T + 1}$.
    \item Then, inductively backwards for $t \in [T - 1]$, trace back unique vertices $P_{v, T - t} := a_{T - t} \in X_{T -t}$, $P_{v, T + 1 + t} := a_{T + 1 + t} \in Y_{T - t}$ from the unique endpoints of the previous $a_{T - t + 1}$ and $a_{T + t}$ constructed before.
    \item Finally, for every $t \in [2T - 1] \setminus \{ T \}$, add paths $P_{v, t} P_{v, t + 1} \in (A, B)$ to $Q_{t,i}$, so $Q_{t,i+1} := Q_{t, i} \cup \{P_{v, t} P_{v, t + 1}\}$. By downward closure, the resulting states $Q_{t,i+1}$ remain safe.
\end{enumerate}

First, if the algorithm works, $|Q_{t,i+ 1}| = |Q_{t, i}| + 1$, and is a safe state for all $t$, so the invariant is preserved. 

To show the above algorithm works, the main observation is that for $t \in [T - 1]$, every vertex in $X_t$ has degree zero in $Q_{t,i}$, and every vertex in $Y_t$ has degree zero in $Q_{2T-t,i}$. Thus all vertices from which we request new edges initially have degree zero, and can make $s_t \leq D$ edge requests. Furthermore, in the round, there are at most $|S| + |Q_{t,i}| \leq 2|S|$ edges requested, and so the algorithmic nonblocking property allows us to extend $Q_{t,i}$ in polynomial time. Thus, by the algorithmic nonblocking property from \cref{corr:liftIsNonblocking}, we can always find a new edge to extend it in polynomial time. 
 
Finally, it is left to justify that at $t = T$, there exists an element $a_T \in X_T, a_{T + 1} \in Y_T$ that shares an edge in $G$. If so, it can be found in polynomial time, eg. by brute force search. Indeed, suppose for the sake of contradiction $X_T, Y_T$ do not share an edge. By \cref{fact:eml} and using $\mu(X_T) = \mu(Y_T) = |S|/|G| \geq 1/20$, we have that
$$\mu(X_T) \mu(Y_T) \leq \lambda \sqrt{\mu(X_T) \mu(Y_T)} \Rightarrow \frac{1}{20} \leq \sqrt{\mu(X_T) \mu(Y_T)} \leq \lambda$$
which is a contradiction as $\lambda < \frac{1}{10\sqrt{8}}$. This implies that at least one vertex each of $X_T, Y_T$, call it $a_{T} \in X_T$ and, $a_{T + 1} \in Y_T$ must share an edge, completing the proof.
\end{proof}
\section{Deferred proofs from \cref{sec:pcpviarouting}}
\label{sec:clique-routing-append}
This appendix contains the deferred proofs from \cref{sec:pcpviarouting}: we start with the analysis of the routing protocol, then show the assignment tester based on it, and then move on to showing the choice of $f$ for the final recursive construction.

\subsection{Proof of \cref{thm:clique-routing}}
\cliquerouting*
\begin{proof}
We first analyze the work complexity. Fix a vertex $u \in X(1)$ and a round $t \in [T]$. By definition, $u$ is part of $|X_u(d - 1)|$ maximal $d$-cliques. By the properties of \cref{lem:short-expander-paths}, charging the preceding $d$-clique for transmission in odd rounds, every clique is used $O(1)$ times per round across all the paths; therefore, $u$ participates in at most $O(|X_u(d - 1)|)$ routing operations per round. Computing the majority of incoming messages can be done in $O(d |\Sigma| + |\Sigma| \log |\Sigma|) \leq O(d |\Sigma| \log |\Sigma|)$ time, e.g. by recording the messages in a frequency table and sorting them. Thus, maximizing over $u \in X(1)$, the total work complexity is $\max_u O(T d |X_u(d-1)| |\Sigma|\log |\Sigma|)$.

To argue correctness, let $\mathcal{E} \subseteq X(2)$ denote the set of corrupted edges, which satisfy $\pi_2(\mathcal{E}) \leq \epsilon$ by assumption. Define a $d$-clique $\tau \in X(d)$ to be \textit{bad} if it contains a constant fraction of corrupted edges, $\Pr_{e \sim \tau}(e \in \mathcal{E}) > 1/c$. Let $\mathcal{B}$ be the set of all bad cliques. By the edge $d$-sampler guarantee of $X$, we know $\pi_d(\mathcal{B}) \leq \nu(\epsilon)$.

The main claim is that if a path goes through two good cliques, the majority opinion routes successfully.

\begin{claim}\label{claim:routing_step_success}
    Let $c, d$ be large enough, $t \in [0, T-2]$ be an even time step, $C_t, C_{t+1}, C_{t+2}$ be three consecutive cliques in a routing path, so $C_t, C_{t+2} \in X(d)$. Suppose that $C_t$ and $C_{t+2}$ are not bad, and that $C_t$ holds a majority value $\maj_{0.99}(\{\out(u) \mid u \in C_t\}) = a$. Then, the routing protocol successfully transmits this majority to $C_{t+2}$.
\end{claim}

\begin{proof}
    We prove this in two steps: first showing that the intermediate shared face $C_{t+1}$ computes the correct majority, and then showing it successfully transmits this majority to $C_{t+2}$.

    Call a vertex $v \in C_{t+1}$ \textit{bad} if more than a $0.48$ fraction of its incoming edges from $C_t$ are corrupted. By the inductive assumption, at most a $0.01$ fraction of vertices in $C_t$ holds an opinion other than $a$. If $v$ is not bad, it receives a different message from at most an $0.48 + 0.01 = 0.49$ fraction of its neighbors, thus computing the correct majority.

    It is left to show that less than $0.01$ fraction of the vertices in $C_{t+1}$ are bad. Let $B_1 \subseteq C_{t+1}$ be this set of bad vertices, and suppose for the sake of contradiction $|B_1| \geq 0.01 \alpha d$. Let $E_{\text{corr}}^{(t)}$ be the set of corrupted edges in $C_t$, we have that
    \[
        |E_{\text{corr}}^{(t)}| > \frac{1}{2} (0.01 \alpha d)(0.48 (d - 1)) >_{\alpha \in \Omega(1)} \Omega(d^2)
    \]
    The fraction of corrupted edges in $C_t$ is thus $\Omega(1)$, and choosing $c,d$ large enough will yield a contradiction.

    For the transmission from $C_{t+1}$ to $C_{t+2}$, similarly we define \textit{bad} vertices $B_2 \subseteq C_{t + 2}$ if more than $0.48$ fraction of its incoming edges are corrupted, and we claim that $|B_2| < 0.01 d$. If $|B_2| \geq 0.01 d$, the set of corrupted edges $E_{\text{corr}}^{(t+2)}$ must satisfy
    \[
        |E_{\text{corr}}^{(t+2)}| \geq \frac{1}{2} (0.01 d)(0.48 (\alpha d - 1)) >_{\alpha \in \Omega(1)} \Omega(d^2)
    \]
    which again yields a contradiction for large enough $c, d$. Thus, $|B_2|< 0.01 d$, completing the proof.
\end{proof}

With \cref{claim:routing_step_success}, a failed route corresponds to either a bad clique in the route or to an unavailable initial majority. By the properties of the paths, every path has length $T = \Theta(\log n)$, and at every time step, every clique is used $O(1)$ times. Taking a union bound, the probability that a uniformly chosen initial clique $\tau \sim X(d)$ is assigned a path containing at least one bad clique is at most $O(T \cdot \nu) = O( \nu \log n)$. Also, the initial majority fails with probability at most $\eta$. Thus, we have, taking $c$ large enough and union bound,
\[
    \Pr_{\tau \sim X(d)}[\maj_{0.99}(g(\pi(\tau), v) \mid v \in \pi(\tau)) = \maj_{0.99}(f(\tau, u) \mid u \in \tau) \neq \perp] \geq 1 - \eta - c \nu \log n
\]
completing the proof.
\end{proof}

\subsection{Proof of \cref{lem:at-amp} and \cref{cor:constantregime}}
\atamp*
\begin{proof}[Proof of \cref{lem:at-amp}]
The reduction from $G$ to the graph $H$, constructing the complex $X(d)$, and the protocols $\{\mathcal{R}_j: j\in [k]\}$ above, together with local membership and constraint circuits and the constraint weights, can be deterministically constructed in $\poly(|X(d)|,c_1(n),\log|\Sigma|)$ time, and so the running time of the reduction is the running time of $\cA$ on input $n$ plus this polynomial overhead.

Next, the size is bounded by the number of vertices and edges in the graph. The number of vertices is bounded by $|X(1)| + n \leq |X(1)| + |X(d)|$. There are $|X(2)|$ constraints of type 1 and at most $d|V(H)| \leq d|X(d)|$ constraints of type 2, counting different triples $(v,i,\alpha)$ separately. Combining these bounds yields $s' \leq |X(1)| + |X(2)| + (d + 1)|X(d)|$.

Now we argue the decision complexity and alphabet size. Recall that the decision complexity is the maximum circuit size needed to decide membership in the alphabet, plus the size to verify the constraints of an edge. To decide membership, it suffices to verify that the routing protocol contains valid alphabets of $\Sigma$, satisfies routing consistency on vertices, and that the folded $H$-constraints hold. For all protocols $\mathcal{R}_j$, $j \in [k]$, the complexity to verify all the above is bounded above by $O(c_1(n) \cdot W)$, and thus the total complexity is at most $O(k \cdot c_1(n) \cdot W)$, where $W = O(Td \max_u |X_u(d - 1)| |\Sigma| \log |\Sigma|)$. The alphabet size the set of tuples of $\Sigma$ in all the routing protocols, and is bounded by $|\Sigma|^{O(k T d \max_u |X_u(d - 1)|)}$

Similarly, to verify the validity of a constraint, for constraints of the first type it suffices to verify the validity of the routing protocol along an edge. By the guarantees of the routing, for every $\mathcal{R}_j$, $j \in [k]$ the validity of the routing protocol along an edge is also bounded above by $O(c_1(n)\cdot W)$, and finally constraints of the second type is trivial, taking $O(\log W + \log |\Sigma|)$ to find the labeling and verify equality. Thus, the total decision complexity is bounded by $O(k \cdot c_1(n) \cdot W)$

We next argue completeness. Suppose the labeling $a: \Phi \to \Sigma_0$ is a satisfying assignment for $\Phi$. By the property of $\cA$, it can be extended to a labeling $b_G : V(G) \to \Sigma$ satisfying all constraints. Then, it can be extended to a labeling $b_H: V(H) \to \Sigma$ for $H$ by the guarantee of \cref{fact:preprocessing}. To extend it to a labeling $b_X : X(1) \to \Sigma'$, for every $\tau(v,i) \in X(d)$ identified with a vertex of $H$ and $j \in [k]$, define the initial functions for the routing protocol $f_j(\tau(v, i), \alpha) = b_H(v,i)$, extend it arbitrarily to a complete assignment $f_j: \{(\tau, \alpha): \tau \in X(d),  \alpha \in \tau \} \to \Sigma$ unanimously on every other $\tau \in X(d)$ such that it is consistent for every $j$, and define the assignment $b_X : X(1) \to \Sigma'$ as the transcripts of the protocols $\{\mathcal{R}_j\}_{j \in [k]}$ when instantiated with $f$ and $\pi_j$ above.

We now check that all the constraints are satisfied. The majority constraints and the type 2 constraints are satisfied by definition. For the implicit folded constraints of the alphabet, since there are no corrupted edges and all the majorities exists, by definition of the routing, for all $j \in [k]$ and $\tau \in X(d)$, the unanimous initial opinions remain unanimous over the routing, and so the routing successfully transmits $\tau \leftrightarrow \pi_j(\tau)$. This implies for every $\alpha \in X(1)$ and $\tau(v,i) \ni \alpha$ corresponding to $(v,i) \in H$, $(f_j(\tau(v,i), \alpha), g_j(\tau(v,i), \alpha)) = (b_H(v,i), b_H(\pi_j(v,i)))$ is satisfiable, and so the transcript is a valid element of $\Sigma'$.

Now we argue soundness. Suppose we have a labeling $a : \Phi \to \Sigma_0$ with $d(a, \sat(\Phi)) = \delta$, for some $\delta > 0$. Let $b_X: X(1) \to \Sigma'$ be any assignment of the labeling on $X(1)$ minimizing the rejection probability. Then, we can decode $b_X$ to an assignment $b_H:V(H)\to\Sigma$ for $H$ by taking the majority opinion of the value of every clique, that is, for $(v, i) \in H$ we let $b_H(v, i) = \maj_{0.99} (f(\tau(v,i), \alpha))$, and identifying the failed majorities with an arbitrary symbol of $\Sigma_0 \hookrightarrow \Sigma$. Finally, we can again decode it into the value of an assignment $b_G : V(G) \to \Sigma$ as $b_G(v) := \maj_{0.5} (\{b_H(v,i), (v,i) \in [v]\})$ from \cref{fact:preprocessing}, and again replacing any failed decoding $\perp$ with an arbitrary symbol of $\Sigma_0 \hookrightarrow \Sigma$. Let us denote $b_G|_\Phi$ as the value of $b_G$ restricted to $\Phi|_G$, viewed as elements of $\Sigma_0$. So, we have the following chain of assignments
\[
b_X:X(1)\to\Sigma'\xrightarrow{\text{clique majorities}} 
b_H:V(H)\to\Sigma \xrightarrow{\text{cloud majorities}} 
b_G:V(G)\to\Sigma.
\]
We divide into two cases, $d(a, b_G|_\Phi) > \delta / 2$ and $d(a, b_G|_\Phi) \leq \delta / 2$. In the first case, we argue that a lot of type 2 constraints of $b_X$ (checking equalities) must be violated, and in the second case, then $b_G$ must have low soundness, so we argue that a lot of type 1 constraints of $b_X$ must be violated.

If $d(a, b_G|_\Phi) > \delta / 2$, we argue that conditioned on choosing type 2, the tester rejects with probability $\Omega(\delta)$. To see that, note that for every $v \in \Phi$ so that $a(v) \neq b_G(v)$, there must be at least a $1/2$ fraction of $\{(v, i)\} \subset H$ such that $b_H(v,i) \neq a(v)$. In turn, for every $b_H(v,i) \neq a(v)$, this means that at least $1/100$ fraction of the vertices $\{(\tau(v,i), \alpha) : \alpha \in \tau(v,i) \}$ must satisfy $f(\tau(v,i), \alpha) \neq a(v)$. Hence the conditional rejection probability is at least $\delta/400$. Since type 2 is chosen with probability $1/2$, the tester rejects with probability at least $\delta/800$, so we are done by taking $c$ large enough.

For the second case, suppose $d(a, b_G|_\Phi) \leq \delta / 2$. Then, by the triangle inequality, $d(b_G|_\Phi, \sat(\Phi)) \geq \delta / 2$. By the rejection parameter of $\cA$, this in turn means that for $b_G : G \to \Sigma$, the violated constraints have total weight at least $\frac{r \delta}{2}$, and in turn this means that for $b_H: H \to \Sigma$, at least a $\frac{r \delta}{2C}$ fraction of the constraints are violated, for some constant $C$ from \cref{fact:preprocessing}. Towards contradiction, suppose $X$ is a $(\mu, \epsilon, \nu(\mu))$ edge $d$-sampler and the tester rejects $b_X$ with probability at most $0 < r' < \mu / 2$. Since each type 1 constraint is sampled with probability $\pi_2(e)/2$, the set of violated type 1 edges has $\pi_2$-measure at most $2r' < \mu$. The proof then essentially follows from two observations. First, that there are not a lot of failed decodings:

\begin{claim}
\label{claim:few-bad-initial}
Let $\varepsilon$ be small enough, $0 \leq \eta < \varepsilon$, and $b_X : X(1) \to \Sigma'$ be an assignment whose violated type 1 edges have $\pi_2$-measure at most $\eta$. Then, it holds that
$$\Pr_{\tau \in X(d)} [\maj_{0.99}(\{f(\tau, \alpha) : \alpha \in \tau \}) = \perp] \leq \nu(\eta)$$ 
\end{claim}

\begin{proof}
For $\eta = 0$ the claim is trivial, so we assume $\eta > 0$. Let $\cE := \{ e \in X(2) : e \text{ is violated}\}$, and denote $\cE(\tau) := \Pr_{e \in \tau}[e \text{ is violated}]$. By assumption, $X$ is a $(\eta, \varepsilon, \nu(\eta))$ edge $d$-sampler, and thus
$$\Pr_{\tau \in X(d)} [\cE(\tau) > \varepsilon] \leq \nu(\eta)$$
Thus, choose $\varepsilon$ small enough such that for $\cE(\tau) \leq \varepsilon$, it holds that $ \maj_{0.99}(\{f(\tau, \alpha) : \alpha \in \tau\}) \neq \perp $; in particular, we can take $\varepsilon < 1/ 100^2$. Thus,
$$\Pr_{\tau \in X(d)} [\maj_{0.99}(\{f(\tau, \alpha) : \alpha \in \tau\}) = \perp] \leq \Pr_{\tau \in X(d)} [\cE(\tau) > \varepsilon] \leq \nu(\eta)$$
This completes the proof.
\end{proof}

The second observation is that for every route that routes successfully, the resulting decoding is satisfiable. This essentially follows from the folding requirement of the alphabet and requirements of the valid routing transcript.

\begin{claim}
Suppose for $(v,i) \in L$, the routes corresponding to the edge $(v,i) \leftrightarrow \pi_j(v,i)$ route successfully in both directions under $\mathcal R_j$. Then $b_H(v,i), b_H(\pi_j(v,i))$ exists and the $H$-constraint on this edge is satisfied by the decoded labels $(b_H(v,i), b_H(\pi_j(v,i)))$.
\end{claim}
\begin{proof}
Let $\tau = \tau(v,i)$ and $\tau' = \tau(\pi_j(v, i))$. By definition, $\tau \leftrightarrow \tau'$ routing successfully means that $b_H(v,i) = \maj_{0.99} (\{f_j(\tau, \alpha) : \alpha \in \tau\}) = \maj_{0.99} (\{g_j(\tau', \alpha) : \alpha \in \tau'\})$, in particular it exists. Similarly, $b_H(\pi_j(v,i)) = \maj_{0.99} (\{f_j(\tau', \alpha) : \alpha \in \tau' \}) = \maj_{0.99} (\{g_j(\tau,\alpha): \alpha \in \tau\})$. 

The folding requirement ensures $(f_j(\tau, \alpha), g_j(\tau, \alpha))$ is satisfiable for all $\alpha \in \tau$. By the pigeonhole principle, there exists some $\alpha \in \tau$ such that $b_H(v,i) = f_j(\tau, \alpha)$ and $b_H(\pi_j(v,i)) = g_j(\tau, \alpha)$, completing the proof.
\end{proof}

Now consider $\varepsilon$ chosen to be smaller than the constant from \cref{thm:clique-routing}. Then, if $X$ is a $(2r', \varepsilon, \nu(2r'))$ edge $d$-sampler and a $\frac{1}{d}$-one-sided HDX, the routing protocol is $(2r',O_{\varepsilon}(\nu(2r') \cdot \log |X(d)|))$ tolerant. Thus, \cref{claim:few-bad-initial} implies that the fraction of failed routes in $X(d)$ is at most $\nu(2r') +  O_{\varepsilon}(\nu(2r') \cdot \log |X(d)|))$. Finally, at least half of the cliques in $X(d)$ correspond to a vertex in $H$, and since the weights of the constraints of $H$ are uniform, the fraction of unsatisfiable constraints is thus at most
\[ 
\unsat(b_H) \leq 4(\nu(2r') +  O_{\varepsilon}(\nu(2r') \cdot \log |X(d)|)) \leq \frac{r\delta}{4C}
\]
where the last line is by taking $c$ large enough, monotonicity of $\nu$ and $2r' < \mu$, and using the assumption that $c \cdot \nu(\mu) \cdot \log |X(d)| \leq r \cdot \delta$. This contradicts the fact that at least $\frac{r \delta}{2C}$ fraction of constraints are violated in our assumption. We thus conclude that the tester rejects $b_X$ with probability at least $\mu / 2$. This completes the soundness analysis and the proof.
\end{proof}

\constantregimeamp*

\begin{proof}
The proof follows the same strategy as \cref{cor:ampregime}. Let $c_0 = c, c_\star = 1/\varepsilon$ from the constants from \cref{lem:at-amp}. Invoke \cref{fact:lsv-complex-props} with $d \in \Theta(\log \log s)$ and a prime $q \leq \exp(\Theta(\log \log s)^2)$ large enough such that the resulting expansion $\lambda \leq \frac{1}{2^{d^{2}}}$ to get a uniform $d$-partite $\lambda$-HDX $X$ computable in $\poly(s)$ time, with $\lambda \leq O\left(\frac{1}{\sqrt{q}}\right) \leq \frac{1}{2^{d^{2}}}$ and size at most $c_0 \cdot s \leq |X(d)| \leq q^{O(d^2)} \cdot s$. In particular, it is also a $\frac{1}{d}$-one-sided HDX.

Now apply the reduction $\cA'$ from \cref{lem:at-amp} using $X$. It follows that $\max_u |X_u(d-1)| \leq q^{O(d^2)} \leq \exp(O (\log \log s)^4)$ and $|X(d)| \leq s \cdot \exp(O(\log \log s)^4)$. Thus, the new size is $s' \leq s \cdot \exp(O(\log \log s)^4)$, the decision complexity is $\leq \exp(O(\log \log s)^4) \cdot |\Sigma| \log |\Sigma| \cdot O(c_1(n))$, and the alphabet size becomes $|\Sigma'| \le |\Sigma|^{\exp(O(\log \log s)^4) }$, and so the guarantees follow by choosing $c$ large enough.

To analyze the rejection parameter, again divide into two cases based on $r \delta$. The large $r \delta$ regime will be analyzed using \cref{cor:additive-regime} the small $r \delta$ case will again use \cref{cor:multiplicative-regime}.

Firstly, when $r\delta  \geq \frac{1}{\log^{12} s}$, choose $\mu^\star =\frac{1}{2c_\star}$. Applying the upper-tail estimate \eqref{eq:additive-upper-tail} with parameters $k = 2, \mu = \mu^\star = \epsilon = \frac{1}{2c_\star}$, noting that $\lambda \leq \frac{1}{2^{d^2}} \leq \frac{1}{d}$ for large enough $s$, $\nu(\mu^\star) \leq \exp(- \Omega(d))$, and so
$$c_0 \cdot \nu(\mu^\star) \cdot \log |X(d)| \lesssim_{d \in \Theta(\log \log s)} \exp\left(- 15 \log \log s \right) \cdot \log |X(d)| \leq_{\log |X(d)| \in \Theta(\log s)} \frac{1}{\log^{13} s} \leq r \delta$$
for large enough $s$. Thus $A'$ rejects with probability $\geq \min\{\mu^\star/2, \frac{\delta}{c_0}\} \geq \min\{\frac{1}{4c_\star}, \frac{\delta}{c_0}\} \geq_{\delta < 1} \Omega(\delta)$ in this case, and so the rejection parameter is $\Omega(1)$.

When $r \delta \leq \frac{1}{\log^{12} s}$, since $r \geq \frac{1}{\log^5 s}$ this implies $\delta \leq \frac{1}{\log^7 s}$. We let $\mu^\star = \delta$. Set $\widehat\lambda = 1/\log^7 s$. For large enough $s$, we have $\lambda \leq 2^{-d^2} \leq \widehat\lambda \leq d^{-4}$ and $\mu^\star \leq d^2\widehat\lambda$, and $d$ is large enough to apply the partite case of \cref{cor:multiplicative-regime} with $k=2$ and $\epsilon=\varepsilon=1/c_\star$, with $\varepsilon d/128 \geq 1$. Thus
$$\nu(\mu^\star) \leq \frac{\delta}{\varepsilon}\widehat\lambda^{\varepsilon d/128} \lesssim \frac{\delta}{\log^7 s}.$$
Then, similar to the calculations of \cref{cor:ampregime} we have
$$c_0 \cdot \nu(\mu^\star) \cdot \log |X(d)| \lesssim \frac{\delta}{\log^7 s} \cdot \log |X(d)| \lesssim \frac{\delta}{\log^6 s} \leq r \delta.$$
for large enough $s$. Thus $\cA'$ rejects with probability $\Omega(\delta)$ and so the rejection parameter is larger than $\Omega(1)$. In both cases, we conclude the rejection parameter is $\Omega(1)$, completing the proof.
\end{proof}

\subsection{Proof of \cref{prop:sizeprop}} 
The choice of $f$ turns out to be nontrivial; the technical difficulty arises due to the fact that $f$ needs to dominate the subexponential function $2^{n^\alpha}$ for small $n$ from condition 1, but it should also be slow-growing so that property 2 is satisfied. For instance, the function $f(n) = n^{n_1^{\log^\star n}}$, which is a natural first try, fails property 2. So instead we choose $f(n)$ to be a step-wise function in the proof below.
\pcpsizeprop*
\begin{proof}[Proof of \cref{prop:sizeprop}]
We define the function $f$ as
\begin{align*}
    f(n) = \begin{cases} 
                2^{S \cdot n^{\alpha}} & n \leq n_1 \\
                n^{n_1^{\alpha} \cdot b^{f^\star (n)}}& n > n_1,
            \end{cases}
\end{align*}
where $f^\star(n)$ is a function such that $f^\star(n) = 1 + f^\star(\log^{4 c_{co}\cdot c_{amp}} n)$, starting at fixed constant base case for small $n$. The constant $S$ is chosen so that $f(n) \geq s_{const}(n)$ for all $n < n_1$, where $s_{const}(n)$ is the size function bound from \cref{fact:const-tester}, and the constant $b$ is chosen later, to be independent of $n_1$ and $n$. Note that, by iterating $f^\star$ once more we obtain that $f^\star(n) \leq O(\log^\star n)$, and thus by choosing $c$ large enough to dominate both terms we have that $f(n) \leq n^{c^{\log^\star n}}$ for all $n$. From the definitions, monotonicity can be guaranteed by choosing $n_1$ large enough. 

It is left to show the numbered conditions. We show that for $n_1$ large enough, the function above satisfies the conditions for $n > n_1$. The first condition follows from the definition. Now, we analyze condition 3. The analysis will be divided into two cases, one in which $\log^{c_{co}c_{amp}}f(n) \leq n_1$, and the other where $\log^{c_{co} c_{amp}}f(n) > n_1$. Then, we derive necessary conditions for $n_1$, and in particular show that we only need to take $n_1$ large enough to satisfy all the inequalities.

First, we verify the case when $\log^{c_{co} \cdot c_{amp}}f(n) \leq n_1$. To simplify the calculation, we take $\log$ on both sides, and observe that by the definition of $f$ and $\alpha$, we have that 
\[
    \log f(\log^{c_{co} \cdot c_{amp}}f(n))^{2t} = 2t \cdot S \cdot (\log^{c_{co} \cdot c_{amp}} f(n))^{\alpha} =  2 t \cdot S \cdot (\log f(n))^{1/10}
\]
Thus, we have that the equation we need to satisfy is

\begin{equation}
    \label{eq:firstequation}
    \log f(n) \geq \log n + 2t \cdot S \cdot (\log f(n))^{1/10} , \text{ given } \log^{c_{co} \cdot c_{amp}}f(n) \leq n_1
\end{equation}

We claim that this is always satisfied by large enough $n_1$. To do so, we split the LHS by half and show separately that 
$\frac{1}{2} \log f(n) \geq \log n$ and $\frac{1}{2} \log f(n) \geq  2t \cdot S \cdot (\log f(n))^{1/10} $ for $n$ large enough. The first inequality is trivial since we can choose constants appropriately and take $n_1$ large enough to make $f(n) \geq n^2$. For the second, we need to show that
$$ (\log f(n))^{9/10} \geq S' \cdot \frac{\log n} {\log \log n} \Rightarrow  \log f(n) \geq S' \cdot \left(\frac{\log n} {(\log \log n)}\right)^{10/9} $$
for an absolute constant $S'$ independent of $n$. But, the condition implies that 
$$n_1^{\alpha} \cdot b^{f^{\star}(n)}  \cdot (\log n) \leq n_1^{10 \alpha} \Rightarrow b^{f^{\star}(n)}  \cdot (\log n) \leq n_1^{9 \alpha} \Rightarrow (\log n)^{1/9} \leq n_1^{\alpha}$$
by the definition of $\alpha$, and since $\log f(n) = n_1^{\alpha} \cdot \log n \cdot b^{f^{\star} (n)}$, we can bound the term
$$ S' \left(\frac{\log n} {(\log \log n)}\right)^{10/9} \leq \frac{S'}{(\log \log n)^{10/9}} \cdot \log^{10/9} n \leq n_1^{\alpha} \log n \leq \log f(n) $$
where the second inequality holds for all $n > n_1$, with $n_1$ chosen to be large enough with respect to $S$ so that $\frac{S'}{(\log \log n)^{10/9}} < 1$, and the third inequality comes from the previous equation.

Now, we move on to the second case. We again take $\log$ on both sides. First, we expand the LHS term. We have that it is
\begin{align*}
    \log f(n) = n_1^{\alpha} \cdot b^{f^\star (n)} \cdot \log n
\end{align*}
Next, we expand the term in the RHS to become
\begin{align*}
    \log n + 2t \cdot \log f(\log^{c_{co} \cdot c_{amp}}f(n)) & = \log n + 2t \cdot n_1^{\alpha} \cdot b^{f^{\star}(\log ^{c_{co} \cdot c_{amp}} f(n))} \log (\log f(n))^{c_{co} \cdot c_{amp}} \\
    & = \log n + 2t \cdot n_1^{\alpha} \cdot c_{co} \cdot c_{amp} \cdot b^{f^{\star} (\log^{c_{co} \cdot c_{amp}} f(n))} \log \log f(n) \\
    & = \log n + 2t \cdot n_1^{\alpha} \cdot c_{co} \cdot c_{amp} \cdot b^{f^{\star} (\log^{c_{co} \cdot c_{amp}} f(n))} \log (n_1^{\alpha} \cdot b^{f^\star (n)} \cdot \log n)
\end{align*}
Again, we will show that
\[
    \log f(n) \geq 4t \cdot n_1^{\alpha} \cdot c_{co} \cdot c_{amp} \cdot b^{f^{\star} (\log^{c_{co} \cdot c_{amp}} f(n))} \cdot \log (n_1^{\alpha} \cdot b^{f^\star (n)} \cdot \log n)
\]
which will show the claim by splitting $\log f(n)$ into two just like the first case. Our goal is now to bound the growth of the RHS to show that it is always dominated by the LHS. Given the above equation, we first simplify, removing common terms and substituting $t \leq 5\cdot \frac{\log n}{\log \log n}$ to obtain that the above expression is equivalent to showing that
$$b^{f^{\star}(n)} \geq \frac{S''}{\log \log n} \cdot b^{f^{\star} (\log^{c_{co} \cdot c_{amp}} f(n))} \log (n_1^{\alpha} \cdot b^{f^\star(n)} \cdot \log n) $$
for some $S''$ that does not depend on $n$ and $n_1$. Now, we claim that
$$\frac{\log (n_1^{\alpha} \cdot b^{f^\star(n)} \cdot \log n)}{\log \log n} < 3$$
for all $n > n_1$ satisfying $\log^{c_{co} \cdot c_{amp}}f(n)> n_1$, where $n_1$ is chosen to be large enough. Indeed, this is because the condition implies that 
$$n_1^{\alpha} \cdot b^{f^{\star}(n)}  \cdot (\log n) > n_1^{10 \alpha} \Rightarrow b^{f^{\star}(n)}  \cdot (\log n)  > n_1^{9 \alpha}$$
and thus 
\[
    \frac{\log (n_1^{\alpha} \cdot b^{f^\star(n)} \cdot \log n)}{\log \log n} \leq \frac{\log ( b^{2 f^\star(n)} \cdot \log^2 n)}{\log \log n}  < 3
\]
for large enough $n_1$, assuming $b$ is independent of $n_1$. Thus we have that we need to show there exists some $b$ such that
\[
    b^{f^{\star}(n)} \geq 3 S''  \cdot b^{f^{\star} (\log^{c_{co} \cdot c_{amp}} f(n))}
\]
 We choose $b = 3 S''$, and thus is independent of $n_1$, and it is left to analyze the size of $\log^{c_{co} \cdot c_{amp}} f(n)$. We claim that under the condition $\log^{c_{co} \cdot c_{amp}}f(n)> n_1$, we have that it is $\pl n$.  In particular, we claim that $\log^{c_{co} \cdot c_{amp}} f(n) \leq \log ^{4\cdot c_{co} \cdot c_{amp}} n $. This follows from the fact that the condition implies that $b^{f^{\star}(n)}  \cdot (\log n)  > n_1^{\alpha}$, and thus $\log f(n) = n_1^{\alpha} \cdot  \log n  \cdot b^{f^{\star}(n)} \leq \log^3 n \cdot b^{2 f^{\star}(n)} \leq \log^4 n$, where the last equation holds for $n > n_1$ large enough. Thus it is sufficient to show that
\[
    b^{f^{\star}(n)} \geq 3 S'' \cdot b^{f^{\star} (\log^{4 c_{co} \cdot c_{amp}} n)}
\]
and the claim is complete by taking logarithms and the definition of $f^\star$, from the first paragraph of the proof.

Now we verify condition 2 and check that $n > \log^{c_{amp} \cdot c_{co}} f(n)$ for $n > n_1$. Substituting the definition of $f$ into the expression and expanding, it is sufficient that
\[
    n > n^{\alpha \cdot c_{co} \cdot c_{amp}} \cdot b^{c_{amp} \cdot c_{co} f^\star(n)} \cdot \log^{c_{amp} \cdot c_{co}} n \Rightarrow n^{9/10} > b^{c_{amp} \cdot c_{co} f^\star (n)} \cdot \log^{c_{amp} \cdot c_{co}} n
\]
where in the first line we use $n_1 \leq n$ and recalling the definition of $\alpha = \frac{1}{10 \cdot c_{co} \cdot c_{amp}}$. Thus, the above inequality can be made to hold for all $n > n_1$, $n_1$ large enough. 

Finally we verify condition 4, that $\log n \geq c_{co}^2 \cdot \log^9 f(\log ^{c_{co} \cdot c_{amp}} n)$ for $\log^{c_{co} \cdot c_{amp}} n \geq n_1$. Substituting $f$ when $\log ^{c_{co} \cdot c_{amp}} n \geq n_1$, the condition is equivalent to
$$\log n \geq c_{co}^2 \cdot  n_1^{9 \alpha} \cdot b^{9 f^\star(\log^{c_{co} \cdot c_{amp}} n)} \cdot (c_{co} c_{amp})^9 \cdot (\log \log n)^9$$
which holds for all $n$ such that $\log ^{c_{co} \cdot c_{amp}} n \geq n_1$ for $n_1$ large enough, because $\log n \geq n_1^{1 /(c_{co} \cdot c_{amp})} \geq n_1^{10 \alpha}$ by our choice of $\alpha$, and we can make $c_{co}^2 \cdot b^{9 f^\star(\log^{c_{co} \cdot c_{amp}} n)} \cdot (c_{co} c_{amp})^9 \cdot (\log \log n)^9 < (\log n)^{1/10}$ for all $n > n_1$, for $n_1$ large enough. This completes the proof.
\end{proof}

\end{document}